%% file: main.tex
\documentclass[11pt]{article}

\input{preamble}

\input{numbers} %
\input{numbers_edr} %
\input{bias_numbers} %
\input{bias_formula_numbers} %
\input{pca_error_numbers} %
\input{bracket_numbers} %
\input{numbers_po} %

\graphicspath{{./graphs/}}%



\begin{document}
\invisibletableofcontents %
\etocdepthtag.toc{mtmain}

\title{\bf\Large Design-Robust Estimators for Causal Panel Analysis%
\thanks{Ye Wang, Assistant Professor, Department of Political Science, University of North Carolina at Chapel Hill. Email: \url{yewang@unc.edu}. Yiqing Xu, Associate Professor, Department of Political Science, Stanford University. Email: \url{yiqingxu@stanford.edu}. We thank Dmitry Arkhangelsky, Kosuke Imai, Lihua Lei, Guido Imbens, Pedro Sant'Anna, Jann Spiess, Anton Strezhnev, Stefan Wager, as well as participants of the 2023 XL PolMeth Conference, for helpful comments and suggestions. The authors used Claude Code (Anthropic) and Codex (OpenAI) as research, coding, and writing assistants, including for independent checks of the mathematics and for preparing this manuscript. All errors remain solely the responsibility of the authors.}}

\author{Ye Wang\\(UNC-Chapel Hill)\and Yiqing Xu\\(Stanford)%
}

\date{
  First version: July 8, 2023\\
  This version: \today
}

\onehalfspacing
\maketitle
\thispagestyle{empty}   %

\begin{abstract}
\noindent Causal panel analyses commonly rely on either strict exogeneity, which allows treatment assignment to depend on stable unobserved attributes such as fixed effects, or sequential ignorability, which allows dependence on past treatments and outcomes. In practice, both channels often exist simultaneously, yet neither fixed effects nor conditioning on recent outcomes addresses both, and adding lagged outcomes can induce post-treatment bias. Interpreting both assumptions as treatment-assignment rules, we study cumulative treatment-history effects when stable unobserved confounders, outcome dynamics, and carryover are present altogether. For block or staggered adoption with sufficient pre-treatment periods, we develop \emph{design-robust} two-window estimators that remain asymptotically unbiased under either or both channels. They estimate stable confounders from early outcomes, balance recent pre-onset outcomes, and sequentially reweight comparison units as later cohorts adopt. Under treatment reversal, persistent carryover contaminates post-exit outcomes, requiring restrictions such as analyzing first onsets or assuming finite carryover. Simulations and two replications illustrate our estimators and diagnostics.

\end{abstract}

\doublespacing
\clearpage
\setcounter{page}{1}   %

\section{Introduction}
Fixed effects models are widely used for causal inference with observational panel data in political science. Researchers commonly rely on them to estimate causal effects under broadly defined difference-in-differences (DID) research designs \citep{chiu2026causal}.\footnote{Among political science studies explicitly stating their research design, the share using DID rose from 2\% in 2003 to 17\% in 2023---a larger increase than for any other nonexperimental design \citep{TDGX2026}.} These models---along with extensions such as interactive fixed effects (IFE)---are appealing because they allow treatment assignment to depend on stable unobserved unit characteristics, such as political culture or differential sensitivity to common shocks.\footnote{IFE models capture unobserved time-varying factors with unit-specific loadings, a structure closely related to the synthetic control method \citep{Abadie2010-hz}. See \citet{Xu2022} for an overview of methods based on this assumption.} In many applications, however, both treatment assignment and treatment effects evolve dynamically over time. Countries may democratize following economic downturns (\emph{feedback}), while the economic effects of democracy may persist after a return to autocracy (\emph{carryover}) \citep{Imai2019-nw}. In these settings, the \emph{strict exogeneity} assumption underlying conventional fixed effects models breaks down.

Feedback creates biases when units select into treatment after a temporary shock to their outcomes---a pattern known as Ashenfelter's dip, after the finding that workers enroll in training programs following a drop in earnings \citep{Ashenfelter1978-en}. Treated units' outcomes fall just before onset and recover afterward even if the treatment has no effect. Because unit fixed effects absorb only time-invariant differences across units, a DID estimator attributes this recovery to the treatment; IFE models fail as well, because the dip reflects a shock specific to the units that select into treatment rather than a response to common factors. Conditioning on recent outcomes removes such short-run, transitory confounding, but without fixed effects it leaves long-run confounding from stable unobserved attributes unaddressed. In practice, researchers rarely know which of the two channels drives selection, and both are often present.

Resolving this tension requires confronting three methodological challenges. First, existing methods address the two selection channels under largely separate identification regimes. Approaches that model treatment dynamics directly---using autoregressive distributed lag (ADL) models \citep{Beck2011-yf}, $g$-methods \citep{Robins2000-cg, Blackwell2018-br}, or matching and balancing on outcome trajectories \citep{Asher2026-tjbal, IKW2021}---typically omit fixed effects and rely on \emph{sequential ignorability}, assuming that observed treatment and outcome histories capture all relevant confounding. Political methodology offers little guidance on when researchers should rely on strict exogeneity versus sequential ignorability, or how to accommodate both channels jointly, leaving the choice largely to substantive beliefs and methodological training. Second, researchers cannot simply add lagged dependent variables (LDVs) to fixed effects models to account for feedback. When treatment spans multiple periods or its effects carry over, lagged outcomes reflect earlier treatments and become post-treatment variables, so controlling for LDVs may reduce confounding only at the cost of introducing post-treatment bias---a tradeoff on which existing work provides little direction. Third, carryover obscures the causal estimand itself: when past treatments continue to affect current outcomes, current treatment status no longer captures a unit's full exposure, making classical contemporaneous estimands inadequate and leaving unclear what conventional fixed effects estimators recover.\footnote{This question is distinct from that addressed by heterogeneity-robust DID estimators \citep[e.g.,][]{CDH2020, Goodman-Bacon2021-xb, sun2021-event, borusyak2024revisiting, LWX2022}, which study the aggregation of heterogeneous treatment effects while typically maintaining a no-feedback assumption.}

This paper addresses these issues using a potential outcomes framework that unifies the two identification regimes by interpreting their assumptions as hypothetical treatment-assignment mechanisms. Following the design-based perspective of \citet{Arkhangelsky2019-zl}, we distinguish a notional \textit{experimenter}---such as Mother Nature---who assigns treatment according to a rule that may depend on stable latent attributes, observed histories, or both, from a \textit{researcher} who uses substantive knowledge and available evidence to restrict the data-generating process (DGP).\footnote{Here, ``design-based'' does not refer to finite-population inference, in which treatment assignment is the sole source of randomness; we instead treat units as sampled from a larger population.} Our estimands are the cumulative effects of treatment histories---for example, the effect of remaining democratic for three years rather than that of being democratic today. Focusing on panels with large $N$ and $T$, our identification analysis divides into two scenarios, depending on whether treatment can reverse and how long its effects persist.

When treatment never reverses, as under block or staggered adoption, both forms of confounding can be addressed jointly. Outcomes that influence adoption timing are observed before a unit's treatment begins and therefore contain no past treatment effects. Balancing recent pre-treatment outcomes thus addresses selection on transitory shocks, while adjusting for estimated unit-level confounders addresses persistent unobserved heterogeneity. We develop a class of estimators that, given a sufficiently long pre-treatment period, remain asymptotically unbiased whether one or both sources of confounding are present---a property we call \emph{design robustness}. Our main estimator, the \emph{two-window IFE estimator}, splits the pre-treatment period into two windows: it fits an IFE model \citep{Bai2009-by} to the earlier window to estimate stable confounders, and then reweights untreated units to balance both these estimates and outcomes in the later window just before onset. A second member of the class, the \emph{two-window synthetic control (SC) estimator}, replaces the factor step with approximate balance on the early outcome path while seeking exact mean balance on the later window, directly balancing pre-treatment outcomes in the spirit of SC \citep{Abadie2010-hz}.

Staggered adoption introduces an additional complication after a cohort's onset: its comparison units continue to decide whether to adopt and may do so following dips in their own outcomes. In the job training example, a worker in the comparison group may enroll a year later, after her own earnings drop. She must then leave the group, and the remaining workers are reweighted to resemble the group that included her.
Once a comparison unit adopts, its outcomes include treatment effects and it must leave the comparison group, but simply dropping it alters the group's composition and undoes the balance achieved at onset. Building on the dynamic covariate balancing of \citet{viviano2026dynamic}, we address this attrition through \emph{sequential balancing}. Whenever comparison units adopt, we remove them and reweight the remaining untreated units to match the previous comparison group---including the departing units---on their estimated stable confounders and recent outcomes. Because the previous comparison group tracks the cohort's untreated trajectory up to that period and adoption depends only on stable confounders and prior outcomes, each update corrects purely for compositional change.

When treatment status can reverse, however, these identification strategies are often infeasible. After a unit exits treatment, its observed untreated outcomes reflect both carryover effects and unobserved confounding, which cannot be disentangled without additional structure. Researchers must therefore either (a) restrict attention to treatment histories before any reversal, thereby changing the estimand and returning to a staggered-adoption setting; (b) impose homogeneous or parametric treatment effects that permit direct adjustment for past treatments; or (c) assume that carryover dissipates after a known number of periods. Under the finite-carryover assumption, affected periods can be omitted and each unit's history divided into treatment episodes aligned at onset, recovering a staggered structure and restoring design robustness. The appropriate restriction depends on the substantive context, although the plausibility of finite carryover can sometimes be assessed empirically \citep{LWX2022}.

We support these theoretical results with simulations and two empirical replications. In simulated panels with latent-factor confounding, selection on recent outcomes, outcome dynamics, and carryover, the two-window IFE estimator is approximately unbiased across horizons under either or both selection channels. By contrast, IFE alone is biased when selection runs through recent outcomes, balancing recent outcomes alone is biased when selection runs through latent factors, and adding an LDV to an IFE model removes much of the true effect. The two-window SC estimator removes the bias from selection on recent outcomes that synthetic difference-in-differences (SDID) leaves, but under selection on latent factors it is more biased than the two-window IFE estimator, though less than SDID.
The two replications illustrate how our estimators and diagnostics operate across adoption regimes. In the staggered-adoption study of Election Day registration (EDR) and voter turnout by \citet{Xu2017-kk}, additive fixed effects (FE) imputation exhibits a negative pre-trend and finds near-zero effect, whereas estimators allowing for latent factors or selection on recent turnout---including both two-window estimators---agree on a three- to five-percentage-point increase in the first two elections with EDR, albeit with wide intervals across eight treated states. In the study of Asian congressional candidates and coethnic campaign contributions by \citet{grumbach2020race}, where treatment frequently reverses, coding first onsets yields consistent positive estimates across all estimators and passes two placebo-outcome checks, while a carryover test does not reject negligible carryover and supports full-sample FE estimation---illustrating a setting in which simpler methods already suffice.

This paper makes three contributions. First, we connect two largely separate literatures: methods based on sequential ignorability and methods based on strict exogeneity.\footnote{For the former, see \citet{Robins2000-cg, Blackwell2013-ka, Blackwell2018-br, Asher2026-tjbal, IKW2021, shen2023same}; for the latter, see \citet{Xu2017-kk, LWX2022, Athey2018-re, Athey2019-su, Feng2020-ex, Arkhangelsky2021-ti}.} Interpreting these assumptions as treatment-assignment rules rather than competing outcome models unifies existing approaches, clarifies the conditions under which the two strategies coincide or diverge, and shows how both confounding channels can be accommodated within a single design-based framework.

Second, we develop a class of design-robust estimators and provide practical diagnostics and guidance for empirical researchers. Building on the insight of SC and SDID that pre-treatment trajectories encode information about latent confounders \citep{Abadie2010-hz, Arkhangelsky2021-sdid}, we extend trajectory-based adjustment to multiple cohorts via sequential balancing and to reversible treatments under finite carryover. In particular, our estimators provide a remedy for parallel-trends violations driven by selection on recent outcomes---a channel that FE and IFE models cannot absorb and may even amplify through overfitting. At the same time, we show that design robustness is a property of an estimation strategy rather than of a single estimator, clarifying when existing methods are already design robust and when additional adjustment for latent confounding is needed.

Third, we characterize causal estimands and identification under carryover and dynamic treatment effects. We formalize the cumulative effect of a treatment history of given length---averaged over treated units' prior histories in either calendar time or time since onset---and show that it combines the contemporaneous effect, direct carryover, and effects transmitted through outcome dynamics. Drawing on the interference literature \citep{Wang2021-xo}, we interpret carryover as a temporal violation of the stable unit treatment value assumption (SUTVA) and show how minimal adjustment sets depend jointly on the assignment structure, feedback, and carryover---explaining why pre-treatment histories suffice under block and staggered adoption (up to sequential reweighting of comparison units) while treatment reversal requires substantive restrictions.

The rest of the paper is organized as follows. Section~\ref{setup} defines treatment histories, the estimands and the two assumptions as assignment rules, and states the outcome model. Section~\ref{ident} asks, for block adoption, staggered adoption and treatment reversal in turn, which variables can confound the effect of a treatment history. Table~\ref{tab:designs} summarizes the answers. Section~\ref{estimation} turns them into the two-window IFE estimator and its staggered and reversal versions, places it in a class of design-robust estimators, and discusses diagnostics. Section~\ref{sim} reports simulations, Section~\ref{app} revisits two published studies, and Section~\ref{con} offers practical guidance and concludes.

\section{Set Up}\label{setup}
We first define treatment histories and the causal effects of interest. We then describe treatment assignment, and finally state the outcome model and illustrate the framework with an example.

\subsection{Treatment histories and estimands}
We study a balanced panel dataset consisting of $N$ units observed over $T$ periods, with both $N$ and $T$ assumed to be large. For each unit $i$ in period $t$, the outcome $Y_{i,t}$, treatment status $D_{i,t} \in \{0,1\}$, and a vector of time-varying confounders $\mathbf{X}_{i,t}$ are observed by the researcher. We assume that $\mathbf{X}_{i,t}$ is unaffected by past treatments or outcomes. Otherwise, its role would be analytically analogous to that of past outcomes. Since the influence of $\mathbf{X}_{i,t}$ can always be partialled out from both $Y_{i,t}$ and $D_{i,t}$, we omit it from the discussion below on identification. We denote the full set of time-invariant, \emph{unobservable} confounders by $\mathbf{U}_{i}$, allowing their effects on the outcome to vary over time, as is common in practice. 

We denote the history of any variable $V$ from period $t_1$ to period $t_2$ by $\mathbf{V}^{t_1:t_2}$. Throughout the paper, we rule out cross-sectional spillover effects, so that neighboring units' treatments do not affect the current outcome. We also assume no anticipation: outcomes do not respond to future treatments, and treatment assignment does not respond to outcome shocks that have not yet occurred. In the most general setting,
\[
Y_{i,t}=Y_{i,t}\!\left(\mathbf{D}_{i}^{1:t}\right),
\]
meaning that the outcome may depend on the unit's treatment history up to period $t$, a phenomenon commonly referred to as \emph{carryover} in the literature \citep{Imai2019-nw}. By contrast, many existing methods explicitly or implicitly assume that the outcome depends only on the contemporaneous treatment, a variant of SUTVA:
\[
Y_{i,t}=Y_{i,t}(D_{i,t}).
\]
Carryover therefore represents a violation of SUTVA in the temporal dimension. Under SUTVA, the individualistic treatment effect for unit $i$ in period $t$ is
\[
\tau_{i,t}=Y_{i,t}(1)-Y_{i,t}(0).
\]
Aggregating $\tau_{i,t}$ over a fixed set of units yields familiar estimands such as the average treatment effect (ATE) or the average treatment effect on the treated (ATT) in any period $t$.

\begin{figure}[!tp]
\centering
\caption{Structures of Treatment Assignment}
\includegraphics[width=.97\linewidth]{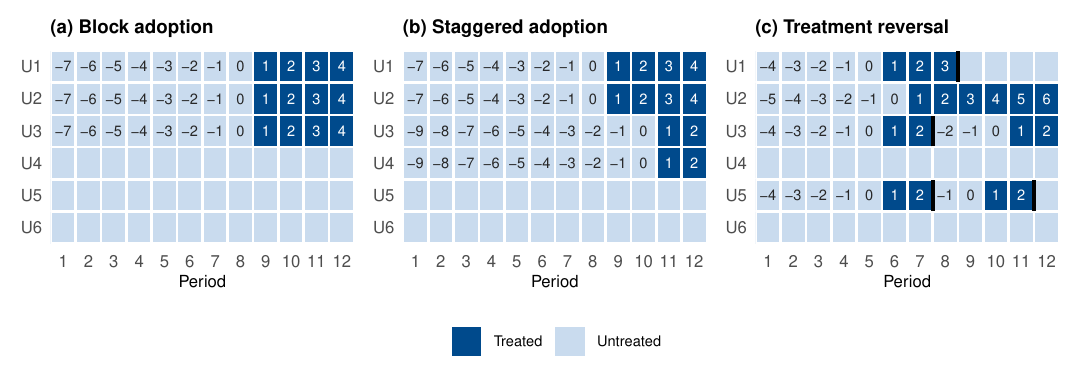}
\label{fig:assignment}
\par\smallskip
\begin{minipage}{.97\linewidth}\footnotesize\textit{Notes:} Six units observed over 12 periods under (a) block adoption, (b) staggered adoption and (c) treatment reversal. Dark blue and light blue cells are treated and untreated observations. The numbers in the cells give the period relative to the onset of the current treatment spell, where $[1]$ is the first treated period and $[t]\le0$ are the periods before it. In (c), black bars mark reversals, and unnumbered cells of treated units are untreated periods with no later onset.\end{minipage}
\end{figure}

In many applications, however, SUTVA is unrealistic because the effects of treatment may persist over time. In these settings, the classical estimands are no longer appropriate, and the quantity of interest is often the causal effect of one treatment history relative to another. For simplicity, we focus on the contrast between the ``always-treated'' history, $\mathbf{1}^{(t-s):t}=\underbrace{(1,1,\ldots,1)}_{s+1}$, and the ``never-treated'' history, $\mathbf{0}^{(t-s):t}=\underbrace{(0,0,\ldots,0)}_{s+1}$, over periods $t-s,\ldots,t$, although our framework extends naturally to more general treatment histories. For unit $i$, we define the causal effect of the always-treated history of length $s+1$ on the outcome in period $t$ as
\begin{align}\label{eq:imatt}
\tau_{i,t}\!\left(\mathbf{1}^{(t-s):t},\mathbf{0}^{(t-s):t}\right) = \E_{\mathbf{D}_{i}^{1:(t-s-1)}}\!\left[Y_{i,t}\!\left(\mathbf{D}_{i}^{1:(t-s-1)},\mathbf{1}^{(t-s):t}\right) - Y_{i,t}\!\left(\mathbf{D}_{i}^{1:(t-s-1)},\mathbf{0}^{(t-s):t}\right)\right],
\end{align}
where the expectation is taken over the unit's treatment history up to period $t-s-1$, holding its potential outcomes fixed.\footnote{Formally, the expectation is conditional on unit $i$'s potential outcomes and integrates only the randomness of the assignment process generating $\mathbf{D}_i^{1:(t-s-1)}$.} For example, in panel (b) of Figure~\ref{fig:assignment}, we may define the effect of $\mathbf{1}^{6:8}$ relative to $\mathbf{0}^{6:8}$ on the outcome in period $8$. We then aggregate this unit-level quantity over units that actually experienced the always-treated history, yielding an analogue of the ATT in period $t$:
\begin{align}\label{eq:matt}
\tau_t\!\left(\mathbf{1}^{(t-s):t},\mathbf{0}^{(t-s):t}\right) = \E\!\left[\tau_{i,t}\!\left(\mathbf{1}^{(t-s):t},\mathbf{0}^{(t-s):t}\right)\mid \mathbf{D}_{i}^{(t-s):t}=\mathbf{1}^{(t-s):t}\right].
\end{align}

\begin{figure}[!tp]
\centering
\caption{Estimands for a Treatment History}
\label{fig:estimand}
\includegraphics[width=.85\linewidth]{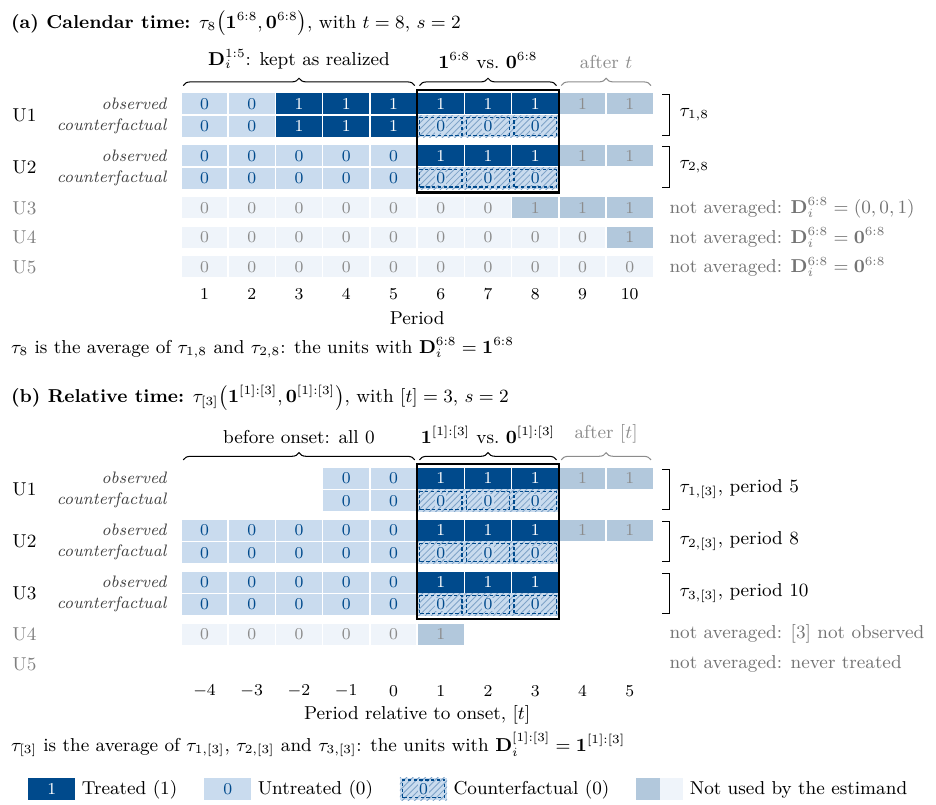}
\par\smallskip
\begin{minipage}{.97\linewidth}\footnotesize\textit{Notes:} Five units over ten periods under staggered adoption. U1--U4 adopt in periods 3, 6, 8 and 10, and U5 is never treated. Cells give $D_{i,t}$. For each averaged unit, the observed row is its realized history, and the counterfactual row keeps its earlier history and sets the compared periods (boxed) to 0 (hatched). The box covers only the units the estimand averages, U1 and U2 in (a) and U1--U3 in (b). The unit effect is the difference between the unit's outcomes in the  last boxed period under the two rows. The figure shows one realized earlier history; Equation~\eqref{eq:imatt} averages over it. (a) The calendar-time estimand fixes periods 6--8 for every unit and averages over the units treated in all of them. (b) The relative-time estimand aligns units at onset and compares periods $[1]$--$[3]$, which fall in different calendar periods for different units; because the compared periods start at onset, this is the estimand in Equation~\eqref{eq:did-estimand}. U5 has no onset, so it has no relative-time row. Faded cells do not enter the estimand.\end{minipage}
\end{figure}

We allow $t$ to denote either calendar time or relative time. In the latter case, we use $[t]$ to distinguish the two, where $[t]=1$ denotes the first treated period and $[t]\le0$ denotes pre-treatment periods. In Figure~\ref{fig:assignment}, the numbers in each cell indicate the corresponding relative time. The estimand can then be written as
\begin{align}\label{eq:matt-rt}
\tau_{[t]}\!\left(\mathbf{1}^{[t-s]:[t]},\mathbf{0}^{[t-s]:[t]}\right) = \E\!\left[\tau_{i,[t]}\!\left(\mathbf{1}^{[t-s]:[t]},\mathbf{0}^{[t-s]:[t]}\right)\mid\mathbf{D}_{i}^{[t-s]:[t]}=\mathbf{1}^{[t-s]:[t]}\right].
\end{align}
These estimands include, as a special case, the effect of a treatment history that starts at onset, which the rest of the paper uses (Equation~\eqref{eq:did-estimand}).\footnote{See \citet{Blackwell2018-br} for a detailed discussion of the relationship between these estimands and regression parameters. These estimands can also be generalized to evaluate the effects of treatment histories ending at some period $t' < t$, as discussed by \citet{IKW2021}.} Figure~\ref{fig:estimand} shows, in a small panel, which treatment paths each estimand compares and which units it averages over.

Throughout the paper, we allow for arbitrary treatment effect heterogeneity. Specifically, $\tau_{i,t}\!\left(\mathbf{1}^{(t-s):t},\mathbf{0}^{(t-s):t}\right)$ (and similarly
$\tau_{i,[t]}\!\left(\mathbf{1}^{[t-s]:[t]},\mathbf{0}^{[t-s]:[t]}\right)$) may vary arbitrarily across units and time periods and can be viewed as a time-varying function of both observed and unobserved covariates: $\tau_{i,t}\!\left(\mathbf{1}^{(t-s):t},\mathbf{0}^{(t-s):t}\right) = \tau_t\!\left(\mathbf{1}^{(t-s):t},\mathbf{0}^{(t-s):t};\mathbf{X}_{i,t},\mathbf{U}_i\right)$, where the functional form of $\tau_t(\cdot)$ is unknown to the researcher.\footnote{More generally, the treatment effect may also depend on $\mathbf{Y}_i^{1:(t-1)}$ or variables that are not confounders. We adopt the present formulation for simplicity.}

\subsection{Treatment assignment}
In each period $t$, a hypothetical experimenter (e.g., policymakers or Mother Nature) uses the history of all relevant variables up to that point to determine the probability of treatment for each unit $i$. We denote this time-varying conditional probability, or propensity score, by
\[
\P\left(D_{i,t} = 1 \mid \mathbf{C}_{i,t}\right) = g_t\left(\mathbf{C}_{i,t}\right),
\]
where $\mathbf{C}_{i,t}$ denotes the collection of confounders---elements of $\left(\mathbf{Y}_{i}^{1:(t-1)}, \mathbf{D}_{i}^{1:(t-1)}, \mathbf{U}_{i}\right)$ that affect both treatment assignment and the outcome.

Based on the structure of treatment assignment, we distinguish three settings, illustrated in Figure~\ref{fig:assignment}. Under \emph{block adoption}, panel (a), all treated units adopt in the same period and stay treated. Under \emph{staggered adoption}, panel (b), units adopt in different periods, and once unit $i$ receives the treatment, it remains treated thereafter: $\P(D_{i,t} = 1 \mid D_{i,t'} = 1) = 1$ for $t' < t$. This structure is common in empirical applications. For example, once a policy is enacted, it may be difficult to reverse. Panel (c) shows what we refer to as \emph{treatment reversal}, where a unit's treatment status may switch from $1$ back to $0$. Staggered adoption and reversal are not as far apart as they look. Section~\ref{tr} shows that a panel with reversal can be converted into one with a staggered structure, once the researcher is willing to bound how long carryover lasts.

We impose a positivity condition on the treatment histories defining our estimands.

\begin{assum}[Positivity]\label{assum:positivity}
There exists a constant $0<\eta<1$ such that
$$
\prod_{l = t-s}^t \Big(1-g_{l}\left(\mathbf{C}_{i,l}\right)\Big) > \eta,
$$
for any unit $i$ and treatment history appearing in Equations~\eqref{eq:matt} and~\eqref{eq:matt-rt}.\footnote{Each $g_l$ is evaluated along the untreated path, so the condition requires that a unit with the same confounders stay untreated throughout the compared periods with probability bounded away from zero. A single $g_l$ may still equal zero or one. For example, under staggered adoption a unit that is already treated is treated in the next period with probability one. Because our estimands average over treated units, identification needs comparable untreated units only.}
\end{assum}

In practice, researchers typically impose additional restrictions on $\mathbf{C}_{i,t}$. Two assumptions are particularly common. The first assumes that there are no unobservable confounders, so that $\mathbf{U}_{i}$ does not affect treatment assignment. This leads to the assumption of \textbf{sequential ignorability}:
\begin{assum}[Sequential ignorability]\label{assum:si}
$$
D_{i,t} \indep \left\{Y_{i,t}\!\left(\mathbf{d}^{1:t}\right):\mathbf{d}^{1:t}\in\{0,1\}^{t}\right\} \;\Big|\; \mathbf{Y}_{i}^{1:(t-1)}, \mathbf{D}_{i}^{1:(t-1)}.
$$
for any unit $i$ and period $t$, where the set on the left collects the potential outcomes indexed by every treatment history $\mathbf{d}^{1:t}$, which reduces to $\{Y_{i,t}(0), Y_{i,t}(1)\}$ under SUTVA.
\end{assum}

Under sequential ignorability, treatment assignment is allowed to depend on past outcomes, a feature referred to as \emph{feedback} \citep{Imai2019-nw}. This assumption underlies ADL models \citep{Beck2011-yf}, the $g$-methods \citep{Robins2000-cg, Blackwell2013-ka, Blackwell2018-br, imai2015robust}, and trajectory matching and balancing methods \citep{Asher2026-tjbal, IKW2021}.

The second assumes that, conditional on the treatment history, treatment assignment is determined entirely by time-invariant confounders. This leads to the assumption of \textbf{sequential exogeneity} \citep{Wooldridge2001-iu, bonhomme2025back}:
\begin{assum}[Sequential exogeneity]\label{assum:se}
$$
D_{i,t} \indep \left\{Y_{i,t}\!\left(\mathbf{d}^{1:t}\right):\mathbf{d}^{1:t}\in\{0,1\}^{t}\right\} \;\Big|\; \mathbf{U}_{i}, \mathbf{D}_{i}^{1:(t-1)}
$$
for any unit $i$ and period $t$.
\end{assum}
Under sequential exogeneity, treatment assignment is allowed to depend on previous treatment statuses but not on realized outcomes. When SUTVA holds, previous treatment statuses cannot affect $Y_{i,t}$ and therefore are not part of $\mathbf{C}_{i,t}$. The more familiar \textbf{strict exogeneity} strengthens the assumption to hold across all periods at once:
$$
D_{i,t} \indep \left\{Y_{i,t'}\!\left(d\right):d\in\{0,1\}\right\} \;\Big|\; \mathbf{U}_{i}
$$
for any unit $i$ and periods $t$, $t'$.

We use the two names accordingly, reserving strict exogeneity for the case where SUTVA holds and past treatments are not confounders, and sequential exogeneity for the general case with carryover.
Strict exogeneity licenses the two-way fixed effects (TWFE) model \citep{Hsiao2003-no, BJS2021, LWX2022}. It is also the assumption behind DID \citep{Strezhnev2018-ku, Goodman-Bacon2021-xb, sun2021-event} and the SC method \citep{Abadie2010-hz, Xu2017-kk, Athey2018-re}, and DID is ordinarily implemented through such a model.

\subsection{The outcome model}
To fix ideas, consider the following DGP with feedback, carryover effects, and unobservable confounders represented by IFE \citep[e.g.,][]{Xu2017-kk, Arkhangelsky2018-lz, Athey2021-nq}:
\begin{align}\label{eq:workhorse}
& Y_{i,t} = \mu + \tau_{i,t}D_{i,t} + \sum_{\kappa=1}^{t-1}\tau_{i,t}^{(\kappa)}D_{i,\kappa} + \sum_{\kappa=t-q}^{t-1}\gamma_t^{(\kappa)}Y_{i,\kappa} + \mathbf U_i'\beta_t + \varepsilon_{i,t},\\
& \E\left[\varepsilon_{i,t} \mid \mathbf{U}_{i},  \mathbf{Y}_i^{(t-q):(t - 1)}, \mathbf{D}_i^{1:t}\right] = 0.
\end{align}
Here, $\tau_{i,t}$ denotes the contemporaneous treatment effect, while $\tau_{i,t}^{(\kappa)}$ captures the carryover effect of treatment received in period $\kappa$. The shock $\varepsilon_{i,t}$ has mean zero given the unit's confounders $\mathbf U_i$, its treatment history and its last $q$ outcomes, which are the outcomes on the right-hand side of the equation. The balancing step adjusts for exactly these variables. We also assume that outcomes older than the last $q$ carry no further information about the shock, so its mean is zero given the whole outcome history $\mathbf Y_i^{1:(t-1)}$ as well. From the second period after the onset on, the outcomes balanced at the onset are older than the last $q$ outcomes of the period being estimated, and without this assumption a later shock could depend on them in a way that balancing their means does not remove (Supplementary Materials, Section~\ref{proof-est1}). The integer $q$ fixes how far back the outcome's own history reaches, and we assume that, under sequential ignorability, treatment assignment also depends on past outcomes only through the last $q$ of them. Under this DGP,
$$
\begin{aligned}
    & \tau_{i,t}\!\left(\mathbf{1}^{(t-s):t},\mathbf{0}^{(t-s):t}\right) = \tau_{i,t} + \sum_{\kappa=t-s}^{t-1}\tau_{i,t}^{(\kappa)} \\
    & + \sum_{\kappa=\max(t-s,\,t-q)}^{t-1}\gamma_t^{(\kappa)}
\E_{\mathbf{D}_{i}^{1:(t-s-1)}}\Big[Y_{i,\kappa}\left(\mathbf D_i^{1:(t-s-1)}, \mathbf 1^{(t-s):\kappa}\right) - Y_{i,\kappa}\left(\mathbf D_i^{1:(t-s-1)}, \mathbf 0^{(t-s):\kappa}\right)\Big],
\end{aligned}
$$
The first two terms capture the contemporaneous and direct carryover effects of the treatment history. The last term captures the additional effect transmitted through \emph{outcome dynamics}, meaning that the outcome depends on its own lagged values through the $\gamma$ terms. Earlier treatments therefore change subsequent outcomes, which in turn affect the outcome in period $t$. The estimands in Equations~\eqref{eq:matt} and~\eqref{eq:matt-rt} are obtained by averaging this total effect over the corresponding treated units.

\begin{figure}[!tp]
\centering
\caption{Causal Structure under Block Adoption}
\label{fig:dag}
\includegraphics[width=\linewidth]{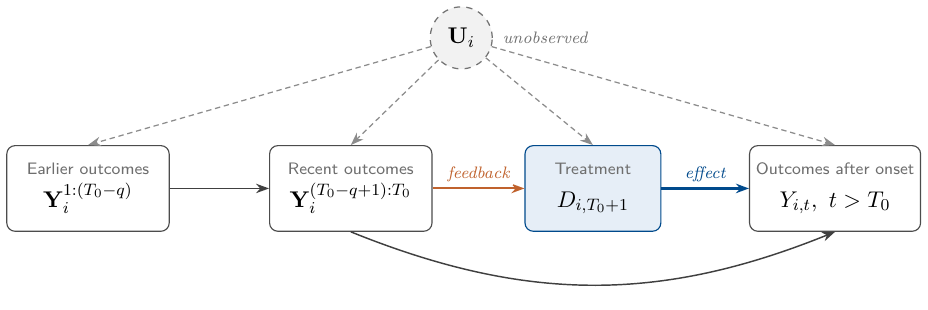}
\par\smallskip
\begin{minipage}{.97\linewidth}\footnotesize\textit{Notes:} The graph covers one unit under block adoption, with all treated units adopting in period $T_0+1$. Boxes are observed variables grouped into blocks of periods; dashed arrows run from the unobserved confounder $\mathbf{U}_i$. The effect arrow includes carryover across post-treatment periods. No arrow runs from the earlier outcomes $\mathbf{Y}_i^{1:(T_0-q)}$ to treatment, because assignment depends on past outcomes only through the last $q$ of them; for the same reason, the earlier outcomes reach later outcomes only through the recent ones. Sequential ignorability removes the arrow from $\mathbf{U}_i$ to treatment; sequential exogeneity removes the feedback arrow. The black arrows are outcome dynamics. Dynamics within each block and time-varying covariates are omitted.\end{minipage}
\end{figure}

The outcome model tells us which variables could be confounders: only those that affect the outcome, here $\mathbf U_i$ and the last $q$ outcomes. Whether each of them is a confounder depends on whether it also affects treatment, which the assignment rule determines and the outcome model leaves open.
In this paper, feedback means only that treatment assignment responds to past outcomes (or past covariates), whereas the $\gamma$ terms describe outcome dynamics. For untreated outcomes, Equation~\eqref{eq:workhorse} is an autoregressive model of order $q$, AR($q$), whose intercept $\mathbf U_i'\beta_t$ varies by unit and period. Several familiar panel models are special cases. When $\gamma_t^{(\kappa)}=0$ for every $\kappa$, the model is an IFE model; if, in addition, $\mathbf U_i = (1, \alpha_i)$ and $\beta_t = (\xi_t, 1)$, it becomes the TWFE model. When $\beta_t=\mathbf 0$, it is an LDV model with no unobservable confounders, compatible with sequential ignorability. Figure~\ref{fig:dag} draws this structure for block adoption, in which all treated units adopt the treatment in period $T_0+1$, grouping the pre-treatment outcomes into the earlier periods $1,\ldots,T_0-q$, which affect treatment only through the recent outcomes, and the last $q$ periods, which may affect treatment directly through feedback. In practice, the DGP may be considerably more complex, allowing for interactions among treatment histories, nonlinear functions of the confounders, and other forms of dynamic dependence.

\subsection{A conceptual example}
We further illustrate the framework with the effect of democracy on economic development, a question studied by \citet{acemoglu2019democracy} among others.
Here, $Y_{i,t}$ represents the logarithm of country $i$'s GDP per capita in year $t$, $D_{i,t}$ is a binary indicator of democracy, $\mathbf{X}_{i,t}$ may include time-varying exogenous factors such as annual precipitation and the discovery of oil, and $\mathbf{U}_{i}$ captures time-invariant unobservable characteristics, such as social norms or political culture. With $s=2$, the treatment histories $\mathbf{1}^{(t-2):t}=(1,1,1)$ and $\mathbf{0}^{(t-2):t}=(0,0,0)$ indicate that a country remained democratic or autocratic, respectively, from year $t-2$ through year $t$.

In this application, it is reasonable to expect carryover effects, since the consequences of democratization may persist for many years. Therefore, we can focus on estimands such as $\tau_t\!\left(\mathbf{1}^{(t-2):t},\mathbf{0}^{(t-2):t}\right)$, which measures the effect of remaining democratic throughout this three-year period on GDP per capita in year $t$ for countries that actually remained democratic. Likewise, $\tau_{[t]}\!\left(\mathbf{1}^{[t-2]:[t]},\mathbf{0}^{[t-2]:[t]}\right)$ measures the same effect in the $t$th year after democratization. When $s=0$, these estimands reduce to $\tau_t(1,0)$ and $\tau_{[t]}(1,0)$, corresponding to the contemporaneous effect of democracy. It is plausible that the effect of a given treatment history varies across countries and over time. For example, democratization may generate larger economic gains in countries with stronger institutions or greater social capital than in countries lacking these characteristics. 

In the data, some countries transition back from democracy to autocracy, resulting in treatment reversal. If attention is restricted to countries that remain democratic after democratization, however, the data instead follow a staggered adoption structure. The two identification assumptions correspond to different theories of democratization. Under sequential ignorability, a country's democratic status is allowed to depend on its past economic performance. This view is broadly consistent with the modernization theory of democratization \citep{lipset1959some}. Under sequential exogeneity, by contrast, democratization may depend on persistent country characteristics, such as social norms or historical institutions, but not on realized economic outcomes. This perspective is closer to the theory advanced by \citet{przeworski2000democracy}. In practice, the researcher often chooses between these assumptions based on substantive knowledge of the treatment assignment mechanism, although it is entirely plausible that both mechanisms jointly influence democratization.

\section{Identification in Three Settings}\label{ident}
This section studies identification under block adoption, staggered adoption, and treatment reversal, in that order. For each structure, we ask which variables can confound the effect of a treatment history and whether the effect is identified. Throughout this section and the rest of the paper, we assume that the data are generated from the outcome model in Equation~\eqref{eq:workhorse}.

\subsection{Block adoption}\label{design}
Block adoption, the classical DID setting in which all treated units adopt in one common period and keep the treatment, is the simplest structure in which carryover and feedback create identification problems. It is also the structure in which the role of each pre-treatment period is easiest to see. The sample is now divided into a treatment group, $\mathcal{T}$, and a control group, $\mathcal{C}$. Units in the control group are never treated, whereas units in the treatment group begin receiving the treatment in period $T_0+1$ and remain treated thereafter. Consequently, for any period $t \geq T_0+1$, the estimands in Equations~\eqref{eq:matt} and~\eqref{eq:matt-rt} reduce to
\begin{align}\label{eq:did-estimand}
    \tau_t = \tau_t\!\left(\mathbf{1}^{(T_0+1):t},\mathbf{0}^{(T_0+1):t}\right) = \tau_{[t]}\!\left(\mathbf{1}^{[1]:[t]},\mathbf{0}^{[1]:[t]}\right) = \E\!\left[\tau_{i,t}\!\left(\mathbf{1}^{(T_0+1):t},\mathbf{0}^{(T_0+1):t}\right)\mid i\in\mathcal{T}\right].
\end{align}

When feedback is absent, that is, when treatment assignment does not respond to past outcomes, the only remaining source of confounding is the unobserved component $\mathbf{U}_i'\beta_t$. Then, $\tau_t$ can be estimated consistently by methods based on IFE, such as the generalized synthetic control method (gsynth) \citep{Xu2017-kk} or the IFE imputation estimator \citep{LWX2022}. Parallel trends holds if, in addition, the unobserved component is additive, $\mathbf{U}_i'\beta_t=\alpha_i+\xi_t$, the autoregressive coefficients do not change over time, and each unit's outcome process starts at its long-run mean. DID based on the TWFE model is then also consistent for the effect in Equation~\eqref{eq:did-estimand}. This result continues to hold even in the presence of arbitrary carryover effects and heterogeneous treatment effects.\footnote{Under block adoption, the TWFE estimator is numerically identical to the nonparametric DID estimator, which captures the total effect generated by the realized treatment history, including any carryover effects. This equivalence breaks under general staggered adoption, as discussed below.}

In the presence of feedback, however, the data may exhibit the well-known ``Ashenfelter's dip'' \citep{Ashenfelter1978-en}, which manifests itself as a pre-trend prior to treatment onset and renders the DID estimator asymptotically biased. For example, a country may democratize in response to a severe economic crisis, thus GDP per capita declines before democratization occurs. A common remedy is to include LDVs in the model to account for the dependence of treatment assignment on past outcomes. However, this practice may itself introduce bias when carryover effects also exist.

To understand the problem, we first examine the treatment assignment mechanism implied by the block adoption structure. Here, treatment assignment occurs only once, in period $T_0+1$, which may correspond to the enactment of a policy, the outbreak of a war, or another critical juncture that permanently changes the treatment status. Before that period, all units are untreated, whereas afterward treatment status is fixed. Formally,
\[
\P(D_{i,t}=1\mid\mathbf C_{i,t})= \begin{cases} 0, & t\le T_0,\\
g\!\left(\mathbf C_{i,t}\right), & t=T_0+1,\\
\mathbf{1}\{i\in\mathcal T\}, & t>T_0+1, \end{cases}
\]
where $\mathbf{1}\{\cdot\}$ denotes the indicator function.

An immediate consequence is that the treatment history $\mathbf D_i^{1:(t-1)}$ cannot serve as a confounder. Before period $T_0+1$, every unit shares the same all-zero treatment history, so $\mathbf D_i^{1:(t-1)}$ carries no information about subsequent treatment assignment. After period $T_0+1$, treatment status is deterministic, and no further treatment assignment takes place. By the same reasoning, post-treatment outcomes cannot be confounders because they are realized only after treatment assignment has already been determined. Consequently, even in the presence of carryover effects, the most general set of confounders reduces to
\[
\mathbf C_{i,T_0+1}\subset \left(\mathbf Y_i^{1:T_0}, \mathbf{U}_i\right),
\]
and the set does not change after period $T_0+1$: the variables in $\mathbf C_{i,T_0+1}$ remain the confounders for every $t>T_0$, and no new ones arise.

Although controlling for pre-treatment outcomes may reduce the bias arising from feedback, including LDVs in the model necessarily conditions on post-treatment outcomes once $t>T_0+1$. Because these outcomes are themselves affected by previous treatments, they become mediators rather than confounders. Conditioning on them therefore induces post-treatment bias, a phenomenon which \citet{Robins2000-cg} call \emph{treatment-confounder feedback}, in a different sense of the word from ours, \citep{Robins2000-cg, Blackwell2013-ka, Blackwell2018-br}. Instead, the researcher should regard the variables in $\mathbf C_{i,T_0+1}$ as cross-sectional confounders and adjust for them throughout the post-treatment periods.

\subsection{Staggered adoption}\label{id-sa}
The block-adoption analysis extends naturally to the more general setting of staggered adoption, where units receive the treatment in different periods but remain treated thereafter. A natural estimand is then the relative-time treatment effect defined in Equation~\eqref{eq:matt-rt}. Let $T_{0i}$ denote the last untreated period for unit $i$, and let $\mathcal{T}_k=\{i:T_{0i}=T_k\}$ denote the cohort of units whose treatment begins immediately after period $T_k$. We assume that $T_0 = \min_{1\le i \le N}\{T_{0i}\}$ is sufficiently large. The estimand can be expressed as a weighted average of cohort-specific treatment effects:
\begin{align}
\tau_{[t]} = \tau_{[t]}\left(\mathbf{1}^{[1]:[t]},\mathbf{0}^{[1]:[t]}\right) = \sum_{k} \frac{|\mathcal{T}_k|}{\sum_{k'}|\mathcal{T}_{k'}|}\tau_{[t]}^{(k)},
\label{eq:sa-average}
\end{align}
where $\tau_{[t]}^{(k)}$ denotes the corresponding estimand for cohort $k$ defined in Equation~\eqref{eq:did-estimand}. Consequently, identifying the treatment effect under staggered adoption reduces to identifying the treatment effect separately within each cohort.

To estimate these cohort-specific effects, we pair each adoption cohort $\mathcal{T}_k$ with the units not yet treated in the evaluation period $t>T_k$ (relative period $[t]$). This comparison group, denoted $\mathcal{C}_{k,t}$, changes over time, since some of its members become treated in later periods. Each pair $(\mathcal{T}_k,\mathcal{C}_{k,t})$ mirrors the block-adoption structure of Section~\ref{design} through period $t$. In the staggered panel of Figure~\ref{fig:assignment}(b), with two adoption cohorts and two never-treated units, each adoption cohort forms a separate block-adoption panel together with the units not yet treated at its onset. The comparison group of each panel shrinks as its members adopt; Figure~\ref{fig:seq-balance} in Section~\ref{sa} shows this for one cohort. 

The treatment assignment mechanism underlying data with the structure of staggered adoption is slightly more complex. In each period after $T_0$, each not-yet-treated unit has a positive chance of selecting into the treatment. Therefore,
\[
\P(D_{i,t}=1\mid\mathbf C_{i,t})= \begin{cases}
0, & t \le T_0, \\
g\!\left(\mathbf C_{i,t}\right), & T_0 < t \le T_{0i}+1,\\
1, & t>T_{0i}+1, \end{cases}
\]
where $\mathbf C_{i,t} \subset \left(\mathbf Y_i^{1:(t-1)}, \mathbf{U}_i\right)$. To identify each $\tau_{[t]}^{(k)}$, we need to account for not only $\mathbf{U}_i$ and $\mathbf Y_i^{1:T_{k}}$ but also $\mathbf Y_i^{(T_{k}+1):(t-1)}$. Intuitively, units may leave the comparison group $\mathcal{C}_{k,t}$ due to the influence of $\mathbf Y_i^{(T_{k}+1):(t-1)}$, and this endogenous selection must be addressed. Algorithm~\ref{alg:stag} in Section~\ref{sa} shows how to do so when estimating the causal effects.

\subsection{Treatment reversal}\label{tr}
We now consider settings in which treatment status may reverse for some units. For such units, treatment assignment typically satisfies $0 < \P(D_{i,t}=1\mid\mathbf C_{i,t}) < 1$ in every period. Otherwise, treatment reversal could not occur. The set of confounders becomes $\mathbf C_{i,t} = \left(\mathbf{Y}_{i}^{1:(t-1)}, \mathbf{D}_{i}^{1:(t-1)}, \mathbf{U}_{i}\right)$ in the most general case. Compared with the staggered adoption setting, treatment histories and post-treatment outcomes may now act as confounders. Consequently, causal identification becomes substantially more challenging. 

The first challenge arises from the need to adjust simultaneously for treatment histories and the unobservable confounders. When carryover effects are heterogeneous, these two components generally interact. To illustrate, consider the DGP in Equation~\eqref{eq:workhorse} without outcome dynamics ($\gamma_t^{(\kappa)}=0$). For untreated observations from periods following treatment reversal, the outcome model becomes
\begin{equation}\label{eq:fe-model-u}
Y_{i, t} = f_t\left(\mathbf{D}_{i}^{1:(t-1)}, \mathbf{U}_{i}\right) + \mathbf{U}_{i}'\beta_t + \varepsilon_{i,t},
\end{equation}
where $f_t\left(\mathbf{D}_{i}^{1:(t-1)}, \mathbf{U}_{i}\right) = \sum_{\kappa=1}^{t - 1} \tau_{i, t}^{(\kappa)} D_{i, \kappa}$. Since we impose no restrictions on heterogeneous treatment effects, each $\tau_{i,t}^{(\kappa)}$ may depend arbitrarily on $\mathbf U_i$, and the function $f_t(\cdot)$ need not admit a low-dimensional representation. Consequently, both $f_t(\cdot)$ and $\mathbf U_i'\beta_t$ vary with the same latent confounders, making it difficult to disentangle the effects of past treatments from those of the unobservables. For example, in the democracy application, a country's current GDP may depend both on the lingering effects of the past history as a democracy and on persistent institutional or cultural factors that also shape democracy's impacts. Without additional restrictions, the researcher cannot reliably recover the latent confounders or accurately predict the counterfactual outcomes.

The second challenge arises when feedback is also present. After a reversal, post-treatment outcomes can drive later assignment, so they are confounders as well as mediators, and controlling for them creates the post-treatment bias described in Section~\ref{design}.
In general, therefore, the fully unrestricted DGP in Equation~\eqref{eq:workhorse} does not point-identify the effect under treatment reversal.

There are several possible ways to resolve these difficulties. The first is to exclude units that experience treatment reversal or redefine the treatment so that units remain treated once treatment is received. The resulting data follow a structure of staggered adoption, and the analysis of Section~\ref{id-sa} applies directly. In the democracy example, this amounts to studying the effect of the initial democratization rather than the effect of democracy more generally. Countries that later revert to autocracy stay coded as democracies; dropping them instead would condition the sample on a post-treatment event. This approach, however, comes at the cost of changing the estimand and may not be feasible in many applications where treatment reversal is common.

The second approach is to focus on the contemporaneous treatment effect while assuming that carryover effects are homogeneous or otherwise admit a low-dimensional representation \citep{agarwal2020synthetic}. Under these restrictions, the effects of past treatments and the latent confounders can be modeled separately, while conditioning on past outcomes does not introduce bias for the contemporaneous treatment effect. This strategy underlies many empirical applications, including the original analysis of \citet{acemoglu2019democracy}. Nevertheless, it relies on parametric assumptions that are often difficult to justify in practice. 

Finally, the researcher may assume that carryover effects are absent or disappear after a known number of periods. The panel can then be partitioned into treatment episodes and realigned according to the onset of each episode, allowing the design-robust estimators of Section~\ref{estimation} to be applied (Section~\ref{est-tr}). In practice, this assumption should be checked against the data whenever possible. For example, the researcher may test for carryover effects using the carryover test proposed by \citet{LWX2022}. If the test rejects the null of no carryover, the horizon at which the estimated carryover effects fade can inform the carryover length $L$ used to construct treatment episodes.\footnote{A test that does not reject is compatible with short-lived carryover but does not establish it, because the test may lack the power to detect small effects.}

\subsection{Summary of the three settings}\label{tab-designs}

Table~\ref{tab:designs} collects the results of this section. It lists, for each setting, the variables that can confound the effect of a treatment history and whether the effect is identified under the outcome model in Equation~\eqref{eq:workhorse}.

\begin{table}[!tp]
\centering
\caption{What can confound the effect of a treatment history, by setting}
\label{tab:designs}
\small
\begin{tabular}{>{\raggedright\arraybackslash}p{.14\linewidth}>{\raggedright\arraybackslash}p{.40\linewidth}>{\raggedright\arraybackslash}p{.38\linewidth}}
\toprule
Setting & What can confound & Identified? \\
\midrule
Block adoption & The latent confounders $\mathbf U_i$ and the pre-treatment outcomes $\mathbf Y_i^{1:T_0}$, at the single assignment period & Yes. Adjust for $\mathbf U_i$ and the last $q$ pre-treatment outcomes; post-treatment outcomes are mediators, not confounders \\
\addlinespace
Staggered adoption & For cohort $k$: $\mathbf U_i$ and $\mathbf Y_i^{1:T_k}$; and, because comparison units keep deciding whether to adopt, their outcomes after $T_k$ & Yes, if the comparison group is re-balanced each time some of its members adopt \\
\addlinespace
Treatment reversal & $\mathbf U_i$, past outcomes, and past treatments, which carry over and interact with $\mathbf U_i$; post-treatment outcomes can be both confounders and mediators & Not in general. Yes after (a) studying first onsets only, (b) restricting carryover to a low-dimensional form, or (c) a known carryover length $L$, which turns the panel into staggered episodes \\
\bottomrule
\end{tabular}
\end{table}

\section{Design-Robust Estimation}\label{estimation}
This section turns the identification results of Section~\ref{ident} into estimators. We first present the two-window IFE estimator, defined in the introduction, for block adoption and state its large-sample properties. We then extend it to staggered adoption and to treatment reversal, place it in a broader class of design-robust estimators, and discuss diagnostics.

\subsection{The two-window IFE estimator under block adoption}\label{est-block}
The discussion above suggests a simple estimation strategy. If the time-invariant confounder $\mathbf{U}_i$ were observed, existing methods, including matching, weighting, and regression adjustment, could directly control for $\mathbf{U}_i$ together with the recent pre-treatment outcomes $\mathbf Y_i^{(T_0-q+1):T_0}$, where the number $q$ of recent periods reflects the researcher's understanding of the feedback process and can be varied as robustness checks. In practice, however, $\mathbf{U}_i$ is unobserved and must first be recovered from pre-treatment data under an outcome model. The strategy therefore has two steps. The first estimates $\hat{\mathbf{U}}_i$, and the second adjusts for $\hat{\mathbf{U}}_i$ and $\mathbf Y_i^{(T_0-q+1):T_0}$ jointly to address confounding. Algorithm~\ref{alg:balance}, the two-window IFE estimator, estimates $\hat{\mathbf{U}}_i$ with an IFE model on periods $1,\ldots,T_0-q$ and controls for both sets of confounders by entropy balancing \citep{hainmueller2012entropy}. Balancing their means suffices because, under Equation~\eqref{eq:workhorse}, the mean of the untreated outcome is linear in these confounders.

\begin{figure}[!tp]
\centering
\caption{The two-window IFE estimator under block adoption}
\label{fig:two-window}
\includegraphics[width=.97\linewidth]{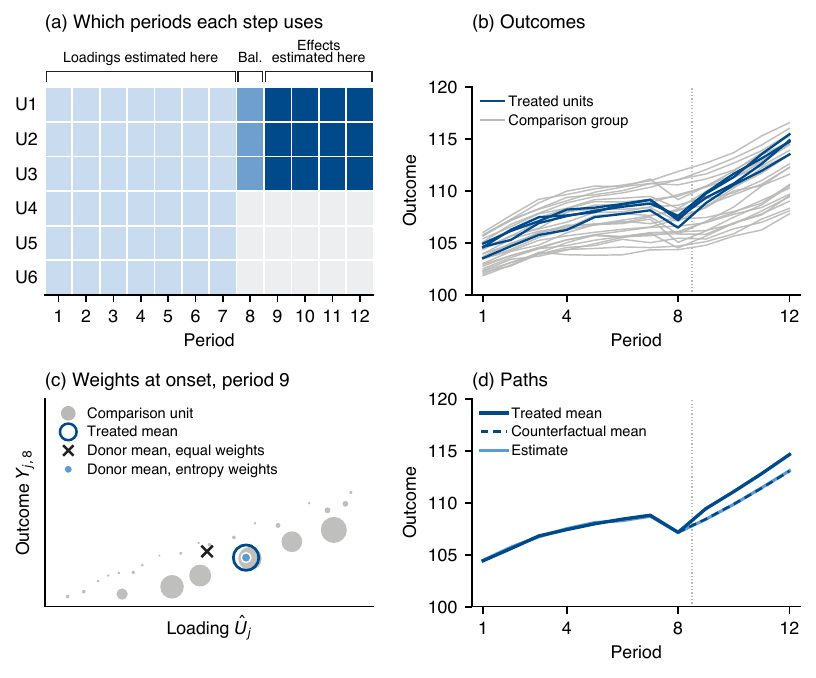} %
\par\smallskip
\begin{minipage}{.97\linewidth}\footnotesize\textit{Notes:} (a) Rows are units and columns are periods. U1--U3 adopt in period 9 ($T_0=8$, $q=1$). The loadings $\hat{\mathbf U}_i$ are estimated from periods 1--7, the outcome in period 8 is balanced (``Bal.''), and effects are estimated in periods 9--12. (b)--(d) A simulated panel with four treated units and 24 comparison units, in which the treated units have higher loadings and adopt right after a fall in their outcomes in period 8. (b) The outcome of every unit. (c) The comparison units, placed by their loading and their outcome in period 8, with dot area equal to the two-window IFE weight. The cross is the comparison mean with equal weights, and the dot the mean with the two-window IFE weights. (d) The treated units' mean outcome, their true untreated path, and the two-window IFE estimate of it.\end{minipage}
\end{figure}

The two steps use different pre-treatment periods for different jobs, as panel (a) of Figure~\ref{fig:two-window} shows. Selection may depend on the last $q$ pre-treatment outcomes, so these are balanced directly. The earlier periods, $1,\ldots,T_0-q$, are used only to learn the stable confounders, much as SC learns them from a long pre-treatment fit.

\LinesNotNumbered
\begin{algorithm}[t]
\caption{The two-window IFE estimator under block adoption}
\label{alg:balance}
\small

\textbf{Input:} a balanced panel $\{(Y_{i,t},D_{i,t})\}$ in which the units in $\mathcal T$ adopt in period $T_0+1$; the number $q$ of recent pre-treatment periods balanced directly; the number of factors $r$.

\vspace{0.5em}

\textbf{Step 1 (loadings).} Estimate the latent confounders $\mathbf{U}_i$ by fitting an IFE model with $r$ factors \citep{Bai2009-by} to the observations in periods $1,\ldots,T_0-q$, all of which are untreated, yielding estimates $\hat{\mathbf U}_i$, with $r$ chosen by how well this fit predicts the treated units' outcomes one period ahead (Supplementary Materials, Section~\ref{si-est-rank}).

\vspace{0.5em}

\textbf{Step 2 (balance).} Find weights $\{w_j\}_{j\in\mathcal C}$ solving
\[
\begin{aligned}
\min_{w_j}\quad
&\sum_{j\in\mathcal C}w_j\log w_j\\
&\text{s.t.}\quad \sum_{j\in\mathcal C}w_j=1, \frac1{|\mathcal T|}\sum_{i\in\mathcal T}\hat{\mathbf U}_i = \sum_{j\in\mathcal C}w_j\hat{\mathbf U}_j,\\
&\frac1{|\mathcal T|}\sum_{i\in\mathcal T}Y_{i,t} = \sum_{j\in\mathcal C}w_jY_{j,t}, \qquad T_0-q<t\le T_0.
\end{aligned}
\]

\vspace{0.5em}

\textbf{Step 3 (estimate).} For each $t>T_0$, estimate
\[
\hat\tau_{t}  = \frac1{|\mathcal T|}\sum_{i\in\mathcal T}Y_{i,t} - \sum_{j\in\mathcal C}w_jY_{j,t}.
\]

\vspace{0.5em}

\textbf{Step 4 (inference).} Delete one unit at a time, treated or comparison, keeping every other unit's entire time series, and repeat Steps 1--3 on each of the $N$ reduced panels. With $\hat\tau_{t}^{(-i)}$ the estimate without unit $i$ and $\bar\tau_{t}$ the mean of the $N$ estimates, the standard error of $\hat\tau_t$ is $\big\{\tfrac{N-1}{N}\sum_{i=1}^{N}\big(\hat\tau_{t}^{(-i)}-\bar\tau_{t}\big)^2\big\}^{1/2}$.
\end{algorithm}

Under Equation~\eqref{eq:workhorse}, Algorithm~\ref{alg:balance} is valid under either assignment mechanism, without the researcher knowing which one generated the data. Under the workhorse model, the conditional mean of the untreated outcome is \emph{linear} in the confounders. Weights that balance $\hat{\mathbf U}_i$ and the last $q$ pre-treatment outcomes therefore remove the entire systematic difference between treated and control units, whichever mechanism produced it. Under sequential ignorability, the balance on the recent pre-treatment outcomes does the work, under sequential exogeneity the balance on $\hat{\mathbf{U}}_i$ does, and mixtures of the two are covered the same way. We refer to this property as \emph{design robustness}, and Theorem~\ref{thm:design} states it formally.

Figure~\ref{fig:two-window} illustrates the estimator on a simulated panel in which selection runs through both confounders. The four treated units have higher loadings than most comparison units and adopt right after a fall in their outcomes in period 8 (panel b). With equal weights, the comparison group's mean loading is far below the treated units' (panel c). The two-window IFE weights match both the loading and the period-8 outcome, and the estimate stays within 0.04 of the true path (panel d).

\begin{thm}[Design robustness]
\label{thm:design}
Under block adoption, suppose (a) untreated outcomes follow Equation~\eqref{eq:workhorse}; (b) treatment assignment in period $T_0+1$ depends on $\mathbf U_i$, on the last $q$ pre-treatment outcomes, or on both, and otherwise on randomness independent of the potential outcomes, which covers sequential ignorability (Assumption~\ref{assum:si}), sequential exogeneity (Assumption~\ref{assum:se}), and any mixture of the two; (c) $N_1,N_0,T_0\to\infty$ with $q$ fixed and $\sqrt{N_1}\big(\sqrt{\log N/T_0}+N^{-1}\big)\to0$; and (d) the regularity conditions in the Supplementary Materials hold. Then, for every $t>T_0$,
\[
\hat\tau_{t}\;\xrightarrow{p}\;\tau_{t}
\qquad\text{and}\qquad
\sqrt{N_1}\big(\hat\tau_{t}-\tau_{t}\big)\;\xrightarrow{d}\;\mathcal{N}\big(0,\sigma_t^2\big),
\]
where $\sigma_t^2=V_{[t]}$ with $[t]=t-T_0$ is the asymptotic variance given in Theorem~\ref{thm:clt} of the Supplementary Materials.
\end{thm}

The proof is given in the Supplementary Materials (Section~\ref{proof-est1}), and inference proceeds by the delete-one-unit jackknife in Step 4 of Algorithm~\ref{alg:balance}. A unit bootstrap, which resamples treated and comparison units with replacement, is an alternative. In the simulation of Section~\ref{sim}, the jackknife's intervals cover the true effect at least as often as the bootstrap's in every setting, and it needs no random draws, so we use it for the two-window IFE estimator throughout. The two-window SC estimator of Section~\ref{est-class} keeps the bootstrap.

\subsection{Staggered adoption}\label{sa}
Section~\ref{id-sa} showed that, under staggered adoption, the comparison group of cohort $k$ is selected on outcomes realized after $T_k$, because its members keep deciding whether to adopt. To address this, Algorithm~\ref{alg:stag} modifies Step 2 of Algorithm~\ref{alg:balance} by computing the weights once at the cohort's onset and updating them in every period in which comparison units adopt. The update builds on the dynamic covariate balancing of \citet{viviano2026dynamic}, who construct weights period by period so that each period's history, reweighted by the previous period's weights, is balanced. Our update differs in what it balances, the loadings and the most recent outcomes, and in its objective, the entropy distance to the previous weights rather than the variance of the weights. We call it the two-window IFE estimator as well, since it reduces to Algorithm~\ref{alg:balance} under block adoption.

\LinesNotNumbered
\begin{algorithm}[!tbp]
\caption{The two-window IFE estimator under staggered adoption}
\label{alg:stag}
\small

\textbf{Input:} a panel with staggered adoption; the number $q$ of recent pre-treatment periods balanced directly; the number of factors $r$. Cohort $\mathcal T_k$ is the set of units whose treatment starts in period $T_k+1$, and $T_{\min}=\min_k T_k$, so that the first adoption in the panel is in period $T_{\min}+1$. Step 1 is run once; Steps 2--4 are run for each cohort.

\vspace{0.5em}

\textbf{Step 1 (loadings, once for all cohorts).} Estimate $\hat{\mathbf U}_i$ by fitting an IFE model with $r$ factors, $r$ chosen by one-period-ahead prediction (Supplementary Materials, Section~\ref{si-est-rank}), to periods $1,\ldots,T_{\min}-q$, the \emph{common window}, in which no unit is yet treated, using every unit observed in all of them. Every cohort uses these loadings. If the common window has $r$ or fewer periods, drop the earliest cohort and its units, recompute $T_{\min}$, and repeat (Supplementary Materials, Section~\ref{si-est-sa}).

\vspace{0.5em}

\textbf{Step 2 (onset balance).} Let $\mathcal C_{k,T_k+1}$ be the units untreated in period $T_k+1$. Compute weights $\{w_j^{(T_k+1)}\}_{j \in \mathcal{C}_{k,T_k+1}}$ by Step 2 of Algorithm~\ref{alg:balance}, with $T_0$ replaced by $T_k$.

\vspace{0.5em}

\textbf{Step 3 (update as comparison units adopt).} In each period $u = T_k+2, \dots, t$, units that become treated in period $u$ receive weight zero, and the weights of the remaining units solve
\[
\begin{aligned}
\min_{w_j}\quad
&\sum_{j\in\mathcal C_{k,u}}w_j\log\frac{w_j}{w_j^{(u-1)}}\\
\text{s.t.}\quad &\sum_{j\in\mathcal C_{k,u}}w_j=1, \qquad
\sum_{j\in\mathcal C_{k,u}}w_j\hat{\mathbf U}_j = \sum_{j\in\mathcal C_{k,u-1}}w_j^{(u-1)}\hat{\mathbf U}_j,\\
&\sum_{j\in\mathcal C_{k,u}}w_jY_{j,l} = \sum_{j\in\mathcal C_{k,u-1}}w_j^{(u-1)}Y_{j,l}, \qquad u-q\le l\le u-1,
\end{aligned}
\]
which yields $\{w_j^{(u)}\}_{j \in \mathcal{C}_{k,u}}$.

\vspace{0.5em}

\textbf{Step 4 (estimate).} For $[t]=t-T_k$, the cohort-specific estimate is
\[
\hat\tau_{[t]}^{(k)}  = \frac1{|\mathcal T_k|}\sum_{i\in\mathcal T_k}Y_{i,t} - \sum_{j\in\mathcal C_{k,t}}w_j^{(t)}Y_{j,t},
\]
and the overall estimate averages $\hat\tau_{[t]}^{(k)}$ over cohorts with the weights in Equation~\eqref{eq:sa-average}.

\vspace{0.5em}

\textbf{Step 5 (inference).} Delete one unit at a time and repeat Steps 1--4 on each reduced panel, keeping the common window and the set of cohorts fixed; the standard error is computed as in Step 4 of Algorithm~\ref{alg:balance}.
\end{algorithm}

Both sides of each balance constraint in Step 3 average the same variables and differ only in the weights. Each update therefore repairs only the change in the comparison group's composition. It need not track how the recent outcomes change over time, because outcome dynamics carry those changes forward in the same way for units with the same loadings and recent outcomes. If no unit becomes treated in period $u$, the constraints already hold at the previous weights and the update leaves them unchanged.

\begin{figure}[!t]
\centering
\caption{Sequential Balancing under Staggered Adoption}
\label{fig:seq-balance}
\includegraphics[width=.82\linewidth]{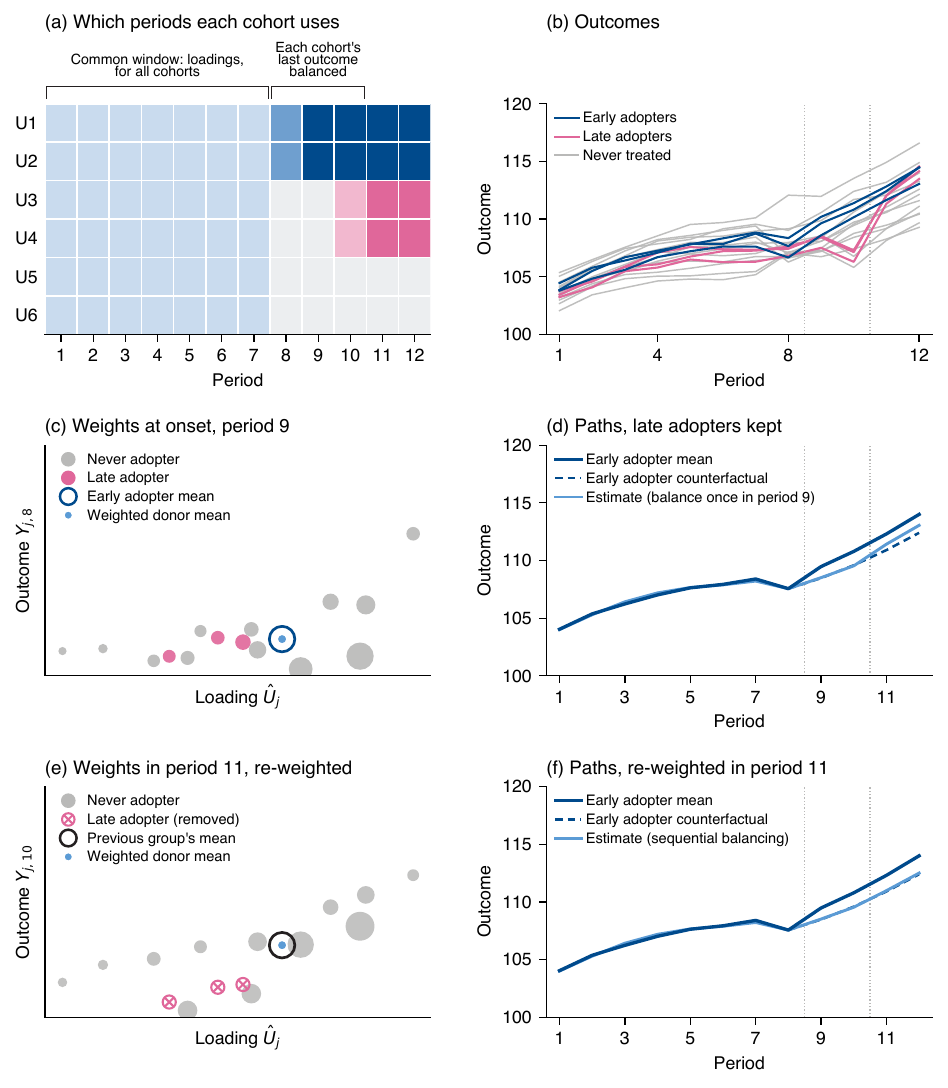} %
\par\smallskip
\begin{minipage}{.97\linewidth}\footnotesize\textit{Notes:} (a) The staggered panel of Figure~\ref{fig:assignment}(b): U1 and U2 adopt in period 9, U3 and U4 in period 11, and U5 and U6 are never treated ($q=1$). The loadings of every cohort are estimated once, on the common window (periods 1--7), and each cohort balances its last pre-treatment period, period 8 for U1 and U2 and period 10 for U3 and U4. (b)--(f) A simulated panel with the design of (a) and more never-treated units: three early adopters start treatment in period 9, three late adopters in period 11, and twelve units are never treated. One loading is estimated on periods 1--7. (b) The outcome of every unit. In (c) and (e), each comparison unit is placed by its loading and its last pre-treatment outcome, the two quantities the weights balance, and dot area is its weight. (c) The weights computed at the early adopters' onset. (e) The weights after the update in Step 3 of Algorithm~\ref{alg:stag} in period 11, when the late adopters leave the comparison group. The black ring is the previous comparison group's mean. (d) and (f) show the early adopters' mean outcome, their counterfactual (the true untreated path) and the estimate (the weighted mean outcome of the comparison units). In (d), the weights computed in period 9 are kept after the late adopters start treatment. In (f), they are updated in period 11. Dotted lines mark the two onsets.\end{minipage}
\end{figure}

Figure~\ref{fig:seq-balance} traces one update in a small simulated panel with the design of panel (a) and more never-treated units, whose outcomes panel (b) shows. Three early adopters start treatment in period 9, three late adopters start in period 11, and twelve units are never treated. At the early adopters' onset, the comparison group contains both the late adopters and the never-treated units, and the entropy weights move its weighted mean onto the early adopters' mean in $\hat{\mathbf U}_j$ and $Y_{j,8}$ (panel c). In period 11, the late adopters, which together carry 15\% of the weight, start treatment. If the weights computed in period 9 were kept, their treated outcomes would enter the estimate, which would then lie 0.51 above the early adopters' counterfactual in period 11 and 0.65 above it in period 12, more than a third of the true effects of 1.4 and 1.6 (panel d).

Step 3 instead removes the late adopters and reweights the never-treated units to match the previous comparison group, the late adopters included, on $\hat{\mathbf U}_j$ and $Y_{j,10}$ (panel e). The late adopters had lower loadings on average and, after a fall in period 10, lower outcomes, so the update moves weight toward the never-treated units whose outcomes also fell in that period. The early adopters' own mean cannot serve as the target, because their outcomes in periods 9 and 10 are already treated. The previous comparison group can, because through period 10 it tracks the early adopters' untreated path, and whether a unit adopts in period 11 depends only on its loadings and its outcomes through period 10. With the updated weights, the estimate stays within 0.10 of the counterfactual in periods 11 and 12 (panel f).

When no unit in $\mathcal{C}_{k,T_k+1}$ becomes treated before period $t$, the sequence of weights collapses to its first element, and Steps 2--4 reduce to Steps 2--3 of Algorithm~\ref{alg:balance}, with the loadings of the common window; the estimator under staggered adoption is then a weighted average of the estimators from several block-adoption panels. In general, the updates are what the time-varying composition of $\mathcal{C}_{k,t}$ requires.

The design robustness result also extends. Within a cohort, treatment assignment no longer occurs only once. Take-up decisions arrive in every period, so the comparison group is selected on outcomes realized after $T_k$. What preserves the result is that each decision can depend only on the confounders realized by the time it is made --- the period-by-period analogue of sequential ignorability and sequential exogeneity --- and each update in Step 3 of Algorithm~\ref{alg:stag} re-balances exactly those confounders. Theorem~\ref{thm:sa} in the Supplementary Materials (Section~\ref{proof-sa}) shows that, under no anticipation (Section~\ref{setup}) and when the regularity conditions hold in every round, each cohort-specific estimator is consistent and asymptotically normal whichever assignment rule holds, and the weighted average is consistent for the overall effect. The proof covers loadings fitted once, on the periods before the first adoption in the panel, where every outcome is untreated. When the first adoption comes early, this common window is short, the loadings are estimated with more error, and the estimator is more biased. Section~\ref{si-est-sa} of the Supplementary Materials discusses this cost and the choice of window.

\subsection{Treatment reversal}\label{est-tr}
\begin{figure}[!tp]
\centering
\caption{Treatment episodes under reversal}
\label{fig:tr-realigned}
\includegraphics[width=.97\linewidth]{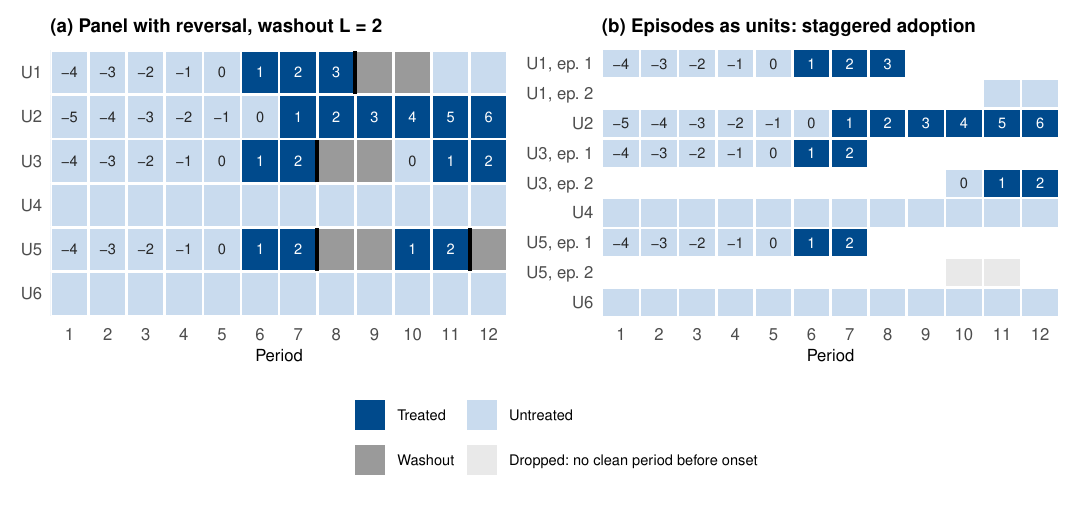}
\par\smallskip
\begin{minipage}{.97\linewidth}\footnotesize\textit{Notes:} (a) The panel with reversal of Figure~\ref{fig:assignment}(c). Black bars mark reversals; with $L=2$, the first two untreated periods after each reversal are discarded. (b) Each episode as a unit, in calendar time. U3's second episode keeps one clean period, period 10, before its onset. U5's second episode has none, because the deletion takes both untreated periods before it, so it is dropped. U1's second episode never starts a treatment spell and serves only as comparison observations.\end{minipage}
\end{figure}

In the absence of carryover, the panel dataset can be partitioned into a collection of \emph{treatment episodes}. An episode starts in the first period of the panel or in a reversal period, the first untreated period after a treatment spell, and ends in the period before the next reversal or in the last period of the panel. Each episode therefore contains at most one untreated stretch followed by at most one treatment spell, as illustrated in panel (a) of Figure~\ref{fig:tr-realigned}. When carryover is assumed to last for at most $L$ periods, the first $L$ untreated periods after each reversal are discarded (Supplementary Materials, Section~\ref{episodes}).

Each treatment episode is then treated as a separate unit, observed in calendar time, and its effects are indexed by time since its own onset. As panel (b) of Figure~\ref{fig:tr-realigned} shows, the resulting panel has the structure of staggered adoption. Each episode enters the sample once. Treatment begins at relative period $[1]$ and remains on throughout the remainder of the episode. Algorithm~\ref{alg:stag} then applies to the realigned panel, with two adjustments (Supplementary Materials, Section~\ref{episodes}). First, the loadings are fitted once per original unit, on the periods before the first adoption in the panel, as in Step 1 of Algorithm~\ref{alg:stag}, and every episode inherits the loadings of its unit; the two routes thus share one rule for the loadings. Second, at each horizon the onset balance targets the episodes still treated at that horizon. The jackknife leaves out an original unit with all its episodes.

The resulting staggered adoption structure can in turn be decomposed into a collection of block-adoption structures, exactly as described in Section~\ref{id-sa}. Consequently, the overall estimator is obtained by aggregating the corresponding episode-specific estimates, and the design robustness result extends to this setting when the direct carryover ends within $L$ periods, the loadings are fitted on periods before the first adoption in the panel, and treated episodes do not end their spells in response to shocks after the onset (Corollary~\ref{cor:ep} in the Supplementary Materials, Section~\ref{proof-tr}). Because spells can end, the treated group at relative period $[t]$ is the set of episodes still treated at $[t]$, so the estimand may refer to a different population at each horizon. Carryover that travels through outcome dynamics need not end within $L$ periods, because the balancing step adjusts for the recent outcomes that carry it. Figure~\ref{fig:seq-balance} shows the same decomposition for a staggered panel. The applications below do not use this route with the two-window IFE estimator.

\subsection{A class of design-robust estimators}\label{est-class}
Algorithm~\ref{alg:balance} implements a general principle, which is to learn a representation of the stable confounding from periods $1,\ldots,T_0-q$ and to balance it together with the last $q$ pre-treatment outcomes. The representation need not come from a factor model. The \emph{two-window SC estimator} (Algorithm~\ref{alg:sdid}) learns it implicitly, by balancing the outcome path in periods $1,\ldots,T_0-q$ approximately while balancing the last $q$ outcomes exactly. A ridge penalty $\lambda$ on the weights keeps them from fitting the noise in the early path; we set it by the rule of \citet{Arkhangelsky2021-sdid}. The exact constraints on the last $q$ outcomes are what distinguish it from SDID. Its properties are derived in the Supplementary Materials (Section~\ref{proof-est2}).

\begin{algorithm}[t]
\caption{The two-window SC estimator under block adoption}
\label{alg:sdid}
\small

\textbf{Input:} a balanced panel $\{(Y_{i,t},D_{i,t})\}$ in which the units in $\mathcal T$ adopt in period $T_0+1$; the number $q$ of recent pre-treatment periods balanced directly.

\vspace{0.5em}

\textbf{Step 1 (penalty).} Let $\hat\sigma$ be the standard deviation of the first differences $Y_{j,t}-Y_{j,t-1}$ of the comparison units over periods $2,\ldots,T_0-q$. Set $\lambda=\zeta^2(T_0-q)$ with $\zeta=|\mathcal T|^{1/4}\,\hat\sigma$.

\vspace{0.5em}

\textbf{Step 2 (balance).} Find weights $\{w_j\}_{j\in\mathcal C}$ solving
\[
\begin{aligned}
\min_{w_j}\quad
&\Big\|\frac1{|\mathcal T|}\sum_{i\in\mathcal T}\mathbf{Y}_i^{1:(T_0-q)}-\sum_{j\in\mathcal C}w_j\,\mathbf{Y}_j^{1:(T_0-q)}\Big\|_2^2+\lambda\sum_{j\in\mathcal C}w_j^2\\
&\text{s.t.}\quad \sum_{j\in\mathcal C}w_j=1,\ \ w_j\ge0, \\
&\frac1{|\mathcal T|}\sum_{i\in\mathcal T}Y_{i,t} = \sum_{j\in\mathcal C}w_jY_{j,t}, \qquad T_0-q<t\le T_0.
\end{aligned}
\]

\vspace{0.5em}

\textbf{Step 3 (estimate).} For each $t>T_0$, estimate
\[
\hat\tau_{t}  = \frac1{|\mathcal T|}\sum_{i\in\mathcal T}Y_{i,t} - \sum_{j\in\mathcal C}w_jY_{j,t}.
\]

\vspace{0.5em}

\textbf{Step 4 (inference).} Resample units with replacement, keeping each unit's entire time series, and repeat Steps 1--3 on every draw. The standard deviation of the draws is the standard error of $\hat\tau_t$.
\end{algorithm}

Design robustness is not limited to new estimators. An existing method inherits the property whenever it adjusts, explicitly or implicitly, for the maximal set of confounders the setting can generate. Methods that balance the pre-treatment outcome history, such as SC and SDID, have it when they balance the last $q$ pre-treatment outcomes exactly, or with an imbalance that vanishes fast enough. SDID as proposed does not: its penalty spreads the weights, so the recent outcomes are balanced only approximately and part of the selection on them remains. Adding exact constraints on the last $q$ outcomes, as Algorithm~\ref{alg:sdid} does, restores the property.

\subsection{Diagnostics}\label{est-check}

Two checks help a researcher judge whether the assumptions behind the two-window IFE estimator are plausible in a given application. The first uses a placebo outcome, a variable $W_{i,t}$ that treatment should not affect but that may depend on the same stable confounders as the outcome, such as the outcome of a group the treatment does not target. We keep the weights that the estimator fits to the outcome of interest and compute, in each period after onset, the gap between the treated mean of $W_{i,t}$ and its weighted comparison mean, averaged across cohorts as in Equation~\eqref{eq:sa-average}. Suppose that, without treatment, $W_{i,t}=\mathbf U_i'\delta_t+\eta_{i,t}$, where $\delta_t$ gives the effect of the stable confounders on $W_{i,t}$ in period $t$ and $\eta_{i,t}$ is the rest, and that the mean of $\eta_{i,t}$ given the balanced variables is the same linear function of them for treated and comparison units. Then the gaps estimate zero, because weights that balance the loadings also balance $\mathbf U_i'\delta_t$, and weights that balance the balanced variables also balance any linear function of them. A gap therefore signals that the weights miss something that drives both treatment and $W_{i,t}$, such as a stable trait that the estimated loadings do not capture or a trend that the comparison units do not share. The check cannot detect selection on shocks to the outcome of interest alone. It also needs a variable that treatment leaves unchanged, which not every data set contains. We report the gaps with their jackknife standard errors, together with the same gaps before onset.

The second check compares estimators. The FE imputation estimator \citep{BJS2021, LWX2022} and the IFE imputation estimator \citep{LWX2022} allow selection on stable confounders only, and sequential-ignorability-only (SI-only) balancing, which balances the last $q$ outcomes without loadings, allows selection on recent outcomes only. If the two-window IFE estimate agrees with IFE imputation but not with SI-only balancing, selection on the stable confounders is the likelier channel; if it agrees with SI-only balancing but not with IFE imputation, selection on recent outcomes is. Agreement among all three is what one would expect when neither channel is strong. These comparisons are informal, because each pattern is compatible with more than one assignment rule, and a test that does not reject is not evidence that a channel is absent.

\section{Simulation Evidence}\label{sim}
We use simulations to compare the two-window IFE estimator with common alternatives when selection depends on latent confounders, on recent outcomes or on both, in panels with outcome dynamics and carryover. The outcome follows the workhorse model~\eqref{eq:workhorse} with two latent factors and a coefficient of 0.8 on the lagged outcome. The effect varies with $\mathbf U_i$ and carries over with geometric decay, so the true effect grows with the horizon and differs across regimes (from \simTruthOneU{} to \simTruthFiveU{} under selection on the factor, \simTruthOneY{} to \simTruthFiveY{} under selection on the recent outcome). In the main design, $N=500$ units are observed for $T_0=60$ periods before treatment, and we evaluate the first five periods after it starts. Assignment follows a logistic model in three regimes: selection on the latent factors only, on the last pre-treatment outcome only, and on both. Two further arms shorten the history to $T_0=30$ and $T_0=10$. Each regime has \simReps{} replications, and the full specification is in the Supplementary Materials (Section~\ref{si-sim-setup}).

We compare seven estimators. The two-window IFE estimator (Algorithm~\ref{alg:balance}) estimates $r=2$ factors from periods $1,\ldots,T_0-q$ and balances the last $q=3$ outcomes. Two is the true number here, because $\mathbf U_i$ has two components. The first factor, $1+0.03\,t$, acts as a unit effect with a trend and counts as one of the two. Choosing $r$ by how well the fit of Step~1 predicts the treated units' own pre-treatment outcomes (Supplementary Materials, Section~\ref{si-est-rank}) seldom finds two when $T_0$ is 30 or 60 and most often chooses four. The idiosyncratic shocks are persistent, with an autoregressive coefficient of 0.8, so a unit's own past shocks predict its next outcome, and an extra factor can capture part of that persistence. Bias and jackknife coverage are nevertheless close to those at the true $r$.
 With overlap between treated and comparison units, an extra factor only adds a balance constraint that the weights can meet, so it costs some precision but little bias. 
The two-window SC estimator (Algorithm~\ref{alg:sdid}) balances the same three outcomes exactly and the earlier outcome path approximately, and SI-only balancing balances the three outcomes without the factors. The others are FE imputation \citep{BJS2021, LWX2022}, IFE imputation with $r=2$ \citep{LWX2022}, IFE imputation with the lagged outcome as a covariate (IFE imputation + LDV), and SDID \citep{Arkhangelsky2021-sdid}. Figure~\ref{fig:sim} plots the bias at each horizon, and Table~\ref{tab:sim} in the Supplementary Materials reports bias, root mean squared error (RMSE) and coverage.

In the main design, each estimator fails where its assumption fails, and the two-window IFE estimator does not fail in any regime. Its largest bias is \simTwoMaxAbsBiasY{} under selection on the recent outcome, \simTwoMaxAbsBiasUY{} under selection on both, and \simTwoMaxAbsBiasU{} under selection on the factor, at most \simTwoMaxRelBias\% of the true effect at the same horizon. The last comes from estimating $\mathbf U_i$ from a common window of finite length. It disappears when the true loadings replace the estimated ones, and with estimated loadings it roughly halves each time $T_0$ doubles (Supplementary Materials, Section~\ref{si-sim-bias}, and Proposition~\ref{prop:finite}). It is zero when assignment is logistic in the recent outcomes alone. IFE imputation is nearly unbiased when selection runs through the factor (largest bias \simIfectMaxAbsBiasU{}) but overshoots when it runs through the recent outcome (up to \simIfectMaxAbsBiasY{}). SI-only balancing shows the opposite pattern. It is nearly unbiased under selection on the recent outcome (\simSiMaxAbsBiasY{}) and biased under selection on the factor (up to \simSiMaxAbsBiasU{}). FE imputation is biased by several units in every regime, because the factors are not additive. IFE imputation + LDV conditions on post-treatment outcomes after the first horizon, and by the fifth it loses \simLdvLostMin\%--\simLdvLostMax\% of the true effect. SDID is biased in every regime, by \simSdidMinBias{} to \simSdidMaxBias{}, because its regularized weights balance neither the factors nor the recent outcomes exactly. The two-window SC estimator removes the bias from selection on the recent outcome (largest bias \simSdtMaxAbsBiasY{}). Under selection on the factor its largest bias, \simSdtMaxAbsBiasU{}, lies between those of the two-window IFE estimator and SDID, because its penalized fit to the early outcome path balances the factors less closely than an explicit first stage.

\begin{figure}[!tp]
\centering
\caption{Simulation: bias by horizon}
\includegraphics[width=0.97\textwidth]{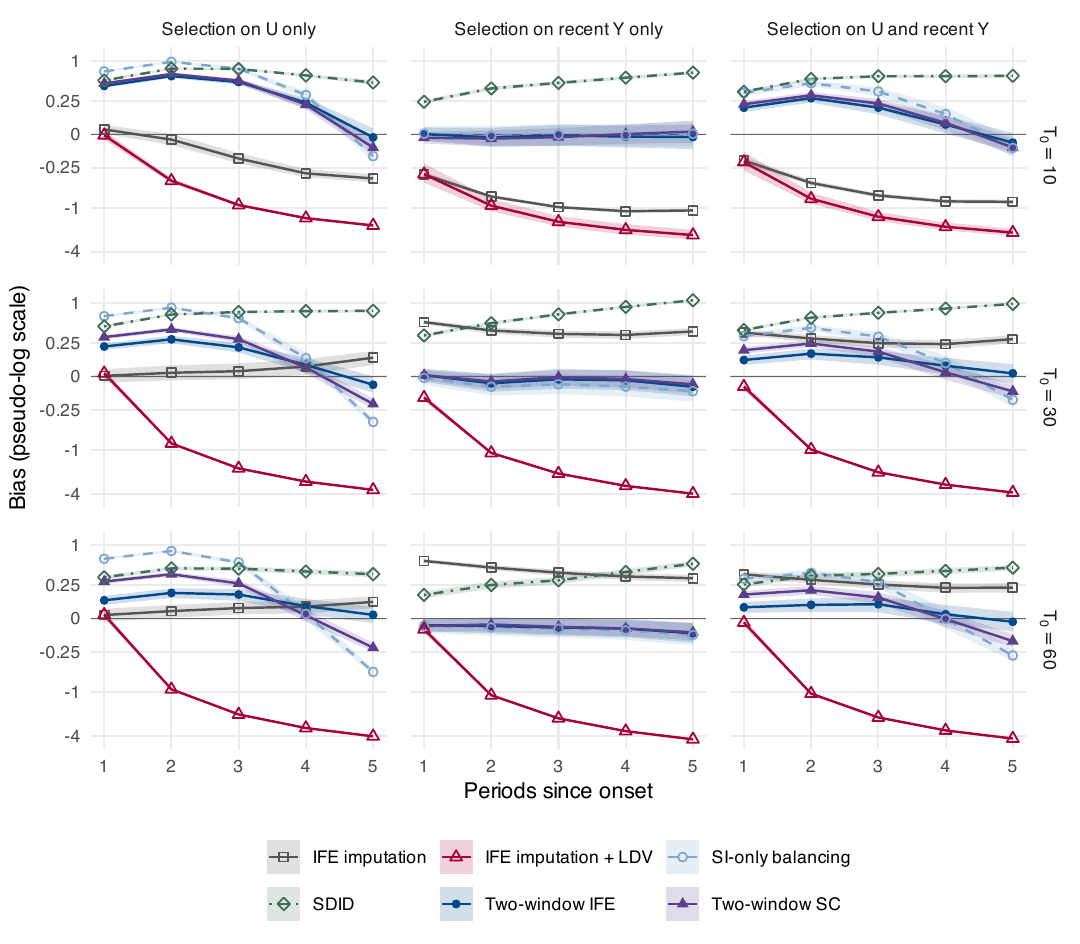}
\label{fig:sim}
\par\smallskip
\begin{minipage}{.97\linewidth}\footnotesize\textit{Notes:} Average estimate minus the true effect over about \simReps{} replications per regime (a few fewer where an estimator failed to fit), by periods since onset; bands are 95\% Monte Carlo intervals. The vertical axis is linear near zero and logarithmic beyond about $\pm 0.25$. Rows differ in the length of the pre-treatment history, $T_0=10$, $30$ and $60$ (the main design). FE imputation, biased by several units in every regime, is omitted from the figure and reported in Table~\ref{tab:sim}. \end{minipage}
\end{figure}

Inference for the two-window IFE estimator is close to nominal but not exact. In a rerun of the main design with \simJkReps{} replications per regime, the jackknife's 95\% intervals cover the true effect in \simTwoCoverJkMinU\%--\simTwoCoverJkMaxU\%, \simTwoCoverJkMinY\%--\simTwoCoverJkMaxY\% and \simTwoCoverJkMinUY\%--\simTwoCoverJkMaxUY\% of replications in the three regimes. In all \simJkCells{} combinations of regime, horizon and $T_0\in\{10,30,60\}$, they cover at least as often as the unit bootstrap's (Supplementary Materials, Section~\ref{si-sim-setup}).

Design robustness is a large-$T_0$ property. With $T_0=10$ (top row of Figure~\ref{fig:sim}), the factors are estimated from seven periods. Under selection on the recent outcome, the two-window IFE estimator stays nearly unbiased (largest bias \simTwoMaxAbsBiasYShort{}), while IFE imputation is biased by up to \simIfectMaxAbsBiasYShort{}. Under selection on the factor, however, the factors are estimated poorly, and the two-window IFE estimator loses part of its protection. Its largest bias is \simTwoMaxAbsBiasUShort{}, between IFE imputation (\simIfectMaxAbsBiasUShort{}) and SI-only balancing (\simSiMaxAbsBiasUShort{}), and its bootstrap intervals under-cover at the first horizons (coverage as low as \simTwoCoverMinUShort\%). Short histories are common in applications, including the \gsWinLen{}-cycle common window of Grumbach and Sahn in Section~\ref{app}, so the factor step's precision deserves attention there.

In staggered-adoption simulations in which every untreated unit may adopt in response to its own recent outcome, Algorithm~\ref{alg:stag} is nearly unbiased when the first adoption leaves a long common window (largest bias \simFComBias{}, jackknife coverage \simFComCovJkMin\%--\simFComCovJkMax\%). When the first adoption comes early, the common window is short and the estimator is biased (Supplementary Materials, Section~\ref{si-sim-setup} and Table~\ref{tab:stag-sim}).

\section{Applications}\label{app}

We revisit two published studies. In the EDR study of \citet{Xu2017-kk}, states adopt the law and keep it, so the data have staggered adoption as observed. In \citet{grumbach2020race}, treatment reverses, and we first take route (a) of Section~\ref{tr}, studying first onsets, which puts the study in the staggered-adoption row of Table~\ref{tab:designs}. The diagnostics of Section~\ref{est-check} play out differently in the two studies. In the EDR study, FE imputation shows a pre-trend, and the estimators that allow for factors or for selection on recent turnout agree. In \citet{grumbach2020race}, all estimators agree, neither of two placebo outcomes shows a significant gap, and the carryover test supports also using the full sample with reversal, route (c).

\subsection{Election Day registration and turnout}\label{app-edr}\label{app-ab}
We first revisit the effect of EDR laws on voter turnout, the example of \citet{Xu2017-kk}. EDR lets eligible citizens register when they vote. The data cover the presidential elections from 1920 to 2012 in \edrStates{} states. As in \citet{Xu2017-kk}, Alaska and Hawaii, which became states in 1959, and North Dakota, which requires no registration, are excluded. The outcome $Y_{i,t}$ is turnout, the ballots cast as a percentage of the voting-age population. Nine states adopted EDR and kept it. Maine, Minnesota and Wisconsin first used it in the 1976 election, Idaho, New Hampshire and Wyoming in 1996, Iowa and Montana in 2008, and Connecticut in 2012 (Supplementary Materials, Figure~\ref{fig:edr-treat}). Treatment never reverses, so the data have staggered adoption as observed. We estimate the effect in the first two elections with EDR, averaged over the same treated states in both elections, as in Equation~\eqref{eq:sa-average}. Connecticut has only one election with EDR, so we leave it out, which leaves \edrTreated{} treated states in \edrCohorts{} cohorts and \edrControls{} states without EDR.

\begin{figure}[!tp]
\caption{Effect of EDR on turnout} \label{fig:edr-dynamics}
\centering
\includegraphics[width=.8\linewidth]{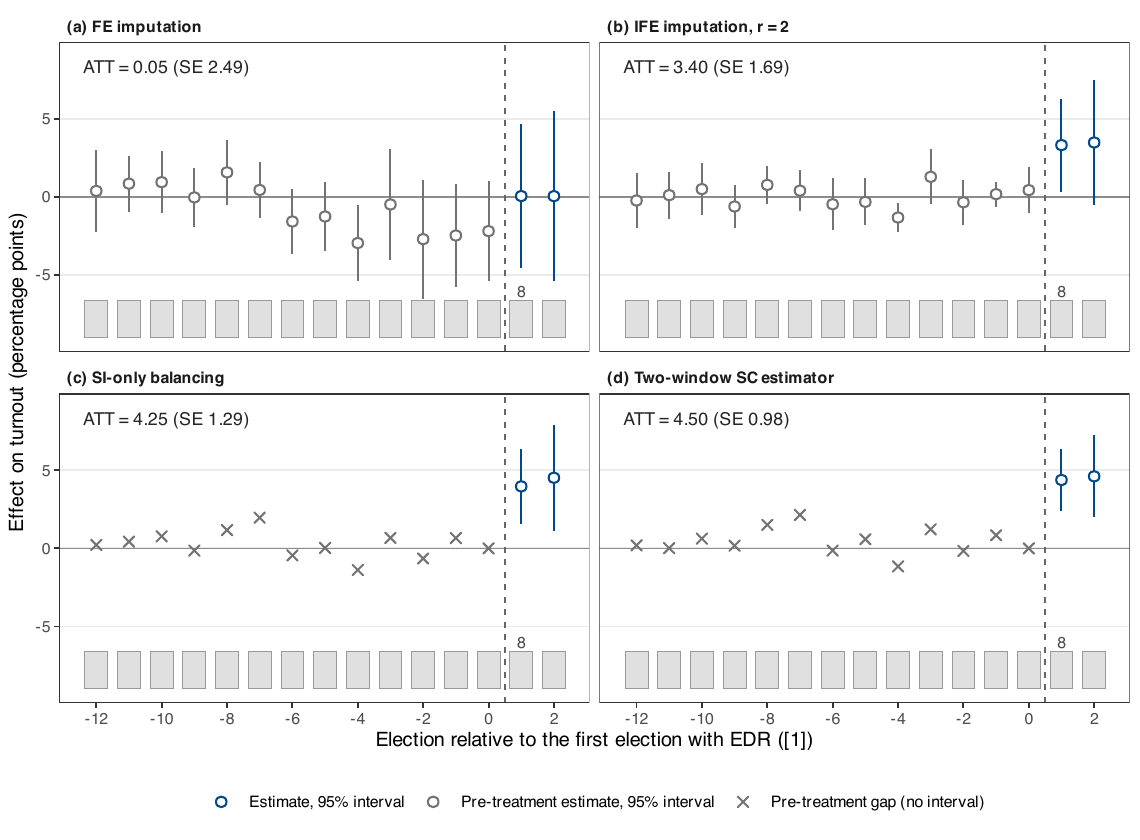}
\par\smallskip
\begin{minipage}{.97\linewidth}\footnotesize\textit{Notes:} Each panel plots the estimated effect on turnout, in percentage points, by presidential election relative to the first election with EDR, $[1]$, for the same \edrTreated{} treated states. (a) FE imputation; (b) IFE imputation with two factors; (c) SI-only balancing with $q=1$; (d) the two-window SC estimator with $q=1$. ATT is the effect averaged over $[1]$ and $[2]$, with its standard error. Circles are estimates, and segments are 95\% intervals, from a unit bootstrap with 500 draws in (a) and (b) and from the jackknife in (c) and (d). In (c) and (d), crosses are pre-treatment gaps, the treated mean minus the comparison mean under the estimator's weights, averaged across cohorts in proportion to their size. The gap in $[0]$ is zero by construction, because the weights balance that election; the gaps in earlier elections are not. In (d), the weights also fit the earlier elections approximately, so these gaps show the quality of that fit. The gaps are not effect estimates, so they carry no interval. Bars count the treated states.\end{minipage}
\end{figure}

We compare five estimators. Figure~\ref{fig:edr-dynamics} shows FE imputation, IFE imputation, SI-only balancing and the two-window SC estimator, and the text reports the two-window IFE estimator. The two-window IFE estimator (Algorithm~\ref{alg:stag}) balances each cohort's last pre-treatment election ($q=1$), with comparison states not yet treated, and fits the loadings once on the \edrWinLen{} elections \edrWinFirst--\edrWinLast{}. The common window stops before 1972, the last election before the first adoption, which the first cohort balances, so no cohort is dropped. We choose the number of factors $r$ by predicting one election ahead with the same fit as Step~1 (Supplementary Materials, Section~\ref{si-est-rank}). No state is treated inside the common window, so each treated state can be left out of the principal-components fit in turn, together with its cohort. Its loadings are then fitted on its earlier elections in the common window, and the next election is predicted. Among $r\in\{1,2,3\}$, $r=1$ has the smallest mean squared prediction error (\edrFwdOne{}, \edrFwdTwo{} and \edrFwdThree{}, with \edrFwdPreds{} predictions per state). The rule still selects $r=1$ when $r$ may go up to 5. Each state's single loading is close to its average turnout in the common window. The factor that multiplies it changes across elections, so the gap between states with high and low turnout can change over time, as the gap between Southern and other states did in the 1960s. Scoring all \edrStates{} states rather than the treated ones selects $r=\edrFwdAllR{}$, which gives an average effect of \edrRtwoAtt{} (Supplementary Materials, Table~\ref{tab:edr-grid}). SI-only balancing uses the same comparison states and the same election without the loadings. The two-window SC estimator (Algorithm~\ref{alg:sdid}) needs no choice of $r$. For each cohort, it balances the last pre-treatment election exactly and the earlier elections from 1920 approximately (Supplementary Materials, Section~\ref{si-app-edr}). FE imputation and IFE imputation use the same \edrTreated{} treated states. IFE imputation includes a state effect, so its $r$ counts the factors beyond it. We choose its $r$ by the same one-election-ahead prediction, with its own fits refitted at each cutoff. The rule selects $r=\edrIfeFwdR{}$ (mean squared prediction errors \edrIfeFwdOne{}, \edrIfeFwdTwo{} and \edrIfeFwdThree{} for $r=1$, 2 and 3), the number of factors that cross-validation selected in \citet{Xu2017-kk}. For FE and IFE imputation, inference uses a unit bootstrap with 500 draws. For the three balancing estimators, it uses the jackknife of Algorithm~\ref{alg:stag}, which leaves out one state at a time. We do not use the unit bootstrap of Algorithm~\ref{alg:sdid} for the two-window SC estimator, because Iowa's turnout in 2004, the 2008 cohort's last election before EDR, was \edrIaTurnout\%, above that of every comparison state (at most \edrDonorMax\%). The weights are nonnegative, so they cannot match a cohort mean above every comparison state's turnout. Of 500 draws, \edrScBootFail{} fail to balance, most of them because the draw contains Iowa twice.

FE imputation shows a pre-trend. In the six elections before adoption its pre-treatment estimates are all negative, from \edrFePreMin{} to \edrFePreMax{}, and the one in $[\edrFePreSigT]$, five elections before the first with EDR, is significant at the 5\% level (\edrFePreSig{}, standard error \edrFePreSigSe{}). Its estimate of the effect in the first two elections with EDR is \edrFeAtt{} (standard error \edrFeSe{}), close to the TWFE estimate of 0.87 (standard error 3.01) in \citet{Xu2017-kk}. IFE imputation with two factors brings its pre-treatment estimates within \edrIfePreMaxAbs{} points of zero, although the one in $[\edrIfePreSigT]$ is still significant (\edrIfePreSig{}, standard error \edrIfePreSigSe{}), and gives \edrIfeAtt{} (\edrIfeSe{}). SI-only balancing gives \edrSiAtt{} (\edrSiSe{}). The two-window IFE estimator gives \edrTwoAtt{} (\edrTwoSe{}), with \edrTwoOne{} and \edrTwoTwo{} in the first and second elections, and the two-window SC estimator gives \edrScAtt{} (\edrScSe{}). The pre-treatment gaps of the three balancing estimators are within about two points. Across the sensitivity grid in the Supplementary Materials ($q\in\{1,2,3\}$, $r\in\{0,1,2\}$), the average effect ranges from \edrGridMin{} to \edrGridMax{}, and \edrGridSig{} of the \edrGridN{} estimates are significant at the 5\% level. In \edrGridUnbal{} of the \edrGridN{}, entropy balancing cannot match at least one small cohort exactly, usually because its states lie outside the range of the comparison states. The estimate then uses the weights that come closest, and the table lists these cohorts.

The data contain no outcome that EDR should leave unchanged, so the placebo outcome of Section~\ref{est-check} is not available here, and the comparison across estimators is the main check.

FE imputation fails its pre-trend check, and every estimator that allows for stable confounders or for selection on recent turnout finds an increase of three to five points in the first two elections with EDR, in line with \citet{Xu2017-kk}. The two-window IFE estimate is close to SI-only balancing, and one-election-ahead prediction selects a single factor, so adding the loadings changes the estimate little here. The two-window SC estimate, which requires no choice of $r$, is close to both. With \edrTreated{} treated states the intervals are wide.

\subsection{Coethnic mobilization}
Our second application revisits \citet{grumbach2020race}, who ask whether the presence of a minority candidate increases campaign contributions from coethnic constituents. For illustration, we focus on Asian candidates and Asian donors, for whom the estimated effects are the strongest. Each observation is a congressional district in an election cycle. The outcome is the share of campaign contributions from Asian donors, and the treatment indicates that an Asian candidate runs. After excluding districts with missing outcomes, the sample contains \gsUnits{} districts observed over \gsCycles{} cycles. Treatment reversal is common. Of the \gsEver{} districts that ever have an Asian candidate, \gsRev{} later have a cycle without one.

\begin{figure}[!t]
\caption{Effects of Asian candidates on campaign contributions of coethnic constituents}\label{fig:gs-reversal-est}
\centering
\includegraphics[width=.78\linewidth]{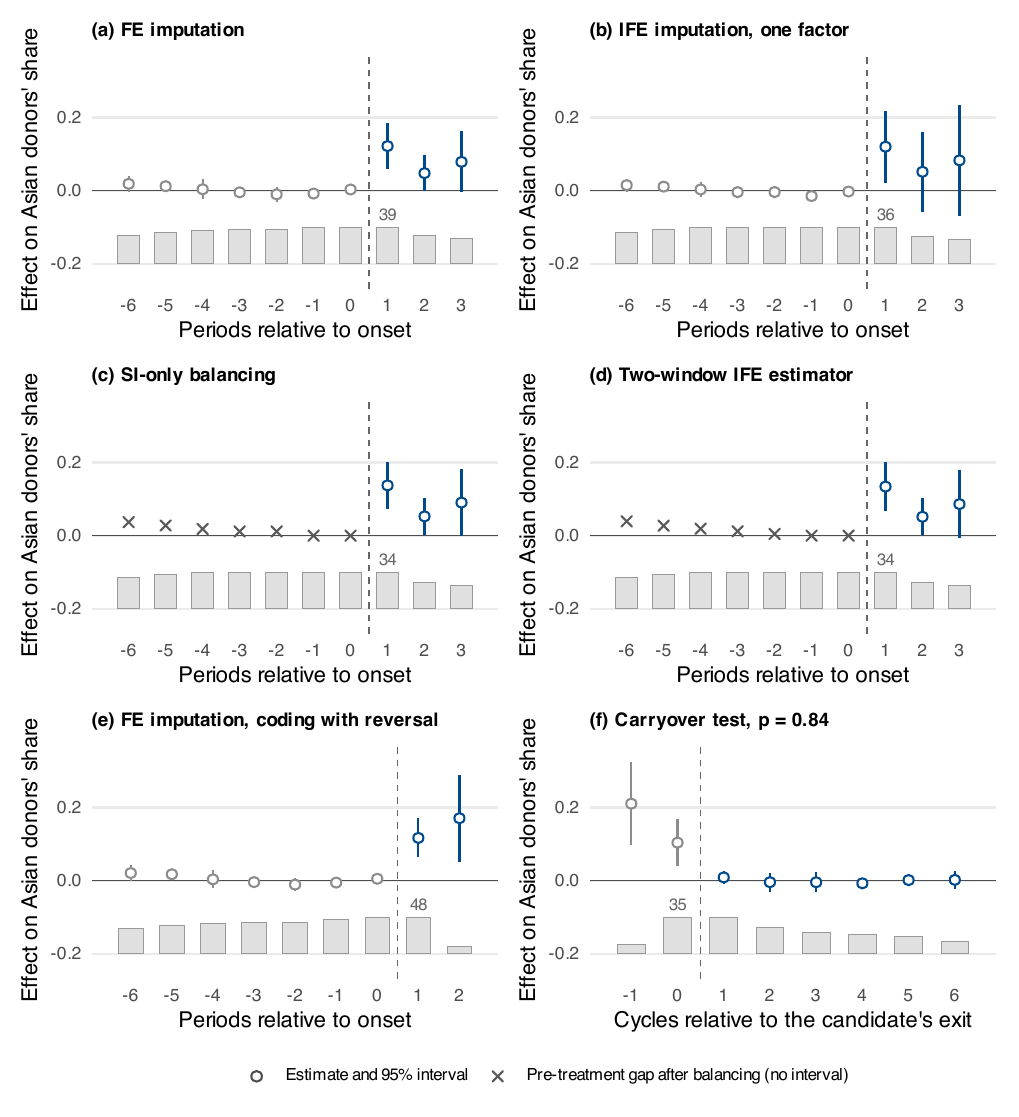}
\par\smallskip
\begin{minipage}{.97\linewidth}\footnotesize\textit{Notes:} Panels (a)--(d): first-onset coding, by election cycle relative to the first cycle with an Asian candidate ($[1]$). (a) FE imputation; (b) IFE imputation with one factor; (c) SI-only balancing; (d) the two-window IFE estimator. In (c) and (d), crosses are pre-treatment gaps, the treated mean minus the comparison mean under the weights of Step~2, averaged across the cohorts observed in that cycle in proportion to their size. The gaps in the last $q=2$ pre-treatment cycles are zero by construction, and those in earlier cycles are not; the gaps are not estimates and carry no interval. Panel (e): FE imputation on the full sample with reversal. Panel (f): the carryover test of \citet{LWX2022}, by cycle after the candidate's exit; cycles $-1$ and $0$ are the last two treated cycles. Segments are 95\% intervals, from a unit bootstrap with 500 draws in (a), (b), (e) and (f) and from the jackknife in (c) and (d). Bars count treated observations at each relative period; in (e) and (f) they count treatment spells and exits rather than districts.\end{minipage}
\end{figure}

We first take route (a) of Section~\ref{tr} and code a district as treated from the first cycle in which an Asian candidate runs, so the estimand is the effect of a district's first Asian candidate. Figure~\ref{fig:gs-reversal-est} reports the four estimators used for the EDR study. The two-window IFE estimator balances the last two pre-treatment cycles of each cohort ($q=2$) and estimates one factor ($r=1$) once, from the \gsWinLen{} cycles \gsWinFirst--\gsWinLast{}, which precede the last two pre-treatment cycles of the first cohort it keeps (onset \gsFirstKept{}). The \gsDropCohorts{} cohorts that start by \gsDropLast{} (\gsDropUnits{} districts) are dropped. \gsNtreatedOne{} treated districts in \gsCohorts{} cohorts enter the estimator, the same districts as when each cohort's factor is fitted on all of its earlier cycles, and the estimates under the two windows differ by at most \gsMaxDiff{}. With \gsWinLen{} cycles in the common window, one-period-ahead prediction (Supplementary Materials, Section~\ref{si-est-rank}) can score only $r=1$. With $r=2$, the estimates differ by at most \gsROneMaxDiff{} (Supplementary Materials, Table~\ref{tab:r-sens}). Its standard errors come from the jackknife, and every jackknife replicate returns an estimate. Each cohort enters for as long as it is observed, so the second and third cycles average fewer cohorts than the first; with the cohorts held fixed, the estimates change by at most \gsBalMaxDiff{}, but the second-cycle estimate is no longer significant at the 5\% level (Supplementary Materials, Section~\ref{si-app-gs}).

We next use the full sample, with reversal, under route (c), which assumes that carryover ends quickly. The carryover test of \citet{LWX2022}, panel (f) of Figure~\ref{fig:gs-reversal-est}, estimates the effect in the cycles after an Asian candidate leaves and does not reject the null of no carryover ($p=\gsCarryP{}$). A test that does not reject is compatible with short-lived carryover but does not establish it. The two-window IFE estimator is not available under this route here. Its loadings must be fitted on cycles before the first onset anywhere in the panel (Section~\ref{est-tr}). One district already has an Asian candidate in 1980, the first cycle, so no such cycle exists, and without that district at most one would remain, too few to fit a factor. FE imputation on the full sample gives \gsFullFectOne{} in the first treated cycle (standard error \gsFullFectSeOne{}), close to the first-onset estimates; later cycles rest on few districts and are imprecise, and one of its pre-treatment estimates, six cycles before onset, is significant at the 5\% level. This is what the discussion in Section~\ref{tr} implies when carryover is negligible. Untreated observations after an exit then behave like ordinary pre-treatment observations, and the fixed effects estimated with and without them agree (Supplementary Materials, Section~\ref{si-app-gs}).

\begin{figure}[!tp]
\caption{Placebo outcomes: Latino and Black donors' shares of non-Asian contributions}\label{fig:gs-placebo}
\centering
\includegraphics[width=.95\linewidth]{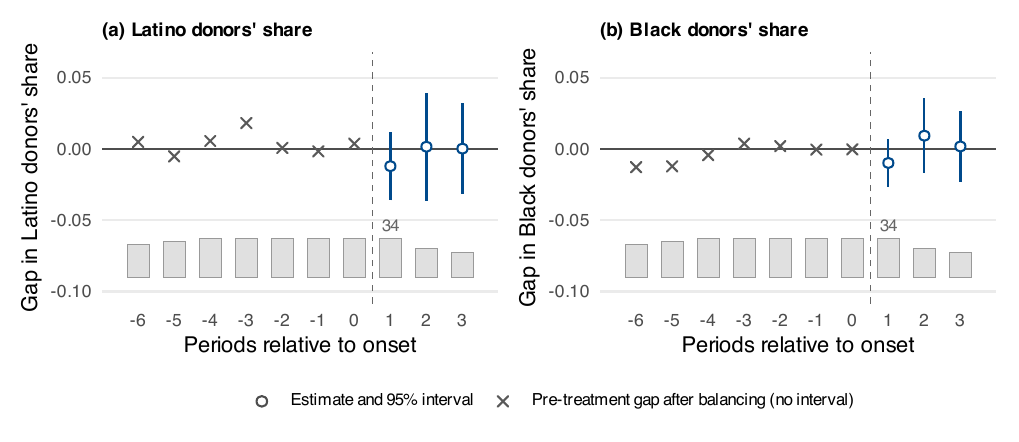}
\par\smallskip
\begin{minipage}{.97\linewidth}\footnotesize\textit{Notes:} The weights of the two-window IFE estimator in Figure~\ref{fig:gs-reversal-est}(d), fitted to the Asian donors' share, applied to the shares of non-Asian contributions from (a) Latino donors and (b) Black donors, by election cycle relative to the first cycle with an Asian candidate ($[1]$). Circles are the treated mean minus the weighted comparison mean, with 95\% jackknife intervals; crosses are the same gaps before onset, which carry no interval. The vertical scale is that of Figure~\ref{fig:gs-reversal-est}. Bars count the treated districts in the cohorts observed in each cycle.\end{minipage}
\end{figure}

We also apply the placebo check of Section~\ref{est-check}. The placebo outcomes are the shares of non-Asian contributions that come from Latino donors and from Black donors. We leave Asian donors' contributions out of the denominator because, as shares of all contributions, these shares would fall whenever Asian donors give more, even if Latino and Black donors gave the same amounts. An Asian candidate should therefore leave them unchanged. \citet{grumbach2020race} report that the gains in coethnic donors' share come at the expense of white donors' share. We keep the weights fitted to the Asian donors' share and compare the treated districts with the weighted comparison districts on each of the two shares. If the weights adjust for what drives both the arrival of an Asian candidate and donors' giving, these gaps should be close to zero. Figure~\ref{fig:gs-placebo} shows them. In the first cycle with an Asian candidate and the two after it, the gaps are \gsPoLatOne{}, \gsPoLatTwo{} and \gsPoLatThree{} in the Latino donors' share (standard errors \gsPoLatSeOne{}, \gsPoLatSeTwo{} and \gsPoLatSeThree{}) and \gsPoBlkOne{}, \gsPoBlkTwo{} and \gsPoBlkThree{} in the Black donors' share (\gsPoBlkSeOne{}, \gsPoBlkSeTwo{} and \gsPoBlkSeThree{}). None is significant at the 5\% level, and the effect on the Asian donors' share in the first cycle is \gsTwoOne{}. A joint Wald test with the jackknife covariance does not reject that all six gaps are zero ($p=\gsPoJointP{}$). Before the first Asian candidate, the gaps are within \gsPoPreMax{} of zero.

The evidence suggests that neither selection on recent outcomes nor carryover is a major concern in this application, and estimators that adjust for latent confounding give the same answers as those that do not. Applying the two-window IFE estimator changes little, which illustrates that existing methods may already be design robust when the assignment mechanism is simple.

\section{Practical Guidance and Conclusion}\label{con}

The analysis suggests a workflow in five steps.
\begin{enumerate}[label=\arabic*.,leftmargin=*,itemsep=2pt]
\item \emph{Plot the assignment structure.} A treatment-status plot such as Figure~\ref{fig:assignment} shows whether the data follow block adoption, staggered adoption or reversal, and how many pre-treatment periods each cohort has.
\item \emph{Locate the periods each step needs.} Choose $q$, the number of recent pre-treatment periods on which assignment may depend, from substantive knowledge, and check whether the periods before the first adoption, without the last $q$, are enough to estimate the latent confounders. Report the early cohorts that must be dropped to get such a common window. With few such periods, expect the estimator to behave like SI-only balancing (Section~\ref{sim}).
\item \emph{If treatment reverses, choose a route.} Study first onsets, restrict carryover to a low-dimensional form, or test for carryover and, if a short carryover length is plausible, build episodes (Section~\ref{tr}). State the estimand that the chosen route implies.
\item \emph{Estimate.} Apply Algorithm~\ref{alg:balance} or Algorithm~\ref{alg:stag}, with jackknife inference, and report FE imputation, IFE imputation and SI-only balancing alongside.
\item \emph{Run the diagnostics.} Report a placebo outcome (Section~\ref{est-check}) where the data contain one, the sensitivity of the estimates to $q$ and $r$, and the comparison across estimators, and read each with its limits in mind.
\end{enumerate}

Researchers who use panel data usually assume either that treatment is assigned on stable unobserved attributes, which fixed effects models allow, or that it is assigned on recent outcomes, which sequential ignorability allows. This paper argues that, under block and staggered adoption, they do not have to choose. Once a unit's treatment starts and never stops, its earlier periods can be used to learn the stable confounders and its most recent periods can be balanced directly, so one estimator covers either assignment rule or a mixture. Treatment reversal with persistent carryover breaks this, because outcomes after a reversal are themselves affected by treatment.

In this paper, we propose a unified, design-based perspective on causal panel analysis. Rather than viewing methods based on different identification assumptions (sequential ignorability or strict exogeneity) as competing paradigms, we show that they can be understood through the treatment assignment mechanism underlying the data. This perspective demonstrates that correctly accounting for treatment dynamics requires first understanding the treatment assignment structure. Under block and staggered adoption, a unit's own treatment history and post-treatment outcomes cease to be confounders once its treatment begins, so earlier pre-treatment periods can be used to learn a representation of the stable confounding, while the most recent ones, which may drive selection, can be balanced directly. Balancing both addresses feedback and latent time-invariant confounding at once. Under staggered adoption, the comparison units keep adopting, and their later outcomes are re-balanced as they leave the comparison group. Under treatment reversal, by contrast, treatment histories and post-treatment outcomes generally remain relevant for identification. Researchers must then confront two challenges, disentangling heterogeneous carryover effects from latent confounding and avoiding post-treatment bias induced by conditioning on treatment-affected outcomes. We describe three routes that overcome these challenges, each at the price of a restriction or a different estimand.

Building on this design-based perspective, we develop a class of \emph{design-robust} estimators. Rather than committing to a particular identification assumption, these estimators adjust for the variables required by the treatment assignment mechanism and therefore remain consistent whenever either sequential ignorability or strict exogeneity holds. We also show that design robustness is a property of an estimation strategy rather than a particular estimator. Existing methods may already possess this property under appropriate treatment assignment structures, while the two-window IFE estimator provides a practical implementation when both latent confounding and feedback must be accommodated. This perspective also clarifies why conventional fixed effects, matching, weighting, and SC methods often perform similarly in some applications but diverge in others. The key determinant is not the estimator itself, but whether its adjustment strategy matches the underlying treatment assignment structure.

Two replications illustrate how the framework guides practice. In the EDR study of \citet{Xu2017-kk}, FE imputation fails its pre-trend check, while IFE imputation, SI-only balancing and the two-window IFE estimator agree on an increase in turnout of three to five points, and with eight treated states the intervals are wide.

We hope this paper encourages researchers to think about causal panel analysis from the perspective of treatment assignment designs rather than outcome modeling or estimation methods alone. This perspective suggests new directions for methodological research, including developing estimators that remain robust under weaker assumptions, designing diagnostic tools for treatment assignment mechanisms, and extending the design-robust framework to more complex longitudinal settings. Natural extensions of the class include outcome-imputation and doubly robust versions of the two-window estimators and versions that relax the linear outcome model.

\FloatBarrier
\vspace{3em}
{\onehalfspacing
\bibliographystyle{apsr}
\bibliography{references.bib}
\par}

\clearpage
\ifdefined\ReadonlyShipoutCounter\ifodd\ReadonlyShipoutCounter\null\thispagestyle{empty}\clearpage\fi\fi
\appendix
\onehalfspacing   %
\setcounter{page}{1}
\renewcommand{\thepage}{S-\arabic{page}}
\renewcommand{\thesection}{A\arabic{section}}
\setcounter{equation}{0}\renewcommand{\theequation}{A\arabic{equation}}
\setcounter{table}{0}\renewcommand{\thetable}{A\arabic{table}}
\setcounter{figure}{0}\renewcommand{\thefigure}{A\arabic{figure}}
\setcounter{assum}{0}\renewcommand{\theassum}{A\arabic{assum}}
\setcounter{algocf}{0}\renewcommand{\thealgocf}{A\arabic{algocf}}
\etocdepthtag.toc{mtsm}
\begin{center}{\Large\bfseries Online Supplementary Materials}\end{center}
\medskip
\bigskip
{\singlespacing
\etocsettocstyle{\noindent{\large\bfseries Contents}\par\medskip}{}
\etocsettagdepth{mtmain}{none}
\etocsettagdepth{mtsm}{subsection}
\makeatletter\renewcommand{\numberline}[1]{\hb@xt@\@tempdima{#1.\hfil}}\makeatother
\tableofcontents}
\clearpage

\section{Estimator details}\label{si-est}
We implement the estimators of Section~\ref{estimation} under staggered adoption and treatment reversal. We first describe the steps for staggered adoption, including the choice of the number of factors, then explain how to form episodes under treatment reversal and how the steps change with the two-window synthetic control (SC) estimator.

\subsection{Staggered adoption step by step}\label{si-est-sa}

\begin{figure}[!tp]
\centering
\caption{The late adopters and the average across cohorts}
\label{fig:late-avg}
\includegraphics[width=.85\linewidth]{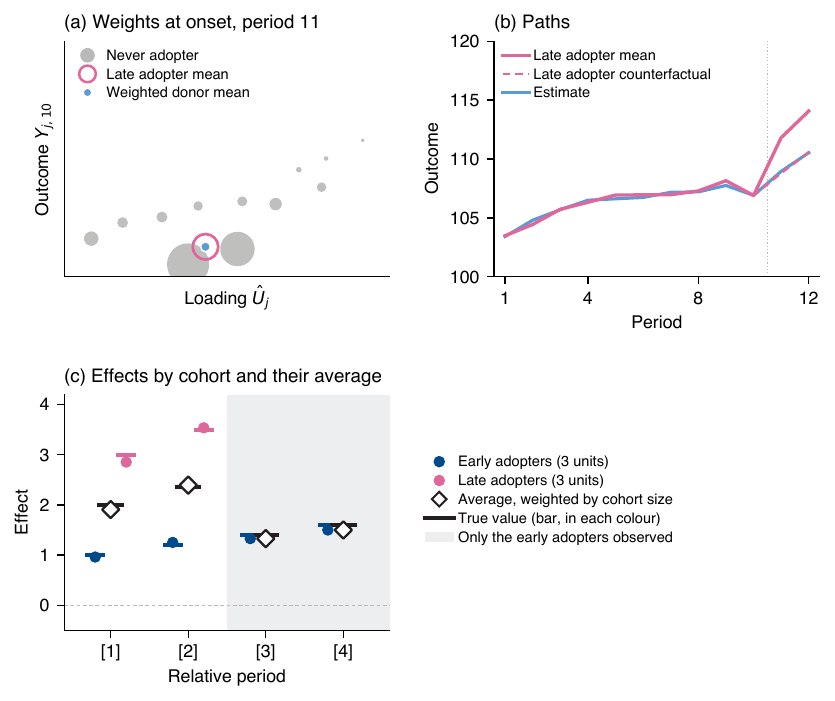} %
\par\smallskip
\begin{minipage}{.85\linewidth}\footnotesize\textit{Notes:} The simulated panel of Figure~\ref{fig:seq-balance}. (a) The late adopters' comparison units in period 11, the never-treated units, placed by their loading and their outcome in period 10, with dot area equal to the onset weight. (b) The late adopters' mean outcome, their true untreated path and the estimate. The dotted line marks their onset. (c) Estimated effects (dots) and true effects (bars) for each cohort, by period relative to its onset, and their average weighted by cohort size (diamonds), with its true value. The late adopters enter only at $[1]$ and $[2]$.\end{minipage}
\end{figure}

We illustrate Algorithm~\ref{alg:stag} on the simulated panel of Figure~\ref{fig:seq-balance}, which shows onset balance and the update for the early adopters (Steps 1--3). Figure~\ref{fig:late-avg} adds the late adopters and the average across cohorts (Step 4). The panel contains eighteen units observed for 12 periods: three early adopters start treatment in period 9, three late adopters start in period 11, and twelve are never-treated units (Figure~\ref{fig:seq-balance}(a)). Both groups of adopters start treatment right after a fall in their outcomes, so adoption responds to recent outcomes (Figure~\ref{fig:seq-balance}(b)). The groups also differ in level and growth through the term $\mathbf U_i'\beta_t$ of Equation~\eqref{eq:workhorse}.

\textbf{Step 1 (common window and loadings).} The common window covers periods $1,\ldots,T_{\min}-q$, where $T_{\min}+1$ is the earliest onset among the retained cohorts. We fit the loadings once using all treated and comparison units, each of which must be observed and untreated throughout the common window. While the common window contains $r$ or fewer periods, we drop the earliest cohort and reset the common window using the remaining cohorts. We also drop that cohort's units because their treated periods would otherwise fall inside the new common window. In the example, the first onset is in period 9 and $q=1$, giving a common window of periods 1--7 (Figure~\ref{fig:seq-balance}(a)); a factor model with one factor gives each unit its loading $\hat{\mathbf U}_i$.

Theorem~\ref{thm:sa} covers this common window. No unit is treated in it, so every outcome in the fit is untreated and no unit is missing because it has adopted. The longer stretch $1,\ldots,T_k-q$ that a later cohort could use is not covered, because the units still untreated in its later periods are selected by their own adoption decisions, which under sequential ignorability respond to the outcomes in that stretch. Dropping early cohorts raises a related issue. The units that remain are those that did not adopt early, and under sequential ignorability that depends on outcomes inside the common window. The proof does not cover this selection, and we do not bound the error it adds to the loadings; in Section~\ref{app}, Step 1 drops no cohort in the EDR study and \gsDropCohorts{} cohorts (\gsDropUnits{} districts) in Grumbach and Sahn. The common window has a cost when the first adoption comes early. In the staggered simulation (Section~\ref{si-sim-setup}), a common window of \simSComWin{} periods gives a largest bias of \simSComBias{}, against \simSCohBias{} when each cohort uses its own longer window. Researchers can lengthen the common window by dropping the earliest cohorts.

\phantomsection\label{si-est-rank}In Step 1 of Algorithm~\ref{alg:balance} and Algorithm~\ref{alg:stag}, we choose the number of factors $r$ by one-period-ahead prediction. Here $r$ counts every estimated loading. A unit effect, if present, is one of these loadings, so a model with a unit effect and $r_0$ further factors has $r=r_0+1$.

\begin{figure}[!tp]
\centering
\caption{Choosing the number of factors by one-period-ahead prediction}
\label{fig:window-rule}
\includegraphics[width=.7\linewidth]{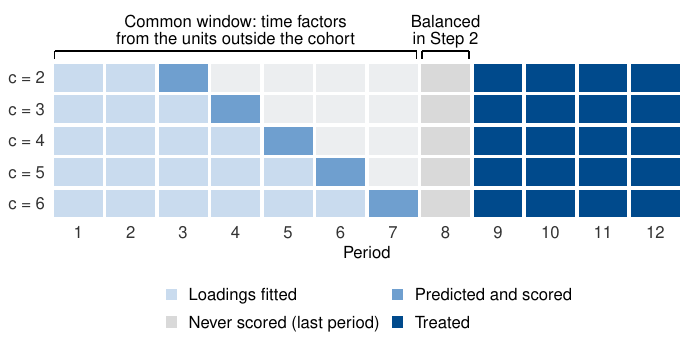} %
\par\smallskip
\begin{minipage}{.7\linewidth}\footnotesize\textit{Notes:} One treated unit of the cohort adopting in period 9 in Figure~\ref{fig:seq-balance}(a), with $q=1$, so the common window is periods 1--7. Each row is one cutoff $c$. The unit's loadings are fitted on periods $1,\ldots,c$, and its outcome in period $c+1$ is predicted and scored. The cohort's last pre-treatment period is balanced in Step~2 and never scored.\end{minipage}
\end{figure}

Figure~\ref{fig:window-rule} illustrates one-period-ahead prediction for one treated unit. We estimate the time factors by principal component analysis (PCA) using outcomes in the common window for units outside its cohort. At each cutoff $c$, we fit the unit's loadings to its own outcomes in periods $1,\ldots,c$ and predict its outcome in period $c+1$. We move the cutoff forward one period at a time through the common window. Under staggered adoption, we set the common window with $r=1$, keeping the common window and cohorts the same for every candidate $r$.

The candidates are $r=1,\ldots,\bar R$, where $\bar R$ is the largest rank the common window can score. We score $r$ by averaging the treated units' mean squared prediction errors and choose the smallest $r$ with the lowest score. We hold the chosen $r$ fixed in every jackknife replicate, and the simulations below measure the cost in coverage. In the simulations of Section~\ref{sim} and Section~\ref{si-sim-setup}, we select the true $r$ in \simFwdTruthBlockTen\%, \simFwdTruthBlockThirty\% and \simFwdTruthBlockSixty\% of the block-adoption replications when $T_0=10$, 30 and 60 (and more factors otherwise), and in \simWinTruthA\%, \simWinTruthF\% and \simWinTruthS\% of the replications in staggered worlds A, F and S.

Selecting extra factors has little cost: coverage at the chosen $r$ is at most \simWinCovDropMax{} percentage points below that at the true $r$, and the largest bias is at most \simWinExcessBias{} above it. This is expected when the treated and comparison units overlap. An extra factor only adds a balance constraint, and if it does not confound, balancing it does not bias the estimate. When the treated units' loadings on it lie within the range of the comparison units' loadings, the weights can meet the constraint, and the cost is some loss of precision. Without such overlap, the extra constraints can force extreme weights. Selecting too few factors has a larger cost, with a bias of up to \simROneBiasMax{} and coverage as low as \simROneCovMin\% when we fix $r=1$.

\textbf{Step 2 (cohorts and onset balance).} Cohort $k$ consists of units first treated in period $T_k+1$. They must be observed and untreated in the common window and in periods $T_k-q+1,\ldots,T_k$, and remain treated through the horizon of interest; we require at least two such units. At onset, the comparison group $\mathcal C_{k,T_k+1}$ contains every unit untreated in period $T_k+1$ and observed in the same periods, including never-treated units and units that adopt later. We choose entropy weights that match the cohort's mean loadings and outcomes in periods $T_k-q+1,\ldots,T_k$ while remaining as close to equal weights as possible.

In the example, the comparison group of the early adopters contains the late adopters and the never-treated units. Entropy weighting balances their $\hat{\mathbf U}_j$ and $Y_{j,8}$ to the early adopters' means (Figure~\ref{fig:seq-balance}(c)), and the weighted mean outcome tracks the early adopters' true untreated path through period 10 (Figure~\ref{fig:seq-balance}(d)).

\textbf{Step 3 (updates).} When a comparison unit adopts, we remove it from the group and reweight the remaining units. We match the previous comparison group's weighted mean loadings and last $q$ outcomes, including the departing units under their previous weights, while minimizing the entropy distance from the previous weights. When no comparison unit adopts, the previous weights already satisfy these constraints and remain unchanged. In the example, the late adopters leave the early adopters' comparison group in period 11, when their outcomes begin to include their own treatment effects. Section~\ref{sa} walks through this update with Figure~\ref{fig:seq-balance}(d)--(f). Keeping the onset weights lets the late adopters' treatment effects into the estimate. Step 3 instead balances the remaining units' $\hat{\mathbf U}_j$ and $Y_{j,10}$ to the previous comparison group's means. This moves weight toward never-treated units whose outcomes also fell in period 10, and the estimate stays within 0.10 of the true path in periods 11 and 12.

\textbf{Stopping rule.} Let $E_u=1/\sum_{j\in\mathcal C_{k,u}}\big(w^{(u)}_j\big)^2$ be the effective number of comparison units in period $u$ and $E_0=E_{T_k+1}$ its value at onset. Cohort $k$'s updates in Step 3 stop at the first period $u$ in which the weights do not converge, fewer than two comparison units remain, or $E_u<0.1\,E_0$. The rule compares each period with the cohort's own onset, so it acts only on how much the updates thin the weights. By default, a cohort whose updates stop before the last relative period of interest is left out of the average, so every relative period averages the same cohorts. Alternatively, the cohort contributes the relative periods before the stop. The rule reads the data, so the set of cohorts that enters depends on the data.

Matching the previous group's loadings and recent outcomes preserves its expected untreated path under the conditions of Theorem~\ref{thm:sa}. A unit's decision to start treatment may depend on its loadings and past outcomes, but not on shocks that have not yet occurred. Units with the same loadings and recent outcomes therefore have the same expected untreated outcomes afterward, whether or not they adopt. Each update adjusts for the change in group composition by matching these quantities.

\textbf{Step 4 (aggregation).} At relative period $[t]$, we average the cohort estimates available at $[t]$ with weights proportional to cohort size, as in Equation~\eqref{eq:sa-average}. Restricting the average to cohorts observed through the longest horizon keeps the cohorts the same at every relative period.

For the late adopters, the second cohort in the example, the comparison group in period 11 consists only of never-treated units. Step 2 balances their $\hat{\mathbf U}_j$ and $Y_{j,10}$ to the late adopters' means (Figure~\ref{fig:late-avg}(a)). Two never-treated units whose outcomes also fell in period 10 receive 76\% of the weight, and their weighted path tracks the late adopters' untreated path (panel b). The estimated effects are 2.85 and 3.54 in the first two periods of treatment, against true effects of 3.0 and 3.5 (panel c).

The two cohorts, three units each, enter the average with equal weights at relative periods $[1]$ and $[2]$, and only the early adopters are observed at $[3]$ and $[4]$ (panel c). The average is 1.91 at $[1]$ and 2.39 at $[2]$, against true values of 2.0 and 2.35.

\textbf{Step 5 (inference).} For the jackknife, we omit one unit at a time and rerun Steps 1--4 for the full-sample cohorts, holding the common window fixed and refitting the loadings on the remaining units. We retain a cohort even when the deletion leaves it with a single treated unit. We omit replicates that cannot reproduce a cohort and report their share.

\subsection{Generating episodes under treatment reversal}\label{episodes}
We convert a panel with treatment reversal into episodes with a staggered-adoption structure, assuming carryover lasts at most $L$ periods, so that $\tau_{i,t}^{(\kappa)} = 0$ whenever $t - \kappa > L$. The estimator of Section~\ref{sa} of the main text then applies with the adjustments in Step 4.

\begin{figure}[!tp]
\centering
\caption{From a path with reversals to episodes}
\label{fig:episode-steps}
\includegraphics[width=.88\linewidth]{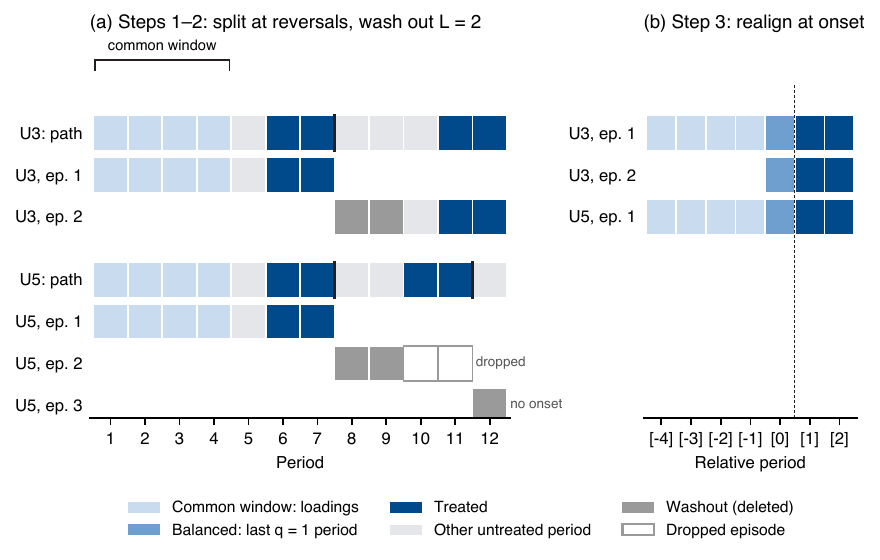} %
\par\smallskip
\begin{minipage}{.97\linewidth}\footnotesize\textit{Notes:} Units U3 and U5 of Figure~\ref{fig:tr-realigned}, with carryover length $L=2$ and $q=1$. The first onset in the panel is in period 6, so the common window, bracketed, is periods 1--4. (a) Each unit's treatment path, with its reversals marked by bars, and its episodes after Step 1. Dark grey cells are deleted in Step 2. U5's second episode keeps no untreated period before its onset in period 10 and is dropped, and its third episode has no onset. (b) The surviving episodes after Step 3, indexed by period relative to their own onset. Light blue cells are the common window, on which each unit's loadings are fitted once and which all of its episodes inherit; the mid-blue cell is the last period before onset, which is balanced.\end{minipage}
\end{figure}

\textbf{Step 1 (split).} For each unit $i$, we split the treatment path $\mathbf{D}_i^{1:T}$ at every \emph{reversal}, a period in which treatment status switches from $1$ to $0$. Each \emph{episode} begins in the first period of the panel or at a reversal and ends just before the next reversal or at the panel's last period. Figure~\ref{fig:episode-steps} follows units U3 and U5 of Figure~\ref{fig:tr-realigned}: U3's reversal in period 8 creates two episodes, and U5's reversals in periods 8 and 12 create three (panel a).

\textbf{Step 2 (delete carryover periods).} We delete the first $L$ periods of each episode except a unit's first because their outcomes still carry effects of the preceding treatment spell. These periods provide neither valid pre-treatment observations for the current episode nor valid untreated observations for other units. No deletion is needed in a unit's first episode because no treatment precedes it. Choosing $L$ too small leaves contaminated observations in the comparison group, while choosing it too large discards usable data. In the example, we delete periods 8--9 from the second episodes of U3 and U5, and period 12, the only period in U5's third episode.

\textbf{Step 3 (realign).} We index each episode's remaining periods relative to its own onset, with $[1]$ denoting its first treated period. We then treat each episode as a separate unit. In the example, we realign U3's two episodes and U5's first at their onsets in periods 6, 11 and 6 (panel b).

\textbf{Step 4 (estimate).} We apply Algorithm~\ref{alg:stag} with the two adjustments in Section~\ref{est-tr}: each episode uses its unit's loadings, and at each horizon we target onset balance to the episodes still treated. As in Step 1 of Algorithm~\ref{alg:stag}, the common window contains the periods before the first onset anywhere in the panel, excluding the last $q$. We fit each unit's loadings once on the common window and use them for all its episodes, while balancing only the last $q$ periods that each episode retains before its own onset. In the example, the first onset is in period 6 and $q=1$, giving a common window of periods 1--4 (Figure~\ref{fig:episode-steps}(a)); each episode balances its last period before onset (panel b). Section~\ref{proof-tr} gives the conditions under which this procedure is consistent.

We retain only episodes with at least $q$ clean periods before onset to balance on and whose units are observed in the common window. Dropping episodes that fall short, such as U5's second episode, narrows the population the estimand refers to. Researchers should therefore state the estimand for the episodes that remain.

\subsection{With the two-window SC estimator}\label{si-est-sc}

Using the two-window SC estimator changes the steps of Sections~\ref{si-est-sa} and~\ref{episodes} in three places. Algorithm~\ref{alg:sdid} replaces the factor step within each cohort, as in the Election Day registration (EDR) study (Section~\ref{si-app-edr}). First, because there are no loadings, Step 1 and the choice of $r$ (Section~\ref{si-est-rank}) drop out. The weights approximately match the cohort's mean outcome path in the early periods under the ridge penalty of Step~1 of Algorithm~\ref{alg:sdid}. We can use each cohort's own early periods, $1,\ldots,T_k-q$, or the common window; in the EDR study, the two choices change the average effect by \edrScCommonDiff{}. Second, the weights minimize a penalized squared distance to the cohort's early path and can be exactly zero, while the last $q$ pre-treatment outcomes remain matched exactly.

Third, when comparison units adopt, the EDR study recomputes the two-window SC weights for the units still untreated to match the cohort's own pre-treatment outcomes. Step 3 of Algorithm~\ref{alg:stag} reweights the remaining units to match the previous comparison group. The recomputed weights still match the cohort's pre-onset outcomes, but not the comparison units' post-onset outcomes, on which later adoption may depend. The results of Section~\ref{proof-sa} cover Algorithm~\ref{alg:stag} only. Steps 4 and 5 remain unchanged, with cohort estimates averaged by cohort size and inference based on the jackknife. The EDR study uses the jackknife because many draws of the unit bootstrap of Algorithm~\ref{alg:sdid} cannot be balanced there (Section~\ref{app}).

\section{Proofs}\label{proofs}
This section derives the large-sample properties of the estimators in Section~\ref{estimation}. We prove the results for block adoption first, for the two-window IFE estimator and then for the two-window SC estimator, and then turn to staggered adoption and treatment reversal.

\subsection{Proof of properties of estimator 1}\label{proof-est1}
We first derive the large-sample properties of Algorithm~\ref{alg:balance} (Theorem~\ref{thm:design} of the main text) in the setting of block adoption and then explain how the argument extends to other settings. The proof has three steps. Step 1 shows that the workhorse model with feedback can be equivalently expressed as a static interactive fixed effects (IFE) model, so that the loadings $\mathbf{U}_i$ are recovered by PCA without estimating any dynamic coefficient (Lemmas~\ref{lem:genred}, \ref{lem:linmean}, and \ref{lem:load}). Step 2 decomposes the estimation error into a heterogeneity term, a bias term driven by residual imbalance in the confounders, and two noise terms, and shows that the first-step estimation error transmits to the bias term without amplification (Lemma~\ref{lem:transmit}). Step 3 establishes consistency (Theorem~\ref{thm:cons}) and asymptotic normality (Theorem~\ref{thm:clt}). We start by recapping the setting and collecting the necessary assumptions.

\paragraph*{Setting.}
We consider a balanced panel dataset with $N$ units and $T$ periods. In each period $t$, we observe the outcome $Y_{i,t}$ and the binary treatment status $D_{i,t}$ for unit $i$. A subset of units becomes treated in period $T_0 + 1$ and remains treated afterward, while the rest are never treated. Let $\mathcal{T}$ denote the set of treated units and $\mathcal{C}$ the set of never-treated (control) units, with $N_1=|\mathcal{T}|$ and $N_0=|\mathcal{C}|$. As in the main text, potential outcomes are functions of treatment histories: $Y_{i,t}\big(\mathbf{d}^{1:t}\big)$ for $\mathbf{d}^{1:t}\in\{0,1\}^{t}$. Under block adoption, only two potential outcomes enter the analysis, and we abbreviate them as follows: $Y_{i,t}(0):=Y_{i,t}\big(\mathbf{0}^{1:t}\big)$ in any period $t$, and $Y_{i,t}(1):=Y_{i,t}\big(\mathbf{0}^{1:T_0},\mathbf{1}^{(T_0+1):t}\big)$ in any $t>T_0$.

The causal estimand of interest is the average treatment effect of the always-treated history relative to the never-treated history on the treated units in period $t>T_0$, indexed by relative time $[t]:=t-T_0$ as in the main text and formally defined as
\begin{equation}\label{eq:estimand}
  \tau_{[t]} \;=\; \E\Big[\,Y_{i,t}\big(\mathbf{0}^{1:T_0},\mathbf{1}^{(T_0+1):t}\big)-Y_{i,t}\big(\mathbf{0}^{1:t}\big)\;\Big|\;i\in\mathcal{T}\,\Big] \;=\; \E\Big[\,Y_{i,t}(1)-Y_{i,t}(0)\;\Big|\;i\in\mathcal{T}\,\Big].
\end{equation}
We write $\tau_{i,t}:=Y_{i,t}(1)-Y_{i,t}(0)$ for the individual-level effect in post-treatment period $t$.

Let $\mathbf{U}_i\in\mathbb{R}^{r}$ be time-invariant unobservable confounders and $\mathbf{Y}_i^{(T_0-q+1):T_{0}}=(Y_{i,T_0-q+1},\dots,Y_{i,T_0})'\in\mathbb{R}^{q}$ the collection of pre-treatment outcomes that may affect treatment assignment. The confounder vector is $\mathbf{C}_i=\left(\mathbf{U}'_i, \left(\mathbf{Y}_i^{(T_0-q+1):T_{0}}\right)'\right)'$. We make the following assumption on treatment assignment:
\begin{assum}[Latent unconfoundedness]\label{as:unconf}
$D_{i,T_0+1} \perp \{Y_{i,t}(0)\}_{t>T_0}\ \big|\ \mathbf{C}_i$.
\end{assum}

Our analysis is built upon the following outcome-generating process.
For unit $i$ and period $t$, let $\mathcal F_{i,t}:=\sigma\left(\mathbf U_i,\mathbf Y_i^{1:t},\mathbf D_i^{1:(t+1)}\right)$ collect the unit's confounders, its outcomes through period $t$, and its treatment statuses through period $t+1$. Further define $\mathcal F_t:=\sigma\left(\mathcal F_{1,t},\dots,\mathcal F_{N,t}\right)$, which collects all units' data.

\begin{assum}[Outcome model]\label{as:reduced}
Observed outcomes follow Equation~\eqref{eq:workhorse}, and $\varepsilon_{i,t}$ is a single shock that enters every potential outcome of unit $i$ in period $t$. The untreated outcome is therefore generated from
\begin{equation}\label{eq:genfb}
Y_{i,t}(0)\;=\;\sum_{\kappa=t-q}^{t-1}\gamma_t^{(\kappa)}\,Y_{i,\kappa}(0)\;+\;\mathbf{U}_i'\beta_t\;+\;\varepsilon_{i,t}.
\end{equation}
For every unit $i$ and period $t$:
\begin{itemize}
\item[(a)] \emph{Mean-zero shock given the history.} $\E\left[\varepsilon_{i,t}\mid\mathcal F_{i,t-1}\right]=\E\left[\varepsilon_{i,t}\mid\mathbf U_i,\mathbf Y_i^{(t-q):(t-1)},\mathbf D_i^{1:t}\right]=0$.
\item[(b)] \emph{Moments.} $\E\left[\varepsilon_{i,t}^2\mid\mathcal F_{i,t-1}\right]\le\bar\sigma_\varepsilon^2$ and $\E\left[|\varepsilon_{i,t}|^{2+\eta}\mid\mathcal F_{i,t-1}\right]\le\bar M$ for some $\eta>0$, with constants that do not depend on $i$, $t$, or $N$.
\end{itemize}
\end{assum}

\noindent In part (a), the second equality is the shock condition of Equation~\eqref{eq:workhorse}, and the first says that outcomes and treatment statuses older than the lag window add no information about the shock. Together: the shock has mean zero given the unit's whole past, including its treatment status in period $t$. Next, we state an assumption on the asymptotic regime we rely on:

\begin{assum}[Sampling]\label{as:rates}
Units are i.i.d.\ draws from a super-population, with $\Var{\tau_{i,t} \mid i\in\mathcal{T}}<\infty$. $N_1,N_0\to\infty$ with $N_1/N_0\to\rho\in(0,\infty)$, and $T_0\to\infty$ with $q$ fixed.
\end{assum}

Assumptions~\ref{as:reduced} and~\ref{as:rates} imply the following lemma:
\begin{lem}[Information sets]\label{lem:info}
Under Assumptions~\ref{as:reduced} and~\ref{as:rates}:
\begin{itemize}
\item[(a)] For every $t\le T_0$, $\E\left[\varepsilon_{i,t}\mid\mathbf U_i,\mathbf Y_i^{1:(t-1)}\right]=0$, and $\E\left[\varepsilon_{i,t}\varepsilon_{i,s}\mid\mathbf U_i\right]=0$ for every $s<t$.
\item[(b)] For every period $s$, $\E\left[\varepsilon_{i,s}\mid\mathcal F_{s-1}\right]=0$, $\E\left[\varepsilon_{i,s}^2\mid\mathcal F_{s-1}\right]\le\bar\sigma_\varepsilon^2$, $\E\left[|\varepsilon_{i,s}|^{2+\eta}\mid\mathcal F_{s-1}\right]\le\bar M$, and the $\varepsilon_{i,s}$ are independent across $i$ given $\mathcal F_{s-1}$.
\item[(c)] For every $t>T_0$, $\E\left[\varepsilon_{i,t}\mid\mathcal F_{T_0}\right]=0$, $\E\left[\varepsilon_{i,t}^2\mid\mathcal F_{T_0}\right]\le\bar\sigma_\varepsilon^2$, $\E\left[|\varepsilon_{i,t}|^{2+\eta}\mid\mathcal F_{T_0}\right]\le\bar M$, and the $\varepsilon_{i,t}$ are independent across $i$ given $\mathcal F_{T_0}$.
\end{itemize}
\end{lem}

\begin{proof}
By part (a) of Assumption~\ref{as:reduced}, $\E\left[\varepsilon_{i,t}\mid\mathcal F_{i,t-1}\right]=0$ for every $i$ and $t$.

(a) Before period $T_0+1$ every unit is untreated, so $\mathcal F_{i,t-1}=\sigma\left(\mathbf U_i,\mathbf Y_i^{1:(t-1)}\right)$, which gives the first claim. For $s<t$, $\varepsilon_{i,s}=Y_{i,s}-\sum_{\kappa=s-q}^{s-1}\gamma_s^{(\kappa)}Y_{i,\kappa}-\mathbf U_i'\beta_s$ is a function of $\mathbf U_i$ and $\mathbf Y_i^{1:s}$, so it is $\mathcal F_{i,t-1}$-measurable, and $\E\left[\varepsilon_{i,t}\varepsilon_{i,s}\mid\mathbf U_i\right]=\E\left[\varepsilon_{i,s}\,\E\left[\varepsilon_{i,t}\mid\mathcal F_{i,t-1}\right]\mid\mathbf U_i\right]=0$. The second moments are finite by Assumption~\ref{as:reduced}(b).

(b) Unit $i$'s part of $\mathcal F_{s-1}$ is its loading, its outcomes through period $s-1$, and its statuses through period $s$, which generate $\mathcal F_{i,s-1}$. The rest of $\mathcal F_{s-1}$ is generated by the data of the other units, which are independent of unit $i$'s, so conditioning on it changes nothing: $\E\left[\varepsilon_{i,s}\mid\mathcal F_{s-1}\right]=\E\left[\varepsilon_{i,s}\mid\mathcal F_{i,s-1}\right]=0$, and the bounds in Assumption~\ref{as:reduced}(b) carry over. Each $\varepsilon_{i,s}$ and unit $i$'s part of $\mathcal F_{s-1}$ are functions of unit $i$'s data, so the shocks are independent across units given $\mathcal F_{s-1}$.

(c) For $t>T_0$, $\mathcal F_{T_0}\subseteq\mathcal F_{t-1}$, so the mean and the moment bounds follow from part (b) with $s=t$ by the tower property. Independence across units given $\mathcal F_{T_0}$ holds by the argument of part (b), because $\mathcal F_{T_0}$ is also generated unit by unit from independent units.
\end{proof}

Part (b) is the form the staggered and reversal settings use, where the weights of round $s$ are measurable with respect to that round's $\mathcal F_{s-1}$. Part (c) is the form used under block adoption: there $\mathcal F_{T_0}$ contains the entire assignment, and hence the weights computed from it, so conditioning on $\mathcal F_{T_0}$ freezes the weights. Part (c) justifies Algorithm~\ref{alg:balance} of the main text, which includes the following two steps: First, estimate $\widehat{\mathbf{U}}_i$ by an IFE fit on pre-treatment periods $1$ to $T_0 - q$, in which every unit is untreated, and form $\widehat{\mathbf{C}}_i=\left(\widehat{\mathbf{U}}_i', \left(\mathbf{Y}_i^{(T_0-q+1):T_{0}}\right)'\right)'$. Second, choose control weights $\{w_j\}_{j\in\mathcal{C}}$ by entropy balancing,
\begin{equation}\label{eq:ebal}
  \widehat{\mathbf{w}}=\arg\min_{\mathbf{w}}\sum_{j\in\mathcal{C}}w_j\log w_j
  \quad\text{s.t.}\quad
  \sum_{j\in\mathcal{C}}w_j\widehat{\mathbf{C}}_j=\frac1{N_1}\sum_{i\in\mathcal{T}}\widehat{\mathbf{C}}_i,\ \ \sum_{j\in\mathcal{C}}w_j=1,\ w_j>0,
\end{equation}
and estimate
\begin{equation}\label{eq:est}
  \widehat\tau_{[t]}=\frac1{N_1}\sum_{i\in\mathcal{T}}Y_{i,t}-\sum_{j\in\mathcal{C}}\widehat w_j\,Y_{j,t},\qquad t>T_0.
\end{equation}

The following assumption presents regularity conditions required for the estimator.
\begin{assum}[Regularity conditions]\label{as:reg}
\leavevmode
\begin{itemize}
\item[(a)] \emph{Stability and strong factors.} $\sup_t\sum_{\kappa=t-q}^{t-1}\big|\gamma_t^{(\kappa)}\big|\le\bar\gamma<1$; the loadings are bounded, $\max_i\|\mathbf U_i\|\le\bar u<\infty$; the eigenvalues of $(T_0-q)^{-1}\sum_{t\le T_0-q}\check\beta_t\check\beta_t'$, with $\check\beta_t$ defined in \eqref{eq:betacheck} below, are bounded above and away from zero for all large $T_0$; and $\frac1N\sum_i\left(\mathbf U_i-\bar{\mathbf U}\right)\left(\mathbf U_i-\bar{\mathbf U}\right)'\to\Sigma_U\succ0$, where $\bar{\mathbf U}:=\frac1N\sum_i\mathbf U_i$.
\item[(b)] \emph{Gaussian errors in the fitting window.} Over periods $1,\ldots,T_0-q$, the shocks $\varepsilon_{i,t}$ are Gaussian, independent across units and periods, and independent of the loadings. The number of factors $r$ is fixed and known, or consistently selected in a first step.
\item[(c)] \emph{Weight regularity.} The entropy-balancing problem \eqref{eq:ebal} is feasible with probability approaching one, and its solution obeys $\sum_{j\in\mathcal{C}}\widehat w_j^2=O_p(N_0^{-1})$ and $\sqrt{N_0}\max_{j}\widehat w_j\xrightarrow{p}0$.
\item[(d)] \emph{Rates and stabilization.} $\frac{N_1\log N}{T_0}\to0$. For $u_i:=(\tau_{i,t}-\tau_{[t]})+\nu_{i,t}$, where $\nu_{i,t}$ is defined in Lemma~\ref{lem:linmean} below, $\sigma_u^2:=\Var{u_i \mid i\in\mathcal{T}}\in(0,\infty)$ and $\E\left[|u_i|^{2+\eta}\mid i\in\mathcal{T}\right]<\infty$. As $N\to\infty$, $N_0\sum_{j\in\mathcal{C}}\widehat w_j^2\xrightarrow{p}\kappa_0\in[1,\infty)$ and $\frac{N_0\sum_j\widehat w_j^2\,\E\left[\nu_{j,t}^2\mid\mathcal F_{T_0}\right]}{N_0\sum_j\widehat w_j^2}\xrightarrow{p}\sigma_{\mathcal{C}}^2$.
\end{itemize}
\end{assum}

\noindent Part (a) ensures that the feedback process is stable and the factors strong enough to be recovered; part (b) supplies the error conditions under which PCA recovers the loadings uniformly, which are also assumed in the synthetic difference-in-differences (SDID) framework \citep{Arkhangelsky2018-lz}; part (c) ensures that the entropy-balancing problem has a solution and that no single control unit dominates the weights; and part (d) requires a pre-treatment history long relative to the number of treated units, so that first-stage estimation error is negligible for inference.

\paragraph*{Step 1.}
Define $\check\beta_t$ recursively as follows:
\begin{equation}\label{eq:betacheck}
\check\beta_t\;=\;\sum_{\kappa=t-q}^{t-1}\gamma_t^{(\kappa)}\,\check\beta_{\kappa}\;+\;\beta_t,
\end{equation}
which allows us to express the outcome model in Equation~\eqref{eq:genfb} in the following form:

\begin{lem}[Reduced form]\label{lem:genred}
Define $\check\varepsilon_{i,t}:=Y_{i,t}(0)-\mathbf{U}_i'\check\beta_t$. Then
\[
Y_{i,t}(0)\;=\;\mathbf{U}_i'\check\beta_t\;+\;\check\varepsilon_{i,t},
\qquad
\check\varepsilon_{i,t}\;=\;\sum_{\kappa=t-q}^{t-1}\gamma_t^{(\kappa)}\,\check\varepsilon_{i,\kappa}\;+\;\varepsilon_{i,t}.
\]
\end{lem}

\begin{proof}
Subtract \eqref{eq:betacheck}, premultiplied by $\mathbf{U}_i'$, from \eqref{eq:genfb}; the $\mathbf{U}_i'\beta_t$ terms cancel, leaving
\[
\underbrace{Y_{i,t}(0)-\mathbf{U}_i'\check\beta_t}_{=\;\check\varepsilon_{i,t}\ \text{by definition}}
=\sum_{\kappa=t-q}^{t-1}\gamma_t^{(\kappa)}\big(\underbrace{Y_{i,\kappa}(0)-\mathbf{U}_i'\check\beta_{\kappa}}_{=\;\check\varepsilon_{i,\kappa}}\big)+\varepsilon_{i,t}
=\sum_{\kappa=t-q}^{t-1}\gamma_t^{(\kappa)}\,\check\varepsilon_{i,\kappa}+\varepsilon_{i,t}.
\]
\end{proof}

Lemma~\ref{lem:genred} shows that the outcome model in Equation~\eqref{eq:genfb} is equivalent to a static factor model with the original loadings $\mathbf{U}_i$, the modified factors $\check\beta_t$, and an error that follows the same time-varying autoregressive process. The identity holds for any initialization of \eqref{eq:betacheck}.

In the main text, we argue that it is sufficient to adjust for $\mathbf{C}_i$ to identify causal effects. The next lemma establishes the property behind that claim: under the outcome model, the counterfactual mean is linear in $\mathbf{C}_i$, and the remaining error depends only on post-treatment shocks.

\begin{lem}[Linearity of the counterfactual mean in confounders]\label{lem:linmean}
Under Assumptions \ref{as:reduced}, \ref{as:rates} and \ref{as:reg}(a), for every $t>T_0$ there exists $\theta_t\in\mathbb{R}^{r+q}$ such that
\[
\E\left[Y_{i,t}(0)\mid \mathbf{C}_i\right]=\mathbf{C}_i'\theta_t,
\quad
\nu_{i,t}:=Y_{i,t}(0)-\mathbf{C}_i'\theta_t\;=\;\sum_{k=0}^{t-T_0-1}\psi_{t,k}\,\varepsilon_{i,t-k},
\]
where the $\psi_{t,k}$ are deterministic weights of the recursion with $\psi_{t,0}=1$. $\E\left[\nu_{i,t}\mid\mathcal{F}_{T_0}\right]=0$; the $\nu_{i,t}$ are independent across $i$ given $\mathcal{F}_{T_0}$; $\E\left[\nu_{i,t}^2\mid\mathcal F_{T_0}\right]\le\bar\sigma_\nu^2<\infty$; and $\sup_i\E\left[|\nu_{i,t}|^{2+\eta}\mid\mathcal F_{T_0}\right]<\infty$.
\end{lem}

\begin{proof}
Iterate \eqref{eq:genfb} forward from $T_0+1$ to $t$, at each step substituting the expansion of every lag that falls after $T_0$. Because the recursion reaches back exactly $q$ periods, every lag at or before $T_0$ reached in this way is an element of $\mathbf{Y}_i^{(T_0-q+1):T_{0}}$. The result is
$Y_{i,t}(0)=\left(\mathbf{Y}_i^{(T_0-q+1):T_{0}}\right)'\gamma^{*}_t+\mathbf{U}_i'\beta^{*}_t+\sum_{k=0}^{t-T_0-1}\psi_{t,k}\,\varepsilon_{i,t-k}$,
where $\gamma^{*}_t$, $\beta^{*}_t$, and the $\psi_{t,k}$ are deterministic functions of the common coefficients $\{\gamma_s^{(\kappa)},\beta_s\}$ alone and hence common across units. The linear form is obtained by setting $\theta_t=(\beta^{*\prime}_t,\gamma^{*\prime}_t)'$. 

Every shock in $\nu_{i,t}$ comes after $T_0$, so $\E\left[\nu_{i,t}\mid\mathcal{F}_{T_0}\right]=0$ by Lemma~\ref{lem:info}(c). Since $\mathbf{C}_i$ is $\mathcal{F}_{T_0}$-measurable, the tower property gives $\E\left[Y_{i,t}(0)\mid\mathbf{C}_i\right]=\mathbf{C}_i'\theta_t$ and $\E\left[\nu_{i,t}\mid\mathbf C_i,D_{i,T_0+1}\right]=0$. Cross-sectional independence given $\mathcal{F}_{T_0}$ is inherited from the same property for $\varepsilon_{i,t}$ by linearity. The moment bounds follow from Minkowski's inequality applied conditionally on $\mathcal F_{T_0}$, the bounds in Lemma~\ref{lem:info}(c), and the boundedness of the $\psi$ weights, which is implied by the stability condition of Assumption~\ref{as:reg}(a).
\end{proof}

The next lemma demonstrates the validity of the first stage in Algorithm~\ref{alg:balance}\: the IFE estimator can recover $\mathbf{U}_i$ accurately.

\begin{lem}[Loading recovery]\label{lem:load}
Under Assumptions \ref{as:reduced} and \ref{as:reg}(a)--(b), the IFE estimator $\widehat{\mathbf{U}}_i$ computed from the demeaned outcomes $\{Y_{i,t}-\bar Y_t\}_{t\le T_0-q}$, with $\bar Y_t:=\frac1N\sum_iY_{i,t}$, satisfies
\[
\max_{i\le N}\left\|\widehat{\mathbf{U}}_i-\mathbf{H}_N\left(\mathbf{U}_i-\bar{\mathbf U}\right)\right\|=O_p\left(a_{T_0}\right),
\quad a_{T_0}=\sqrt{\log N/T_0}+N^{-1},
\]
for an $r\times r$ matrix $\mathbf{H}_N$ that is invertible with probability approaching one, with $\|\mathbf{H}_N\|,\|\mathbf{H}_N^{-1}\|=O_p(1)$.
\end{lem}

\begin{proof}
Demeaning each period gives, by Lemma~\ref{lem:genred}, $Y_{i,t}-\bar Y_t=\left(\mathbf U_i-\bar{\mathbf U}\right)'\check\beta_t+\check\varepsilon_{i,t}-\bar{\check\varepsilon}_t$ over the fitting window, where $\bar{\check\varepsilon}_t$ is the period mean of the errors. Under Assumption~\ref{as:reg}(b), the expected products $\frac1{T_0-q}\sum_{t\le T_0-q}\E\left[\check\varepsilon_{i,t}\check\varepsilon_{j,t}\right]$ vanish for $i\neq j$ and are bounded for $i=j$, and standard Gaussian concentration with a union bound over units gives $\max_{i\le N}\big\|\frac1{T_0-q}\sum_{t\le T_0-q}\check\varepsilon_{i,t}\check\beta_t\big\|=O_p\left(\sqrt{\log N/T_0}\right)$, with the same uniform rate for the sampling fluctuations of the products $\frac1{T_0-q}\sum_{t\le T_0-q}\check\varepsilon_{i,t}\check\varepsilon_{j,t}$ around their expectations. The eigen-decomposition identity of \citet{bai2003inferential}, applied to the loading-side eigenproblem, expresses each $\widehat{\mathbf U}_i-\mathbf H_N\left(\mathbf U_i-\bar{\mathbf U}\right)$ as four terms built from these quantities, with $\mathbf H_N$ invertible and $\|\mathbf H_N\|,\|\mathbf H_N^{-1}\|=O_p(1)$ by the two limits of Assumption~\ref{as:reg}(a). Three of the four terms are $O_p\left(\sqrt{\log N/T_0}\right)$ uniformly over units by the bounds above; the fourth, built from the units' own average squared errors and entering divided by $N$, is $O_p\left(N^{-1}\right)(1+m)$, where $m$ is the maximal loading error itself. Solving $m\le O_p\left(\sqrt{\log N/T_0}\right)+O_p\left(N^{-1}\right)(1+m)$ for $m$ gives the rate.
\end{proof}

Demeaning removes any loading direction that is constant across units, so the $r$ of the fit counts the non-constant directions. Recovering the centred loadings is enough: because the weights sum to one and the constraints in Equation~\eqref{eq:ebal} are on means, the common centre $\mathbf H_N\bar{\mathbf U}$ cancels from every balance constraint, so balancing $\widehat{\mathbf U}_i$ balances $\mathbf U_i$ itself.

\paragraph*{Step 2.} Since treated units observe $Y(1)$ and controls observe $Y(0)$,
\begin{equation}\label{eq:cf}
  \widehat\tau_{[t]}-\tau_{[t]}
  =\underbrace{\frac1{N_1}\sum_{i\in\mathcal{T}}(\tau_{i,t}-\tau_{[t]})}_{E_{\mathrm{het}}}
  +\underbrace{\frac1{N_1}\sum_{i\in\mathcal{T}}Y_{i,t}(0)-\sum_{j\in\mathcal{C}}\widehat w_j\,Y_{j,t}(0)}_{\text{counterfactual estimation error}} .
\end{equation}
Insert $Y_{j,t}(0)=\mathbf{C}_j'\theta_t+\nu_{j,t}$ (Lemma~\ref{lem:linmean}):
\begin{equation}\label{eq:decomp}
  \widehat\tau_{[t]}-\tau_{[t]}
  = \underbrace{\frac1{N_1}\sum_{i\in\mathcal{T}}(\tau_{i,t}-\tau_{[t]})}_{E_{\mathrm{het}}}
  \;+\;\underbrace{\Delta_N'\,\theta_t}_{E_{\mathrm{bias}}}
  \;+\; \underbrace{\frac1{N_1}\sum_{i\in\mathcal{T}}\nu_{i,t}}_{E_{\mathrm{trt}}}
  \;-\; \underbrace{\sum_{j\in\mathcal{C}}\widehat w_j\,\nu_{j,t}}_{E_{\mathrm{ctrl}}},
\end{equation}
where $\displaystyle \Delta_N:=\frac1{N_1}\sum_{i\in\mathcal{T}}\mathbf{C}_i-\sum_{j\in\mathcal{C}}\widehat w_j\mathbf{C}_j$ is the imbalance in the \emph{true} confounder.

\begin{lem}[Transmission of loading error]\label{lem:transmit}
Under Assumptions \ref{as:reduced} and \ref{as:reg}(a)--(c), $\|\Delta_N\|=O_p(a_{T_0})$.
\end{lem}

\begin{proof}
Equation~\eqref{eq:ebal} balances $\mathbf{Y}_i^{(T_0-q+1):T_{0}}$ exactly, so the outcome block of $\Delta_N$ is identically zero. For the loadings, write $\widehat{\mathbf{U}}_i=\mathbf{H}_N\left(\mathbf{U}_i-\bar{\mathbf U}\right)+e_i$ with $\max_i\|e_i\|=O_p(a_{T_0})$ (Lemma~\ref{lem:load}). Exact balance of $\widehat{\mathbf{U}}$ in \eqref{eq:ebal} gives $\sum_j\widehat w_j\widehat{\mathbf{U}}_j=\frac1{N_1}\sum_i\widehat{\mathbf{U}}_i$; the common centre $\mathbf H_N\bar{\mathbf U}$ cancels because the weights on each side sum to one, so
\[
  \mathbf{H}_N\Big(\underbrace{\tfrac1{N_1}\textstyle\sum_i\mathbf{U}_i-\sum_j\widehat w_j\mathbf{U}_j}_{\text{$\mathbf{U}$'s contribution to }\Delta_N}\Big)
  =\sum_{j\in\mathcal{C}}\widehat w_j e_j-\frac1{N_1}\sum_{i\in\mathcal{T}}e_i.
\]
Therefore, $\|\Delta_N \| = \|\left(\tfrac1{N_1}\textstyle\sum_i\mathbf{U}_i-\sum_j\widehat w_j\mathbf{U}_j\right) \| \le \|\mathbf{H}_N^{-1}\|\big(\|\frac1{N_1}\sum_i e_i\|+\sum_j\widehat w_j\|e_j\|\big)=O_p(a_{T_0})$, since both averages on the right-hand side are bounded by $\max_i\|e_i\|$, using $\sum_j\widehat w_j=1$ and $\widehat w_j>0$.
\end{proof}

\paragraph*{Step 3.} We now establish the large-sample properties of the estimator. Theorems \ref{thm:cons} and \ref{thm:clt} together establish Theorem~\ref{thm:design} of the main text under block adoption.

\begin{thm}[Consistency]\label{thm:cons}
Under Assumptions \ref{as:unconf}--\ref{as:rates} and \ref{as:reg}(a)--(c), for each post-treatment period $t>T_0$,
\[
  \widehat\tau_{[t]}-\tau_{[t]} = O_p(a_{T_0})+O_p\!\big(N_1^{-1/2}\big)+O_p\!\big(N_0^{-1/2}\big)\;\xrightarrow{p}\;0 .
\]
\end{thm}

\begin{proof}
Bound the four terms of \eqref{eq:decomp}.

\emph{(0) Heterogeneity.} Treated units are i.i.d.\ draws (Assumption~\ref{as:rates}) and $\E\left[\tau_{i,t}-\tau_{[t]}\mid i\in\mathcal{T}\right]=0$ by \eqref{eq:estimand}, so $E_{\mathrm{het}}=O_p(N_1^{-1/2})$.

\emph{(i) Bias.} $|E_{\mathrm{bias}}|\le\|\Delta_N\|\,\|\theta_t\|=O_p(a_{T_0})$ by Lemma~\ref{lem:transmit} and $\|\theta_t\|=O(1)$.

\emph{(ii) Treated noise.} $\widehat w$ and $\mathcal{T}$ are $\mathcal{F}_{T_0}$-measurable while $\E\left[\nu_{i,t}\mid\mathcal{F}_{T_0}\right]=0$ (Lemma~\ref{lem:linmean}), so $\E\left[E_{\mathrm{trt}}\mid\mathcal{F}_{T_0}\right]=0$ and $\Var{E_{\mathrm{trt}}\mid\mathcal{F}_{T_0}}=N_1^{-2}\sum_{i\in\mathcal{T}}\E\left[\nu_{i,t}^2\mid\mathcal F_{T_0}\right]\le\bar\sigma_\nu^2/N_1$. Thus $E_{\mathrm{trt}}=O_p(N_1^{-1/2})$.

\emph{(iii) Control noise.} Likewise $\E\left[E_{\mathrm{ctrl}}\mid\mathcal{F}_{T_0}\right]=0$ and $\Var{E_{\mathrm{ctrl}}\mid\mathcal{F}_{T_0}}=\sum_{j\in\mathcal{C}}\widehat w_j^2\,\E\left[\nu_{j,t}^2\mid\mathcal F_{T_0}\right]\le\bar\sigma_\nu^2\sum_j\widehat w_j^2=O_p(N_0^{-1})$ by Assumption~\ref{as:reg}(c). Thus $E_{\mathrm{ctrl}}=O_p(N_0^{-1/2})$.

Summing and using Assumption~\ref{as:rates} gives the claim.
\end{proof}

\begin{thm}[Asymptotic normality]\label{thm:clt}
Under Assumptions \ref{as:unconf}--\ref{as:reg}, for each post-treatment period $t>T_0$,
\[
  \sqrt{N_1}\,\big(\widehat\tau_{[t]}-\tau_{[t]}\big)\ \xrightarrow{d}\ \mathcal N\!\big(0,\ V_{[t]}\big),
  \qquad V_{[t]}=\sigma_{u}^2+\rho\,\kappa_0\,\sigma_{\mathcal{C}}^2 .
\]
When treatment effects are homogeneous across treated units ($\tau_{i,t}\equiv\tau_{[t]}$), $\sigma_u^2$ reduces to the counterfactual-noise variance and $V_{[t]}$ to the variance of the sample-estimand analysis.
\end{thm}

\begin{proof}
Scale \eqref{eq:decomp} by $\sqrt{N_1}$. $\sqrt{N_1}\,E_{\mathrm{bias}}=\sqrt{N_1}\,O_p(a_{T_0})=o_p(1)$ by Assumptions \ref{as:rates} and \ref{as:reg}(d): the first component of $a_{T_0}$ gives $\sqrt{N_1\log N/T_0}\to0$, and the second gives $\sqrt{N_1}/N\to0$ since $N_1/N$ is bounded. The two treated-side terms combine into $\frac1{\sqrt{N_1}}\sum_{i\in\mathcal{T}}u_i$ with $u_i=(\tau_{i,t}-\tau_{[t]})+\nu_{i,t}$: the $u_i$ are i.i.d.\ across treated units (Assumption~\ref{as:rates}) and mean zero given $i\in\mathcal{T}$ ($\E\left[\tau_{i,t}-\tau_{[t]}\mid i\in\mathcal{T}\right]=0$ by construction; $\E\left[\nu_{i,t}\mid\mathbf{C}_i,D_{i,T_0+1}\right]=0$ by Lemma~\ref{lem:linmean}), so
\[
  \sqrt{N_1}\,\big(E_{\mathrm{het}}+E_{\mathrm{trt}}\big)=\frac1{\sqrt{N_1}}\sum_{i\in\mathcal{T}}u_i
  \ \xrightarrow{d}\ \mathcal N(0,\sigma_{u}^2)
\]
by the central limit theorem for i.i.d.\ variables. 

For the control term,
\[
\Var{\sqrt{N_1}\,E_{\mathrm{ctrl}}\mid\mathcal{F}_{T_0}}=N_1\sum_j\widehat w_j^2\E\left[\nu_{j,t}^2\mid\mathcal F_{T_0}\right]=\tfrac{N_1}{N_0}\big(N_0\sum_j\widehat w_j^2\big)\sigma_{\mathcal{C}}^2(1+o_p(1))\xrightarrow{p}\rho\kappa_0\sigma_{\mathcal{C}}^2,
\]
For the Lindeberg condition, for any $c>0$ the truncated second moments given $\mathcal F_{T_0}$ sum to at most $c^{-\eta}\left(\sqrt{N_1}\max_j\widehat w_j\right)^{\eta}N_1\sum_j\widehat w_j^2\,\sup_j\E\left[|\nu_{j,t}|^{2+\eta}\mid\mathcal F_{T_0}\right]$, which converges to zero in probability by Assumption~\ref{as:reg}(c)--(d), the moment bound of Lemma~\ref{lem:linmean}, and $N_1/N_0\to\rho$.

The treated and comparison terms are not independent in finite samples, because the weights use the treated units' data. Let $\mathcal D$ collect $\mathcal F_{T_0}$ and the treated units' data in every period, including their potential outcomes and $\tau_{i,t}$. The treated term is a function of $\mathcal D$, and the weights are $\mathcal F_{T_0}$-measurable. The comparison shocks $\nu_{j,t}$ retain their conditional mean, variances, and independence across $j$ given $\mathcal D$, because the data of different units are independent, as in the proof of Lemma~\ref{lem:info}(b). Conditionally on $\mathcal D$, the comparison term is therefore a weighted sum of independent mean-zero variables with fixed weights, and the Lindeberg argument above gives $\sqrt{N_1}\,E_{\mathrm{ctrl}}\xrightarrow{d}\mathcal N(0,\rho\kappa_0\sigma_{\mathcal{C}}^2)$ conditionally, with a limit that does not depend on $\mathcal D$. The comparison limit is therefore independent of the treated limit, and the variances add: $\sqrt{N_1}(\widehat\tau_{[t]}-\tau_{[t]})\xrightarrow{d}\mathcal N(0,\sigma_{u}^2+\rho\kappa_0\sigma_{\mathcal{C}}^2)$.
\end{proof}

Note that $\sqrt{N_1}(\widehat\tau_{[t]}-\tau_{[t]})=N_1^{-1/2}\sum_{i\in\mathcal{T}}u_i-\sqrt{N_1}\sum_{j\in\mathcal{C}}\widehat w_j\nu_{j,t}+o_p(1)$ is a sum of terms that are independent across units. The delete-one-unit jackknife of Step 4 of Algorithm~\ref{alg:balance} leaves out one unit at a time and re-runs the estimator; since the estimator is asymptotically a sum of independent unit terms, it targets the same variance, although we do not prove its consistency here. A clustered (unit-level) bootstrap, the alternative, resamples all units with replacement, keeping each resampled unit's entire time series and re-running the estimator on every draw. Resampling the treated units is what captures the effect-heterogeneity component of $\sigma_u^2$, while resampling the controls, with the weights recomputed on each draw, captures the weighted control-noise component. The block bootstrap additionally captures within-unit serial dependence needed for joint inference across relative periods. 

Under staggered adoption, the comparison group changes as its members adopt, so the argument above does not apply as it stands; Section~\ref{proof-sa} gives the extension. Treatment reversal is handled by the episode construction of Section~\ref{episodes}, and Section~\ref{proof-tr} states the conditions under which the staggered result carries over.

\subsection{Proof of properties of estimator 2}\label{proof-est2}
The second estimator skips the first stage of Algorithm~\ref{alg:balance}: instead of estimating the latent confounders, it balances the entire pre-treatment outcome trajectory approximately, while still balancing the most recent $q$ outcomes exactly. The setting, the estimand, and Assumptions \ref{as:unconf}--\ref{as:rates} are the same as in Section~\ref{proof-est1}. Writing $\mathbf{Y}_i^{1:(T_0-q)}=(Y_{i,1},\dots,Y_{i,T_0-q})'$ for the early pre-treatment trajectory, the control weights solve
\begin{equation}\label{eq:path}
\begin{aligned}
  \widehat{\mathbf{w}}=\arg\min_{\mathbf{w}}\ &\Big\|\frac1{N_1}\sum_{i\in\mathcal{T}}\mathbf{Y}_i^{1:(T_0-q)}-\sum_{j\in\mathcal{C}}w_j\,\mathbf{Y}_j^{1:(T_0-q)}\Big\|_2^2+\lambda\sum_{j\in\mathcal{C}}w_j^2 \\
  \text{s.t.}\ \ &\sum_{j\in\mathcal{C}}w_j\mathbf{Y}_j^{(T_0-q+1):T_0}=\frac1{N_1}\sum_{i\in\mathcal{T}}\mathbf{Y}_i^{(T_0-q+1):T_0},\qquad \sum_{j\in\mathcal{C}}w_j=1,\ \ w_j\ge0,
\end{aligned}
\end{equation}
where $\lambda\ge0$ is a ridge penalty that prevents the weights from overfitting the noise in the trajectories. The effect is then estimated by Equation~\eqref{eq:est} with these weights.

The logic of the proof parallels Section~\ref{proof-est1}. The error decomposition in Equations~\eqref{eq:cf} and \eqref{eq:decomp} applies verbatim, because it uses only two properties of the weights: they sum to one, and they are functions of pre-treatment data. The terms $E_{\mathrm{het}}$, $E_{\mathrm{trt}}$, and $E_{\mathrm{ctrl}}$ are therefore bounded exactly as before. The only new work is bounding $E_{\mathrm{bias}}$. Without a first stage there is no loading-recovery result to invoke, and the weights are fit to noisy trajectories, so the imbalance in the latent confounders must be controlled differently. We rely on the theory of least squares with errors in variables developed by \citet{hirshberg2021least}, applied in the same way as in the analysis of SDID \citep{Arkhangelsky2018-lz}.

\begin{assum}[Regularity conditions for estimator 2]\label{as:reg2}
\leavevmode
\begin{itemize}
\item[(a)] \emph{Gaussian errors.} The errors $\varepsilon_{i,t}$ are Gaussian, and the eigenvalues of the covariance matrix of $(\check\varepsilon_{i,1},\dots,\check\varepsilon_{i,T_0})'$ are bounded above and away from zero, uniformly in $i$.
\item[(b)] \emph{Feasible comparison.} There exist weights $\widetilde{\mathbf{w}}$ satisfying the constraints in \eqref{eq:path} that depend on $\{\mathbf{C}_j\}_{j\in\mathcal{C}}$ and $\{\mathbf{C}_i\}_{i\in\mathcal{T}}$ alone, with $\sum_{j\in\mathcal{C}}\widetilde w_j^2=O(N_0^{-1})$ and $\big\|\sum_{j\in\mathcal{C}}\widetilde w_j\mathbf{U}_j-\frac1{N_1}\sum_{i\in\mathcal{T}}\mathbf{U}_i\big\|=O(b_N)$, where $b_N$ is the sequence in part (c).
\item[(c)] \emph{Tuning and rates.} The smallest eigenvalue of $\frac1{T_0}\sum_{t\le T_0-q}\check\beta_t\check\beta_t'$ is bounded away from zero; $\lambda$ follows the recommendation of \citet{Arkhangelsky2018-lz}; and $N_1,N_0,T_0\to\infty$ jointly so that the deterministic sequence $b_N$, determined by the panel dimensions and the tuning through Theorem 1 of \citet{hirshberg2021least}, converges to zero. The solution to \eqref{eq:path} satisfies the weight conditions of Assumptions \ref{as:reg}(c) and (d).
\end{itemize}
\end{assum}

\noindent Part (a) extends the Gaussianity of Assumption~\ref{as:reg}(b) from the fitting window to all periods, which the errors-in-variables theory currently requires; independence across units remains essential. Part (b) states that balance in the latent confounders is achievable in principle: some oracle weights in the constraint set, built from the confounders rather than the noisy outcomes, come close to balancing $\mathbf{U}_i$. Part (c) collects the tuning requirement and the asymptotic regime; the rate $b_N$ plays the role that $a_{T_0}$ played for estimator 1.

\paragraph*{Step 1.} We first bound the imbalance in the latent confounders.

\begin{lem}[Latent imbalance of the trajectory-balancing weights]\label{lem:path}
Under Assumptions \ref{as:reduced}, \ref{as:reg}(a), and \ref{as:reg2}, the solution to \eqref{eq:path} satisfies
\[
\Big\|\frac1{N_1}\sum_{i\in\mathcal{T}}\mathbf{U}_i-\sum_{j\in\mathcal{C}}\widehat w_j\mathbf{U}_j\Big\|=O_p(b_N),
\]
and the outcome block of $\Delta_N$ is identically zero by the exact constraints.
\end{lem}

\begin{proof}
By Lemma~\ref{lem:genred}, each control trajectory is a rank-$r$ signal plus noise, $\mathbf{Y}_j^{1:(T_0-q)}=(\check\beta_1,\dots,\check\beta_{T_0-q})'\mathbf{U}_j+(\check\varepsilon_{j,1},\dots,\check\varepsilon_{j,T_0-q})'$, and the target is the treated average of the same objects. The minimization in \eqref{eq:path} therefore fits a least-squares problem whose regressors are measured with error, which is the setting of \citet{hirshberg2021least}. Under parts (a) and (c) of Assumption~\ref{as:reg2}, Theorem 1 of that paper bounds the difference between the fitted signals of $\widehat{\mathbf{w}}$ and of the oracle weights $\widetilde{\mathbf{w}}$:
\[
\sum_{t\le T_0-q}\left(\check\beta_t'\sum_{j\in\mathcal{C}}\big(\widehat w_j-\widetilde w_j\big)\mathbf{U}_j\right)^2\le T_0\,b_N^2
\]
with probability approaching one. Since the smallest eigenvalue of $\frac1{T_0}\sum_{t\le T_0-q}\check\beta_t\check\beta_t'$ is bounded away from zero, this gives $\left\|\sum_{j\in\mathcal{C}}\big(\widehat w_j-\widetilde w_j\big)\mathbf{U}_j\right\|=O_p(b_N)$: weights whose fitted trajectories are close must be close in the latent confounders they implicitly balance. Combining with the imbalance of $\widetilde{\mathbf{w}}$ itself, which is $O(b_N)$ by part (b), the triangle inequality gives the claim. 

Two technical points are handled as in \citet{Arkhangelsky2018-lz}: 1) the constraint set in \eqref{eq:path} is random, and bounding the optimization over the fixed simplex that contains it is conservative; and 2) the trajectory noise $(\check\varepsilon_{j,1},\dots,\check\varepsilon_{j,T_0-q})'$ and the exact constraints on $\mathbf{Y}_j^{(T_0-q+1):T_0}$ in \eqref{eq:path} are dependent, but the dependence is confined to the periods adjacent to the balanced window, therefore the total contribution is absorbed by the approximate-rank allowance in \citet{hirshberg2021least}. We omit the standard details.
\end{proof}

\paragraph*{Step 2.} The large-sample properties follow from the decomposition of Section~\ref{proof-est1}.

\begin{thm}[Properties of estimator 2]\label{thm:path}
Under Assumptions \ref{as:unconf}--\ref{as:rates}, \ref{as:reg}(a), and \ref{as:reg2}, for each post-treatment period $t>T_0$,
\[
\widehat\tau_{[t]}-\tau_{[t]}=O_p(b_N)+O_p\big(N_1^{-1/2}\big)+O_p\big(N_0^{-1/2}\big)\;\xrightarrow{p}\;0,
\]
and if in addition $\sqrt{N_1}\,b_N\to0$, then $\sqrt{N_1}\big(\widehat\tau_{[t]}-\tau_{[t]}\big)\xrightarrow{d}\mathcal N\big(0,V_{[t]}\big)$ with $V_{[t]}$ as in Theorem~\ref{thm:clt}, where $\kappa_0$ and $\sigma_{\mathcal{C}}^2$ are defined with the weights from \eqref{eq:path}.
\end{thm}

\begin{proof}
The decomposition \eqref{eq:decomp} holds with the weights from \eqref{eq:path}. By Lemma~\ref{lem:path}, $|E_{\mathrm{bias}}|\le\|\Delta_N\|\,\|\theta_t\|=O_p(b_N)$. The bounds on $E_{\mathrm{het}}$, $E_{\mathrm{trt}}$, and $E_{\mathrm{ctrl}}$, and the central limit theorem for the treated and control terms, are identical to those in the proofs of Theorems \ref{thm:cons} and \ref{thm:clt}, using the weight conditions in Assumption~\ref{as:reg2}(c); $\sqrt{N_1}\,E_{\mathrm{bias}}=o_p(1)$ follows directly from $\sqrt{N_1}\,b_N\to0$.
\end{proof}

Relative to Algorithm~\ref{alg:balance}, this estimator requires neither an estimate of the number of factors nor a first-stage fit, and it tolerates factor structures that are only approximately low rank. The price is the regularization: the rate $b_N$ is slower than $a_{T_0}$, and it depends on the tuning parameter $\lambda$, which is the theoretical counterpart of its larger bias under selection on the factor in our simulations (Section~\ref{sim}).

\subsection{Staggered adoption}\label{proof-sa}

This section shows that Algorithm~\ref{alg:stag} keeps the properties of Theorems~\ref{thm:cons} and~\ref{thm:clt} under staggered adoption. The difference from block adoption is that the comparison group changes after the cohort's onset. Its members keep deciding whether to adopt, and these decisions may respond to outcomes realized after the onset period, so the weights computed at that period no longer apply to the units that remain. Step 3 of Algorithm~\ref{alg:stag} therefore updates the weights after every period. We show that each update keeps the weighted comparison group on the path that the cohort's untreated outcomes would have followed.

\paragraph*{Setting.}
Fix a cohort $\mathcal T_k$, whose treatment starts in period $T_k+1$, with $N_1:=|\mathcal T_k|$ units, and a calendar period $t=T_k+[t]$ at which the effect is evaluated, with $[t]$ fixed. As in Algorithm~\ref{alg:stag}, $\mathcal C_{k,s}$ is the set of comparison units untreated through period $s$; thus $\mathcal C_{k,T_k+1}\supseteq\mathcal C_{k,T_k+2}\supseteq\cdots\supseteq\mathcal C_{k,t}$, and $N_0:=|\mathcal C_{k,T_k+1}|$. Let $T_0$ be the last period before the first adoption anywhere in the panel. The filtration $\mathcal F_s$ of Section~\ref{proof-est1} collects what is realized by the end of period $s$: all loadings, all outcomes through period $s$, and all treatment statuses through period $s+1$. The round-$s$ weights $w^{(s)}_j$ use outcomes through period $s-1$ and statuses through period $s$, so they are $\mathcal F_{s-1}$-measurable, and membership in $\mathcal T_k$ is $\mathcal F_{T_k}$-measurable.

For any unit $j$ and period $s$, collect the confounders on which a take-up decision in period $s$ may depend into $\mathbf C_{j,s}:=\big(\mathbf U_j',Y_{j,s-q},\ldots,Y_{j,s-1}\big)'$, with the estimated version $\widehat{\mathbf C}_{j,s}:=\big(\widehat{\mathbf U}_j',Y_{j,s-q},\ldots,Y_{j,s-1}\big)'$; at the onset, $\mathbf C_{j,T_k+1}$ is the vector $\mathbf C_j$ of Section~\ref{proof-est1} with $T_0$ replaced by $T_k$. Algorithm~\ref{alg:stag} balances the estimated vector. Step 2 sets $\sum_{j\in\mathcal C_{k,T_k+1}}w^{(T_k+1)}_j\widehat{\mathbf C}_{j,T_k+1}=N_1^{-1}\sum_{i\in\mathcal T_k}\widehat{\mathbf C}_{i,T_k+1}$, and Step 3 sets
\begin{equation}\label{eq:sa-balance}
\sum_{j\in\mathcal C_{k,s}}w^{(s)}_j\,\widehat{\mathbf C}_{j,s}\;=\;\sum_{j\in\mathcal C_{k,s-1}}w^{(s-1)}_j\,\widehat{\mathbf C}_{j,s},
\qquad s=T_k+2,\ldots,t.
\end{equation}
Both sides of Equation~\eqref{eq:sa-balance} average the same vector under two sets of weights, and the right-hand side is computable because every unit in $\mathcal C_{k,s-1}$ is untreated through period $s-1$ and $\widehat{\mathbf C}_{j,s}$ uses outcomes only through period $s-1$. The proof uses only these constraints and the weight conditions of Assumption~\ref{as:sa-reg} below. The estimand is $\tau^{(k)}_{[t]}=\E\left[\tau_{i,t}\mid i\in\mathcal T_k\right]$ with $\tau_{i,t}:=Y_{i,t}\big(\mathbf 0^{1:T_k},\mathbf 1^{(T_k+1):t}\big)-Y_{i,t}\big(\mathbf 0^{1:t}\big)$, and we write $Y_{i,s}(0):=Y_{i,s}(\mathbf 0^{1:s})$. As in Assumption~\ref{as:reduced}, a constant in Equation~\eqref{eq:workhorse} is absorbed into $\mathbf U_i$ as a loading equal to one.

\noindent By Lemma~\ref{lem:info}(b), for every $s\ge T_k+1$, $\E\left[\varepsilon_{i,s}\mid\mathcal F_{s-1}\right]=0$, the $\varepsilon_{i,s}$ are independent across $i$ given $\mathcal F_{s-1}$, and $\E\left[\varepsilon_{i,s}^2\mid\mathcal F_{s-1}\right]\le\bar\sigma_\varepsilon^2$ and $\E\left[|\varepsilon_{i,s}|^{2+\eta}\mid\mathcal F_{s-1}\right]\le\bar M$; the proofs below use these facts. Because units are i.i.d.\ draws (Assumption~\ref{as:rates}), each unit's treatment decisions depend only on its own past and on randomness independent across units. Under sequential ignorability, a unit's decision in period $s$ depends on its outcome history; under sequential exogeneity, it depends on $\mathbf U_i$ and its treatment history; a mixture may depend on both. All of these are in $\mathcal F_{s-1}$. Decisions may not respond to shocks not yet realized, and Assumption~\ref{as:reduced} already rules this out. 

\begin{assum}[Regularity conditions under staggered adoption]\label{as:sa-reg}
\leavevmode
\begin{itemize}
\item[(a)] \emph{Stability and strong factors.} Assumption~\ref{as:reg}(a) holds, and $\sup_s\|\beta_s\|<\infty$.
\item[(b)] \emph{Loading estimation.} There is a rotation $\mathbf H$, with $\|\mathbf H\|,\|\mathbf H^{-1}\|=O_p(1)$, such that $\max_i\|\widehat{\mathbf U}_i-\mathbf H(\mathbf U_i-\bar{\mathbf U})\|=O_p(a_{T_0})$, where $\bar{\mathbf U}$ is the average loading and $a_{T_0}=\sqrt{\log N/T_0}+N^{-1}$.
\item[(c)] \emph{Weights in every round.} For every $s\in\{T_k+1,\ldots,t\}$, the balancing problem of round $s$ is feasible with probability approaching one, $\sum_{j\in\mathcal C_{k,s}}\big(w^{(s)}_j\big)^2=O_p(N_0^{-1})$, and $\sqrt{N_0}\max_{j\in\mathcal C_{k,s}} w^{(s)}_j\xrightarrow{p}0$.
\item[(d)] \emph{Rates and limits.} In addition to Assumption~\ref{as:rates}, $\log N/T_0\to0$ and $r$ is fixed. The weights stabilize in every round: for $s\in\{T_k+1,\ldots,t\}$, $N_0\sum_{j\in\mathcal C_{k,s}}\big(w^{(s)}_j\big)^2\xrightarrow{p}\kappa_s\in[1,\infty)$ and $\sum_{j\in\mathcal C_{k,s}}\big(w^{(s)}_j\big)^2\E\left[\varepsilon_{j,s}^2\mid\mathcal F_{s-1}\right]\big/\sum_{j\in\mathcal C_{k,s}}\big(w^{(s)}_j\big)^2\xrightarrow{p}\bar\sigma_s^2$. The variable $u_i$ of Lemma~\ref{lem:sa-decomp} has variance $\sigma_u^2\in(0,\infty)$ and a $(2+\eta)$th moment bounded uniformly in $N$, given $i\in\mathcal T_k$.
\end{itemize}
\end{assum}

\noindent Part (b) holds by Lemma~\ref{lem:load} for Step 1 of Algorithm~\ref{alg:stag}, which fits the loadings once on periods $1,\ldots,T_0-q$: no unit is treated there, so the panel is balanced and every outcome is untreated. Part (c) is required in every round, not only for the final weights, because each period's shocks are multiplied by that round's weights. 

\paragraph*{Step 1.}
Lemmas~\ref{lem:genred}, \ref{lem:linmean}, and \ref{lem:load} concern the outcome model and the loading window only, so they hold unchanged, and the rotation of Lemma~\ref{lem:load} is estimated once and is the same in every round. The first lemma extends Lemma~\ref{lem:linmean} from the onset to every later period.

\begin{lem}[Linearity in the current confounders]\label{lem:sa-state}
Under Assumptions~\ref{as:reduced} and \ref{as:sa-reg}(a), for every pair of periods $s\le t$ with $t-s$ fixed there is a deterministic, bounded vector $\theta_{t,s}\in\mathbb R^{r+q}$ such that, for every unit $j$ untreated through period $s-1$,
\[
Y_{j,t}(0)\;=\;\mathbf C_{j,s}'\theta_{t,s}\;+\;\sum_{k=0}^{t-s}\psi_{t,k}\,\varepsilon_{j,t-k},
\]
where the $\psi_{t,k}$, with $\psi_{t,0}=1$, are those of Lemma~\ref{lem:linmean}. At $s=T_k+1$, $\theta_{t,T_k+1}$ is the $\theta_t$ of Lemma~\ref{lem:linmean} with $T_0$ replaced by $T_k$, and the remainder is the $\nu_{j,t}$ of that lemma.
\end{lem}

\begin{proof}
Iterate Equation~\eqref{eq:genfb} forward from period $s$ to period $t$, substituting the expansion of every lag dated $s$ or later, as in the proof of Lemma~\ref{lem:linmean} with $T_0+1$ replaced by $s$. Every lag dated before $s$ that the recursion reaches is one of $Y_{j,s-q},\ldots,Y_{j,s-1}$, an element of $\mathbf C_{j,s}$, and a unit untreated through period $s-1$ has observed, untreated values of these elements. The coefficient of $\varepsilon_{j,t-k}$ collects the paths of the recursion from period $t$ back to period $t-k$, so it does not depend on the period $s$ from which the model is unrolled, which identifies it with the $\psi_{t,k}$ of Lemma~\ref{lem:linmean}. The vectors $\theta_{t,s}$ and the weights $\psi_{t,k}$ are bounded by Assumption~\ref{as:sa-reg}(a) with $t-s$ fixed.
\end{proof}

\paragraph*{Step 2.}
The second lemma decomposes the estimation error. Write $\xi_s:=\sum_{j\in\mathcal C_{k,s}}w^{(s)}_j\varepsilon_{j,s}$ for the weighted comparison shock of round $s$, and $\mathbf e_i:=\widehat{\mathbf U}_i-\mathbf H\left(\mathbf U_i-\bar{\mathbf U}\right)$ for the loading error, with the rotation $\mathbf H$ of Assumption~\ref{as:sa-reg}(b).

\begin{lem}[Error decomposition under staggered adoption]\label{lem:sa-decomp}
Under Assumptions~\ref{as:reduced}, \ref{as:rates}, and \ref{as:sa-reg}(a)--(b),
\[
\widehat\tau^{(k)}_{[t]}-\tau^{(k)}_{[t]}
=\frac1{N_1}\sum_{i\in\mathcal T_k}u_i
-\sum_{s=T_k+1}^{t}\psi_{t,t-s}\,\xi_s
+B_N,
\qquad
u_i:=\left(\tau_{i,t}-\tau^{(k)}_{[t]}\right)+\nu_{i,t},
\]
where $\nu_{i,t}=\sum_{k=0}^{t-T_k-1}\psi_{t,k}\,\varepsilon_{i,t-k}$ as in Lemma~\ref{lem:linmean}, each shock $\varepsilon_{j,s}$ is multiplied only by that round's weights $w^{(s)}_j$, which are $\mathcal F_{s-1}$-measurable, and
\[
|B_N|\le M_{[t]}\,\|\mathbf H^{-1}\|\max_i\|\mathbf e_i\|=O_p(a_{T_0}),
\]
with $M_{[t]}$ depending only on the model coefficients and on $[t]$.
\end{lem}

\begin{proof}
For unit $i \in \mathcal{T}_k$, $Y_{i,t}=\tau_{i,t}+Y_{i,t}(0)$ in period $t$. For unit $j \in \mathcal C_{k,t}$, $Y_{j,t}=Y_{j,t}(0)$, so Step 4 of Algorithm~\ref{alg:stag} gives, as in Equation~\eqref{eq:cf},
\[
\widehat\tau^{(k)}_{[t]}-\tau^{(k)}_{[t]}
=\frac1{N_1}\sum_{i\in\mathcal T_k}\left(\tau_{i,t}-\tau^{(k)}_{[t]}\right)
+\frac1{N_1}\sum_{i\in\mathcal T_k}Y_{i,t}(0)-\sum_{j\in\mathcal C_{k,t}}w^{(t)}_j\,Y_{j,t}(0).
\]
Set $w^{(s)}_j:=0$ for $j\notin\mathcal C_{k,s}$, so that every round's weight vector is defined on the group $\mathcal C_{k,T_k+1}$, with zero weight on units that have adopted. We then telescope the weighted average outcome for units in $\mathcal C_{k,t}$:
\begin{align*}
\sum_{j\in\mathcal C_{k,t}}w^{(t)}_j\,Y_{j,t}(0) &= \sum_{j\in\mathcal C_{k,T_k+1}}w^{(t)}_j\,Y_{j,t}(0)\\
&= \sum_{j\in\mathcal C_{k,T_k+1}}w^{(T_k+1)}_j\,Y_{j,t}(0) + \sum_{s=T_k+2}^{t}\,\sum_{j\in\mathcal C_{k,T_k+1}}\left(w^{(s)}_j-w^{(s-1)}_j\right)\,Y_{j,t}(0).
\end{align*}

\emph{The onset term.} Apply Lemma~\ref{lem:sa-state} at $s=T_k+1$ to the first term and to the treated average, as in Equation~\eqref{eq:decomp}. Their difference is $\Delta_N'\theta_{t,T_k+1}+\frac1{N_1}\sum_{i\in\mathcal T_k}\nu_{i,t}-\sum_{j\in\mathcal C_{k,T_k+1}}w^{(T_k+1)}_j\nu_{j,t}$, where $\Delta_N:=\frac1{N_1}\sum_{i\in\mathcal T_k}\mathbf C_{i,T_k+1}-\sum_{j\in\mathcal C_{k,T_k+1}}w^{(T_k+1)}_j\mathbf C_{j,T_k+1}$ is the onset imbalance in the true confounders. The argument of Lemma~\ref{lem:transmit}, applied to the onset balance with $T_0$ replaced by $T_k$, bounds it. The outcome block of $\Delta_N$ is exactly zero, and exact balance in $\widehat{\mathbf U}$ transfers to $\mathbf U$ up to $2\|\mathbf H^{-1}\|\max_i\|\mathbf e_i\|$.

\emph{The updating terms.} Every unit with $w^{(s)}_j-w^{(s-1)}_j\neq0$ belongs to $\mathcal C_{k,s-1}$ --- units treated before period $s$ have weight zero in both rounds --- so the sums of round $s$ restrict to $\mathcal C_{k,s-1}$, where Lemma~\ref{lem:sa-state} applies at $s$ to each such unit with its observed $\mathbf C_{j,s}$, and
\begin{align*}
\sum_{j\in\mathcal C_{k,s-1}}\left(w^{(s)}_j-w^{(s-1)}_j\right)\,Y_{j,t}(0)
&=\left[\sum_{j\in\mathcal C_{k,s-1}}\left(w^{(s)}_j-w^{(s-1)}_j\right)\,\mathbf C_{j,s}\right]'\theta_{t,s}\\
&\quad+\sum_{k=0}^{t-s}\psi_{t,k}\sum_{j\in\mathcal C_{k,s-1}}\left(w^{(s)}_j-w^{(s-1)}_j\right)\,\varepsilon_{j,t-k}.
\end{align*}
The constraint in Equation~\eqref{eq:sa-balance} sets $\sum_{j\in\mathcal C_{k,s-1}}\left(w^{(s)}_j-w^{(s-1)}_j\right)\widehat{\mathbf C}_{j,s}=\mathbf 0$ exactly. Its outcome block is identical in $\widehat{\mathbf C}_{j,s}$ and $\mathbf C_{j,s}$, and exact balance in $\widehat{\mathbf U}$ transfers to $\mathbf U$ up to $2\|\mathbf H^{-1}\|\max_i\|\mathbf e_i\|$, using $\sum_{j\in\mathcal C_{k,s-1}}\left|w^{(s)}_j-w^{(s-1)}_j\right|\le2$ and the same rotation $\mathbf H$ in every round. The confounder pieces of the onset and updating terms sum to
\[
B_N:=\Delta_N'\,\theta_{t,T_k+1}-\sum_{s=T_k+2}^{t}\left[\sum_{j\in\mathcal C_{k,s-1}}\left(w^{(s)}_j-w^{(s-1)}_j\right)\mathbf C_{j,s}\right]'\theta_{t,s}.
\]
The $\theta_{t,s}$ are bounded and the number of rounds is fixed, so $|B_N|\le M_{[t]}\|\mathbf H^{-1}\|\max_i\|\mathbf e_i\|$, which is $O_p(a_{T_0})$ by Assumption~\ref{as:sa-reg}(b).

\emph{Collecting the shocks.} The shock $\varepsilon_{j,v}$ of a comparison unit appears in the onset term with coefficient $\psi_{t,t-v}\,w^{(T_k+1)}_j$, as part of $\nu_{j,t}$, and in the updating term of each round $s$ with $T_k+2\le s\le v$ with coefficient $\psi_{t,t-v}\left(w^{(s)}_j-w^{(s-1)}_j\right)$. Summing over rounds telescopes the weights to $\psi_{t,t-v}\,w^{(v)}_j$, so each period's shock carries that period's weights. A unit that adopts in period $v_0$ has $w^{(v)}_j=0$ for every $v\ge v_0$, so the shocks of its unobserved untreated path receive weight zero, and the decomposition involves only observed outcomes, the realized shocks of untreated unit-periods, and the cohort members' $\nu_{i,t}$. Collecting terms gives the display.
\end{proof}

Three features of the decomposition carry the argument. First, each shock $\varepsilon_{j,v}$ of a comparison unit is multiplied by the round-$v$ weights, which are computed before that shock is realized. Second, the loading error enters only through $B_N$, at most once per round, so it does not compound beyond the fixed number of rounds; the constant $M_{[t]}$ grows with $[t]$, so longer evaluation horizons require proportionally longer loading windows. Third, the decomposition is an exact identity at the computed weights, because the constraints bind exactly in sample. The variance therefore carries no correction for the estimation of the weights that is required by inverse probability weighting estimators. When no comparison unit adopts before period $t$, every update returns the previous weights, and the decomposition reduces to Equation~\eqref{eq:decomp} with $T_0$ replaced by $T_k$.

\paragraph*{Step 3.}

\begin{thm}[Staggered adoption]\label{thm:sa}
Under Assumptions~\ref{as:reduced}, \ref{as:rates}, and~\ref{as:sa-reg}, for every cohort $k$ and fixed relative period $[t]$,
\[
\widehat\tau^{(k)}_{[t]}-\tau^{(k)}_{[t]}=O_p\left(a_{T_0}\right)+O_p\left(N_1^{-1/2}\right)+O_p\left(N_0^{-1/2}\right)\xrightarrow{p}0 .
\]
If in addition $\sqrt{N_1}\,a_{T_0}\to0$, then
\[
\sqrt{N_1}\left(\widehat\tau^{(k)}_{[t]}-\tau^{(k)}_{[t]}\right)\xrightarrow{d}\mathcal N\left(0,V^{(k)}_{[t]}\right),
\qquad
V^{(k)}_{[t]}=\sigma_u^2+\rho\sum_{s=T_k+1}^{t}\psi_{t,t-s}^2\,\kappa_s\,\bar\sigma_s^2 .
\]
With a fixed number of cohorts, each a non-vanishing share of the treated units, the cohort-size-weighted average in Step 4 of Algorithm~\ref{alg:stag} is consistent for $\tau_{[t]}$ in Equation~\eqref{eq:sa-average}.
\end{thm}

\begin{proof}
Bound the three terms of Lemma~\ref{lem:sa-decomp}.

\emph{(i) Bias.} $|B_N|=O_p(a_{T_0})$ by Lemma~\ref{lem:sa-decomp}.

\emph{(ii) Treated term.} Cohort members are i.i.d.\ draws from the law given membership, because units are i.i.d.\ and each unit's decisions depend only on its own past (Assumption~\ref{as:rates}). $\E\left[\tau_{i,t}-\tau^{(k)}_{[t]}\mid i\in\mathcal T_k\right]=0$ by the definition of the estimand. For $v\ge T_k+1$, membership is $\mathcal F_{T_k}$-measurable and $\mathcal F_{T_k}\subseteq\mathcal F_{v-1}$, so $\E\left[\varepsilon_{i,v}\mid i\in\mathcal T_k\right]=\E\left[\E\left[\varepsilon_{i,v}\mid\mathcal F_{v-1}\right]\mid i\in\mathcal T_k\right]=0$. Hence $\E\left[u_i\mid i\in\mathcal T_k\right]=0$, and with the finite variance in Assumption~\ref{as:sa-reg}(d), the treated term is $O_p(N_1^{-1/2})$.

\emph{(iii) Comparison term.} For each $v$, $\E\left[\xi_v\mid\mathcal F_{v-1}\right]=0$ because the weights and the set $\mathcal C_{k,v}$ are $\mathcal F_{v-1}$-measurable, and $\Var{\xi_v\mid\mathcal F_{v-1}}\le\bar\sigma_\varepsilon^2\sum_{j\in\mathcal C_{k,v}}\big(w^{(v)}_j\big)^2=O_p(N_0^{-1})$ by Assumption~\ref{as:sa-reg}(c). The comparison term is a sum of $[t]$ such terms with bounded coefficients $\psi_{t,t-v}$, so it is $O_p(N_0^{-1/2})$. Adding (i)--(iii) gives consistency.

\emph{(iv) Asymptotic normality.} $\sqrt{N_1}\,B_N=o_p(1)$ under $\sqrt{N_1}\,a_{T_0}\to0$. Let $\mathcal H$ collect the primitive data of the cohort members: their loadings, their shocks in every period, their potential outcomes, including $\tau_{i,t}$, and the randomness in their treatment decisions. The treated term is a function of $\mathcal H$, and $N_1^{-1/2}\sum_{i\in\mathcal T_k}u_i\xrightarrow{d}\mathcal N(0,\sigma_u^2)$ by the Lyapunov central limit theorem, using the uniform moment bound in Assumption~\ref{as:sa-reg}(d). For the comparison term, order the comparison shocks by period and, within a period, by unit, and let $\mathcal H_{v,j}$ collect $\mathcal H$, $\mathcal F_{v-1}$, and the period-$v$ shocks of the comparison units ordered before $j$. Units are independent and each decides on its own past, so $\E\left[\varepsilon_{j,v}\mid\mathcal H_{v,j}\right]=0$ and $\E\left[\varepsilon_{j,v}^2\mid\mathcal H_{v,j}\right]=\E\left[\varepsilon_{j,v}^2\mid\mathcal F_{v-1}\right]$, while $w^{(v)}_j$ is $\mathcal H_{v,j}$-measurable. The terms $-\sqrt{N_1}\,\psi_{t,t-v}\,w^{(v)}_j\varepsilon_{j,v}$ therefore form a martingale difference array with respect to this filtration. Their conditional variances sum to $N_1\sum_{v=T_k+1}^{t}\psi_{t,t-v}^2\sum_{j\in\mathcal C_{k,v}}\big(w^{(v)}_j\big)^2\E\left[\varepsilon_{j,v}^2\mid\mathcal F_{v-1}\right]\xrightarrow{p}\rho\sum_{v=T_k+1}^{t}\psi_{t,t-v}^2\kappa_v\bar\sigma_v^2$ by Assumption~\ref{as:sa-reg}(d). For the conditional Lindeberg condition, for any $c>0$ the truncated second moments sum to at most $c^{-\eta}\bar M\sum_{v=T_k+1}^{t}|\psi_{t,t-v}|^{2+\eta}\big(\sqrt{N_1}\max_{j\in\mathcal C_{k,v}} w^{(v)}_j\big)^{\eta}N_1\sum_{j\in\mathcal C_{k,v}}\big(w^{(v)}_j\big)^2$, which converges to zero in probability by Assumption~\ref{as:sa-reg}(c) and (d). The martingale central limit theorem then gives, conditionally on $\mathcal H$, a Gaussian limit for the comparison term whose variance does not depend on $\mathcal H$ \citep[Theorem~3.2 and Corollary~3.1]{hall1980martingale}. The comparison term is therefore asymptotically independent of the treated term, and their variances add.

\emph{(v) Aggregation.} The cohort shares converge to non-zero limits, and each cohort estimate is consistent by (i)--(iii), so the weighted average is consistent.
\end{proof}

The variance differs from that of Theorem~\ref{thm:clt}. Each period's comparison shocks are weighted by that round's weights, so the comparison part of $V^{(k)}_{[t]}$ sums the contributions of all rounds. When no comparison unit adopts before period $t$, the weights never change, $\kappa_s=\kappa_0$ in every round, and $V^{(k)}_{[t]}$ reduces to the $V_{[t]}$ of Theorem~\ref{thm:clt}.

\subsection{Treatment reversal}\label{proof-tr}

The episode construction of Section~\ref{episodes} turns a panel with reversal into one with staggered adoption, and Algorithm~\ref{alg:stag} is then applied to the episodes. This section states when Theorem~\ref{thm:sa} carries over. Beyond the conditions of Section~\ref{proof-sa}, three are needed: one bounds carryover, one concerns how long treated episodes stay treated, and one concerns the periods used to fit the loadings.

\paragraph*{Setting.}
Fix an episode cohort: the episodes whose treatment spell starts in period $T_k+1$. In any calendar period, a unit belongs to at most one episode, so the episodes in a cohort and their comparison episodes belong to different units. A comparison episode enters $\mathcal C_{k,T_k+1}$ if it is untreated in period $T_k+1$ and its outcomes in periods $T_k-q+1,\ldots,T_k$ are not deleted in Step 2 of Section~\ref{episodes}, which makes its confounders $\mathbf C_{j,T_k+1}$ observed; it leaves when it starts a treatment spell. For a treated episode of unit $i$, let $\mathbf h_i:=\mathbf D_i^{1:T_k}$ be the unit's realized history before the onset, and let $\mathcal T_k$ now denote the set of treated episodes that start in period $T_k+1$ and stay treated through period $t$. The estimand at relative period $[t]$ is
\[
\tau^{(k)}_{[t]}:=\E\left[\,Y_{i,t}\big(\mathbf h_i,\mathbf 1^{(T_k+1):t}\big)-Y_{i,t}\big(\mathbf h_i,\mathbf 0^{(T_k+1):t}\big)\;\middle|\;i\in\mathcal T_k\right],
\]
a history-conditional average effect on the treated episodes, with the earlier history held at its realized value. Equation~\eqref{eq:imatt} averages over earlier histories instead. Under the additive model in Equation~\eqref{eq:workhorse}, the effect of a spell does not depend on the earlier history, so the two coincide; with history-dependent effects they need not.

\begin{assum}[Episodes]\label{as:ep}
\leavevmode
\begin{itemize}
\item[(a)] \emph{Finite direct carryover.} In Equation~\eqref{eq:workhorse}, $\tau^{(\kappa)}_{i,v}=0$ whenever $v-\kappa>L$, for a known $L$.
\item[(b)] \emph{Spells do not end in response to later shocks.} For every treated episode in the cohort, whether it stays treated through period $t$ is independent of $(\varepsilon_{i,T_k+1},\ldots,\varepsilon_{i,t})$ given $\mathcal F_{T_k}$.
\item[(c)] \emph{Loadings fitted before any adoption.} The loadings of each original unit are fitted once, on periods $1,\ldots,T_0-q$ before the first adoption anywhere in the panel, and used for all of that unit's episodes.
\end{itemize}
\end{assum}

\begin{cor}[Treatment reversal]\label{cor:ep}
Apply Algorithm~\ref{alg:stag} to the episode panel with two changes: each episode uses the loadings of its unit from Assumption~\ref{as:ep}(c), and at relative period $[t]$ the onset balance in Step 2 targets the mean of $\widehat{\mathbf C}_{i,T_k+1}$ over the episodes in $\mathcal T_k$. Suppose that Assumptions~\ref{as:reduced}, \ref{as:reg}(b), and~\ref{as:rates} hold, with the decisions of comparison episodes to start a spell in the role of adoption decisions; that Assumption~\ref{as:sa-reg}(a), (c), and (d) holds for the episode panel; and that Assumption~\ref{as:ep} holds. Then the conclusions of Theorem~\ref{thm:sa} hold for each episode cohort, with $\tau^{(k)}_{[t]}$ defined above.
\end{cor}

\begin{proof}
The proof checks the three places where Theorem~\ref{thm:sa} uses the absence of reversal.

\emph{Untreated cells follow the untreated recursion.} Take an untreated cell $(j,v)$ that is kept in Step 2 of Section~\ref{episodes}, and let $\bar\kappa$ be the last treated period of unit $j$ before $v$. Step 2 of Section~\ref{episodes} deletes the first $L$ untreated periods after a spell, so $v-\bar\kappa\ge L+1$, and by Assumption~\ref{as:ep}(a) every carryover term in Equation~\eqref{eq:workhorse} is zero in period $v$. The observed outcome then satisfies $Y_{j,v}=\sum_{\kappa=v-q}^{v-1}\gamma_v^{(\kappa)}Y_{j,\kappa}+\mathbf U_j'\beta_v+\varepsilon_{j,v}$, which is Equation~\eqref{eq:genfb} with the lags built from observed outcomes, so Lemma~\ref{lem:sa-state} applies to these cells. The same argument applies to the counterfactual of a treated episode: its onset follows at least $q$ surviving untreated periods, so under the history $(\mathbf h_i,\mathbf 0^{(T_k+1):v})$ no carryover term from $\mathbf h_i$ is active in any $v\ge T_k+1$, and $Y_{i,v}(\mathbf h_i,\mathbf 0^{(T_k+1):v})$ follows Equation~\eqref{eq:genfb} from period $T_k+1$ onward, starting from the observed confounders $\mathbf C_{i,T_k+1}$. Earlier treatments therefore affect later untreated outcomes only through the observed outcomes in the confounder vector, which Algorithm~\ref{alg:stag} balances.

\emph{The comparison side.} A comparison episode leaves $\mathcal C_{k,s}$ when it starts a spell, and that decision uses only $\mathcal F_{s-1}$, because each unit decides on its own past (Assumption~\ref{as:rates}). The unit's treatment history is part of $\mathcal F_{s-1}$, but by the previous step it does not enter the conditional mean of later untreated outcomes beyond the confounders $\mathbf C_{j,s}$. Lemma~\ref{lem:sa-decomp} therefore holds as stated, with episodes in place of units. Because the onset balance targets the episodes still treated at $[t]$, the weights depend on the treated episodes' later statuses and are no longer $\mathcal F_{s-1}$-measurable. They are measurable, however, with respect to $\mathcal F_{s-1}$ together with the treated episodes' primitive data $\mathcal H$, and since units are independent, the comparison shocks remain mean zero given this information. Part (iv) of the proof of Theorem~\ref{thm:sa} uses exactly this information, and part (iii) goes through with $\mathcal F_{v-1}$ replaced by $\mathcal F_{v-1}$ together with $\mathcal H$.

\emph{The treated side.} Under staggered adoption, treated units stay treated, so the cohort is fixed at the onset and $\E\left[\varepsilon_{i,v}\mid i\in\mathcal T_k\right]=0$ for $v\ge T_k+1$. Here $\mathcal T_k$ contains only episodes that stay treated through period $t$. Starting a spell in period $T_k+1$ is $\mathcal F_{T_k}$-measurable, and by Assumption~\ref{as:ep}(b) staying treated is independent of the post-onset shocks given $\mathcal F_{T_k}$, so $\E\left[\varepsilon_{i,v}\mid i\in\mathcal T_k\right]=\E\left[\E\left[\varepsilon_{i,v}\mid\mathcal F_{T_k}\right]\mid i\in\mathcal T_k\right]=0$ for $T_k+1\le v\le t$. Hence $\E\left[u_i\mid i\in\mathcal T_k\right]=0$, as in part (ii) of the proof of Theorem~\ref{thm:sa}.

Finally, no unit is treated in periods $1,\ldots,T_0-q$, so under Assumptions~\ref{as:reg}(b) and~\ref{as:ep}(c), Lemma~\ref{lem:load} gives Assumption~\ref{as:sa-reg}(b). The rest of the proof of Theorem~\ref{thm:sa} applies without change.
\end{proof}

Each condition has a reason. Condition (a) bounds only the direct carryover terms $\tau^{(\kappa)}_{i,v}$. Carryover that travels through outcome persistence may last indefinitely when $\gamma\neq0$, but it is carried by the observed outcomes in the confounder vector, and the balancing step adjusts for it, so the $L$ deleted periods need not outlast it. The carryover test of \citet{LWX2022} estimates the total effect after a spell ends, which includes the part through persistence. A total effect that fades within $L$ periods is consistent with (a), and one that persists may reflect persistence alone, which (a) allows. Condition (b) has no counterpart under staggered adoption. If spells end in response to outcomes after the onset, the episodes still treated at long horizons are selected on post-onset shocks, and reweighting the comparison episodes cannot correct this; the treated episodes would need a sequential reweighting of their own, which Algorithm~\ref{alg:stag} does not perform. Spells whose length is fixed at the onset, such as elected terms, satisfy (b). Condition (c) is needed because a cell that follows a deleted stretch still carries, through persistence, part of the effect of the earlier spell in its level. Such cells follow Equation~\eqref{eq:genfb} in observed outcomes, but not the static factor form of Lemma~\ref{lem:genred}, which describes untreated paths, so including them in the first stage would bias the loadings. Fitting the loadings on the periods before the first adoption in the panel avoids them. Finally, the bootstrap should resample original units with all their episodes, since episodes of the same unit share its loadings; as under staggered adoption, its validity for the aggregate is not proved here.

\subsection{Bias with a finite pre-treatment window}\label{proof-finite}
Theorem~\ref{thm:design} lets $T_0$ grow, and Lemma~\ref{lem:transmit} only bounds the leftover imbalance in the confounders by $a_{T_0}$. In the simulation of Section~\ref{sim}, the two-window IFE estimator is visibly biased at $T_0=60$ when selection runs through the factor. Table~\ref{tab:bias-grid} shows that this bias disappears with the true loadings and roughly halves each time $T_0$ doubles. This section gives the size of the bias for a fixed $T_0$. It is the bias of balancing on a noisy measure of a confounder. The loadings are estimated with error, so balancing their estimates leaves part of the difference in the true loadings between treated and control units. The result says how large that part is, and that it is zero when the probability of treatment is logistic in the recent outcomes alone.

\paragraph*{Setting.}
We keep the setting of Section~\ref{proof-est1} and add notation for the two windows. Let $T_1:=T_0-q$. Stack the factors of Lemma~\ref{lem:genred} over the fitting window as $\check{\mathbf B}:=(\check\beta_1,\ldots,\check\beta_{T_1})'\in\mathbb R^{T_1\times r}$ and over the balancing window as $\check{\mathbf B}_{\mathrm{rec}}:=(\check\beta_{T_1+1},\ldots,\check\beta_{T_0})'\in\mathbb R^{q\times r}$, and stack the errors $\check\varepsilon_{i,t}$ in the same way as $\check{\boldsymbol\varepsilon}_i^{\mathrm{fit}}\in\mathbb R^{T_1}$ and $\check{\boldsymbol\varepsilon}_i^{\mathrm{rec}}\in\mathbb R^{q}$. Write $\mathbf Z_i:=\mathbf Y_i^{(T_0-q+1):T_0}$ for the recent outcomes, so that $\mathbf C_i=(\mathbf U_i',\mathbf Z_i')'$ and, by Lemma~\ref{lem:genred}, $\mathbf Z_i=\check{\mathbf B}_{\mathrm{rec}}\mathbf U_i+\check{\boldsymbol\varepsilon}_i^{\mathrm{rec}}$. We study versions of Step~1 whose loadings are, for large $N$, a fixed linear function of each unit's outcomes in the fitting window: $\widehat{\mathbf U}_i=\mathbf P\mathbf Y_i^{1:T_1}+\mathbf c$, where $\mathbf P\in\mathbb R^{r\times T_1}$, $\mathbf P\check{\mathbf B}$ is nonsingular and $\mathbf c$ is the same for all units. Two choices of $\mathbf P$ matter. With known factors, the loadings are estimated by least squares on the fitting window, $\mathbf P_{\mathrm{LS}}:=(\check{\mathbf B}'\check{\mathbf B})^{-1}\check{\mathbf B}'$. With factors estimated by PCA, as in the IFE fit of Algorithm~\ref{alg:balance} with period effects and no covariates, $\widehat{\mathbf U}_i$ projects $\mathbf Y_i^{1:T_1}$, minus each period's mean over all units, on the leading $r$ eigenvectors $\widehat{\mathbf V}$ of the sample covariance matrix of $\mathbf Y_i^{1:T_1}$ over all units. Let $\mathbf V$ hold the leading $r$ eigenvectors of $\Sigma_Y:=\Var{\mathbf Y_i^{1:T_1}}$, which is finite when $\E\|\mathbf U_i\|^2<\infty$. When the $r$-th and $(r+1)$-th eigenvalues of $\Sigma_Y$ differ, $\widehat{\mathbf V}\widehat{\mathbf V}'\to\mathbf V\mathbf V'$ as $N$ grows with $T_1$ fixed, so $\widehat{\mathbf V}$ converges to $\mathbf V$ up to a rotation, which does not change the weights (see below). The population version of this step is $\mathbf P_{\mathrm{PC}}:=\mathbf V'$. In either case, since $\mathbf Y_i^{1:T_1}=\check{\mathbf B}\mathbf U_i+\check{\boldsymbol\varepsilon}_i^{\mathrm{fit}}$,
\[
\widehat{\mathbf U}_i=\mathbf P\check{\mathbf B}\,\widetilde{\mathbf U}_i+\mathbf c,\qquad \widetilde{\mathbf U}_i:=\mathbf U_i+\mathbf e_i,\qquad \mathbf e_i:=(\mathbf P\check{\mathbf B})^{-1}\mathbf P\check{\boldsymbol\varepsilon}_i^{\mathrm{fit}} .
\]
Because the weights sum to one and the constraints in Equation~\eqref{eq:ebal} are on means, an invertible linear map and a common shift of the loadings do not change the weights. Balancing $\widehat{\mathbf U}_i$ is therefore the same as balancing $\widetilde{\mathbf U}_i$, and estimating the factors matters only through $\mathbf P$. We write $\mathbf e_i^{\mathrm{LS}}$ and $\mathbf e_i^{\mathrm{PC}}$ for the loading error under the two choices; $\mathbf e_i^{\mathrm{LS}}=(\check{\mathbf B}'\check{\mathbf B})^{-1}\check{\mathbf B}'\check{\boldsymbol\varepsilon}_i^{\mathrm{fit}}$ is the least squares error, and $\mathbf e_i^{\mathrm{PC}}$ is defined with the population $\mathbf V$. With PCA, the sample loadings depend on all units through $\widehat{\mathbf V}$, so their errors are not independent across units. The results below concern the population target with $\mathbf P_{\mathrm{PC}}$, and Assumption~\ref{as:finite}(e) links it to the weights computed with $\widehat{\mathbf V}$.

Let $\mathbf K:=\Covar{\mathbf e_i,\check{\boldsymbol\varepsilon}_i^{\mathrm{rec}}}\,\Var{\check{\boldsymbol\varepsilon}_i^{\mathrm{rec}}}^{-1}\in\mathbb R^{r\times q}$ be the coefficient of a regression of the loading error on the errors of the recent outcomes, $\mathbf e_i^{\perp}:=\mathbf e_i-\mathbf K\check{\boldsymbol\varepsilon}_i^{\mathrm{rec}}$ the part of the loading error that the recent outcomes do not predict, and $\mathbf R:=\mathbf I_r-\mathbf K\check{\mathbf B}_{\mathrm{rec}}$. Write $\mu_d(\cdot)$ for a mean among units with $D_{i,T_0+1}=d$ and $\E_0$ for an expectation among controls.

\begin{assum}[Finite pre-treatment window]\label{as:finite}
\leavevmode
\begin{itemize}
\item[(a)] \emph{Linear first step.} Step~1 of Algorithm~\ref{alg:balance} returns $\widehat{\mathbf U}_i=\mathbf P\mathbf Y_i^{1:T_1}+\mathbf c$ with $\mathbf P\check{\mathbf B}$ nonsingular, or, with PCA, the same with $\mathbf P_{\mathrm{PC}}$ replaced by its sample counterpart; in that case $\E\|\mathbf U_i\|^2<\infty$ and the $r$-th and $(r+1)$-th eigenvalues of $\Sigma_Y$ differ.
\item[(b)] \emph{Gaussian pre-treatment errors.} $(\check{\boldsymbol\varepsilon}_i^{\mathrm{fit}},\check{\boldsymbol\varepsilon}_i^{\mathrm{rec}})$ is normal with mean zero, independent of $\mathbf U_i$, and has the same distribution for every unit. The matrix $\Var{\check{\boldsymbol\varepsilon}_i^{\mathrm{rec}}}$ is nonsingular.
\item[(c)] \emph{Assignment.} $D_{i,T_0+1}$ is independent of $\check{\boldsymbol\varepsilon}_i^{\mathrm{fit}}$ given $\mathbf C_i$. This holds under the assignment condition of Theorem~\ref{thm:design}(b), which covers sequential ignorability, sequential exogeneity and mixtures of the two.
\item[(d)] \emph{Sampling with a fixed window.} Assumption~\ref{as:rates} holds with $T_0$ fixed instead of growing, and Assumption~\ref{as:reg}(c) holds. The conditional variances $\E\left[\nu_{i,t}^2\mid\mathcal F_{T_0}\right]$ of Lemma~\ref{lem:linmean} are bounded uniformly in $i$.
\item[(e)] \emph{Population weights.} There is a unique $\boldsymbol\omega$ such that the weights $w(\widetilde{\mathbf C}):=\exp(\boldsymbol\omega'\widetilde{\mathbf C})/\E_0[\exp(\boldsymbol\omega'\widetilde{\mathbf C})]$, with $\widetilde{\mathbf C}_i:=(\widetilde{\mathbf U}_i',\mathbf Z_i')'$, satisfy $\E_0[w(\widetilde{\mathbf C})\widetilde{\mathbf C}]=\mu_1(\widetilde{\mathbf C})$, with $\E_0[w(\widetilde{\mathbf C})(1+\|\mathbf C\|)]<\infty$. The imbalance $\Delta_N$ of Equation~\eqref{eq:decomp}, computed with the weights of Step~2 (with PCA, those based on $\widehat{\mathbf V}$), converges in probability to its population counterpart $\Delta:=\mu_1(\mathbf C)-\E_0[w(\widetilde{\mathbf C})\mathbf C]$.
\end{itemize}
\end{assum}

\noindent Part (e) describes entropy balancing in a large sample. Its weights are an exponential tilt of the control distribution, and $\boldsymbol\omega$ is the tilt that matches the treated means of $\widetilde{\mathbf C}$. We write $\boldsymbol\omega_U$ and $\boldsymbol\omega_Z$ for its first $r$ and last $q$ entries.

\begin{prop}[Bias with a finite pre-treatment window]\label{prop:finite}
Suppose Assumptions~\ref{as:reduced} and~\ref{as:finite} hold and $\mathbf R$ is nonsingular. Let $\widetilde\Sigma_e:=\mathbf R^{-1}\Var{\mathbf e_i^{\perp}}(\mathbf R^{-1})'$ and $\boldsymbol\omega_U^{*}:=\mathbf R'\boldsymbol\omega_U$. Then the recent outcomes are balanced exactly and the leftover imbalance in the loadings is
\[
\Delta=\begin{pmatrix}\widetilde\Sigma_e\,\boldsymbol\omega_U^{*}\\ \mathbf 0\end{pmatrix},
\qquad\text{so that}\qquad
\widehat\tau_{[t]}-\tau_{[t]}\ \xrightarrow{p}\ \beta_t^{*\prime}\,\widetilde\Sigma_e\,\boldsymbol\omega_U^{*}\quad\text{for every } t>T_0,
\]
where $\beta_t^{*}$ is the coefficient on $\mathbf U_i$ in $\theta_t$ (Lemma~\ref{lem:linmean}).
\end{prop}

\begin{proof}
\emph{Recent outcomes.} The weights balance $\mathbf Z_i$ exactly, so the last $q$ entries of $\Delta$ are zero.

\emph{A measurement-error form.} Since $\check{\boldsymbol\varepsilon}_i^{\mathrm{rec}}=\mathbf Z_i-\check{\mathbf B}_{\mathrm{rec}}\mathbf U_i$,
\[
\widetilde{\mathbf U}_i=\mathbf U_i+\mathbf K\check{\boldsymbol\varepsilon}_i^{\mathrm{rec}}+\mathbf e_i^{\perp}=\mathbf R\,\mathbf U_i+\mathbf K\mathbf Z_i+\mathbf e_i^{\perp}.
\]
Define $\mathbf U_i^{*}:=\mathbf R^{-1}(\widetilde{\mathbf U}_i-\mathbf K\mathbf Z_i)=\mathbf U_i+\boldsymbol\upsilon_i$, with $\boldsymbol\upsilon_i:=\mathbf R^{-1}\mathbf e_i^{\perp}$. By Assumption~\ref{as:finite}(b), $(\mathbf e_i,\check{\boldsymbol\varepsilon}_i^{\mathrm{rec}})$ is normal, so the regression residual $\mathbf e_i^{\perp}$ is normal and independent of $\check{\boldsymbol\varepsilon}_i^{\mathrm{rec}}$. It is also independent of $\mathbf U_i$, hence of $\mathbf C_i$, which is a function of $(\mathbf U_i,\check{\boldsymbol\varepsilon}_i^{\mathrm{rec}})$. Given $\mathbf C_i$, $\mathbf e_i^{\perp}$ is a function of $\check{\boldsymbol\varepsilon}_i^{\mathrm{fit}}$, so by Assumption~\ref{as:finite}(c) it is independent of $D_{i,T_0+1}$ given $\mathbf C_i$. Together, $\boldsymbol\upsilon_i\sim\mathcal N(\mathbf 0,\widetilde\Sigma_e)$ is independent of $(\mathbf C_i,D_{i,T_0+1})$. The map from $(\widetilde{\mathbf U}_i,\mathbf Z_i)$ to $(\mathbf U_i^{*},\mathbf Z_i)$ is affine and invertible, and
\[
\boldsymbol\omega'\widetilde{\mathbf C}_i=\boldsymbol\omega_U^{*\prime}\mathbf U_i^{*}+(\boldsymbol\omega_Z+\mathbf K'\boldsymbol\omega_U)'\mathbf Z_i ,
\]
so balancing the means of $\widetilde{\mathbf U}$ and $\mathbf Z$ balances the mean of $\mathbf U^{*}$, so $\E_0[w\,\mathbf U^{*}]=\mu_1(\mathbf U^{*})=\mu_1(\mathbf U)$, where the last step uses that $\boldsymbol\upsilon_i$ has mean zero among treated units.

\emph{The weighted mean of the noise.} Write $w=c\,\exp\{\boldsymbol\omega_U^{*\prime}\mathbf U+(\boldsymbol\omega_Z+\mathbf K'\boldsymbol\omega_U)'\mathbf Z\}\exp(\boldsymbol\omega_U^{*\prime}\boldsymbol\upsilon)$ for a constant $c$. Among controls, $\boldsymbol\upsilon$ is independent of $(\mathbf U,\mathbf Z)$, so the first factor drops out of the ratio
\[
\E_0[w\,\boldsymbol\upsilon]=\frac{\E\left[\boldsymbol\upsilon\,\exp(\boldsymbol\omega_U^{*\prime}\boldsymbol\upsilon)\right]}{\E\left[\exp(\boldsymbol\omega_U^{*\prime}\boldsymbol\upsilon)\right]}=\widetilde\Sigma_e\,\boldsymbol\omega_U^{*},
\]
where the last step is the derivative of the log moment-generating function of $\mathcal N(\mathbf 0,\widetilde\Sigma_e)$ at $\boldsymbol\omega_U^{*}$. Hence
\[
\mu_1(\mathbf U)-\E_0[w\,\mathbf U]=\mu_1(\mathbf U)-\E_0[w\,\mathbf U^{*}]+\E_0[w\,\boldsymbol\upsilon]=\widetilde\Sigma_e\,\boldsymbol\omega_U^{*}.
\]

\emph{The bias.} In Equation~\eqref{eq:decomp}, $E_{\mathrm{het}}$ and $E_{\mathrm{trt}}$ are averages of $N_1$ independent mean-zero terms with bounded variance, and $E_{\mathrm{ctrl}}$ has conditional mean zero and conditional variance at most $\sup_j\E\left[\nu_{j,t}^2\mid\mathcal F_{T_0}\right]\sum_j\widehat w_j^2=O_p(N_0^{-1})$ by Assumption~\ref{as:finite}(d). None of these bounds uses $T_0\to\infty$, so all three terms are $o_p(1)$. By Assumption~\ref{as:finite}(e), $E_{\mathrm{bias}}=\Delta_N'\theta_t\xrightarrow{p}\Delta'\theta_t=\beta_t^{*\prime}\widetilde\Sigma_e\boldsymbol\omega_U^{*}$.
\end{proof}

The formula has three parts: how much the counterfactual outcome depends on the loadings ($\beta_t^{*}$), how noisy the estimated loadings are ($\widetilde\Sigma_e$), and how hard the weights must tilt on the loadings to match the treated units ($\boldsymbol\omega_U^{*}$). Two consequences follow.

\begin{cor}[Size and source of the bias]\label{cor:finite}
Under the conditions of Proposition~\ref{prop:finite}:
\begin{itemize}
\item[(i)] If the probability of treatment given $\mathbf C_i$ is logistic and linear in $\mathbf Z_i$ alone, then $\boldsymbol\omega_U=\mathbf 0$ and the estimator has no bias from the estimated loadings, at any $T_0$.
\item[(ii)] Consider a sequence of designs with $T_1\to\infty$ and $q$, $r$ and the horizon $t-T_0$ fixed. Suppose the factors $\check\beta_t$ and the coefficients $\beta_t^{*}$ are bounded, $T_1^{-1}\check{\mathbf B}'\check{\mathbf B}\to\mathbf Q\succ0$, the covariances of the pre-treatment errors decay geometrically, $|\Covar{\check\varepsilon_{i,s},\check\varepsilon_{i,t}}|\le M_0\,\rho_0^{|s-t|}$ with $\rho_0<1$, $\Var{\check{\boldsymbol\varepsilon}_i^{\mathrm{rec}}}^{-1}$ is bounded, and $\boldsymbol\omega\to\bar{\boldsymbol\omega}$, the tilt that entropy balancing would use with the true $\mathbf C_i$. Then, with known factors,
\[
\beta_t^{*\prime}\,\widetilde\Sigma_e\,\boldsymbol\omega_U^{*}=\beta_t^{*\prime}\,\Var{\mathbf e_i^{\mathrm{LS}}}\,\bar{\boldsymbol\omega}_U+o(T_1^{-1}),\qquad \Var{\mathbf e_i^{\mathrm{LS}}}=(\check{\mathbf B}'\check{\mathbf B})^{-1}\check{\mathbf B}'\,\Var{\check{\boldsymbol\varepsilon}_i^{\mathrm{fit}}}\,\check{\mathbf B}(\check{\mathbf B}'\check{\mathbf B})^{-1}=O(T_1^{-1}).
\]
If the probability of treatment is logistic and linear in $\mathbf C_i$ with coefficient $\alpha=(\alpha_U',\alpha_Z')'$, then $\bar{\boldsymbol\omega}=\alpha$.
\item[(iii)] Under the conditions of (ii), suppose the factors are estimated by PCA, the loadings have the same nonsingular covariance matrix $\Var{\mathbf U_i}$ in every design of the sequence, and the tilt again converges to $\bar{\boldsymbol\omega}$. Then $\Var{\mathbf e_i^{\mathrm{PC}}}=\Var{\mathbf e_i^{\mathrm{LS}}}+O(T_1^{-2})$, and the expansion in (ii) holds with the same leading term $\beta_t^{*\prime}\Var{\mathbf e_i^{\mathrm{LS}}}\bar{\boldsymbol\omega}_U$. Taking $N\to\infty$ for each $T_1$ and then $T_1\to\infty$, estimating the factors therefore changes the bias only by $o(T_1^{-1})$. This part gives no rate in $N$.
\end{itemize}
\end{cor}

\begin{proof}
(i) If $P(D_{i,T_0+1}=1\mid\mathbf C_i)$ is logistic with index $c+\alpha_Z'\mathbf Z_i$, then, by Assumption~\ref{as:finite}(c), the distribution of $(\mathbf U_i,\check{\boldsymbol\varepsilon}_i^{\mathrm{fit}},\mathbf Z_i)$ among treated units equals that among controls reweighted by a constant times $\exp(\alpha_Z'\mathbf Z_i)$. The tilt $(\mathbf 0',\alpha_Z')'$ therefore reproduces the treated distribution of $\widetilde{\mathbf C}_i$ and in particular its means, so by the uniqueness in Assumption~\ref{as:finite}(e) it is $\boldsymbol\omega$. Then $\boldsymbol\omega_U^{*}=\mathbf 0$, and Proposition~\ref{prop:finite} gives zero.

(ii) With known factors, $\mathbf e_i=\mathbf e_i^{\mathrm{LS}}$. With bounded factors and geometrically decaying covariances, $\check{\mathbf B}'\Var{\check{\boldsymbol\varepsilon}_i^{\mathrm{fit}}}\check{\mathbf B}=O(T_1)$, so $\Var{\mathbf e_i}=O(T_1^{-1})$. Each entry of $\check{\mathbf B}'\Covar{\check{\boldsymbol\varepsilon}_i^{\mathrm{fit}},\check{\boldsymbol\varepsilon}_i^{\mathrm{rec}}}$ is a sum of terms bounded by a constant times $\rho_0$ raised to the distance from the end of the fitting window, so it is $O(1)$, and $\mathbf K=O(T_1^{-1})$. Hence $\mathbf R=\mathbf I_r+O(T_1^{-1})$, $\Var{\mathbf e_i^{\perp}}=\Var{\mathbf e_i}+O(T_1^{-2})$, $\widetilde\Sigma_e=\Var{\mathbf e_i}+O(T_1^{-2})$, and $\boldsymbol\omega_U^{*}=\bar{\boldsymbol\omega}_U+o(1)$, which gives the expansion. With a logistic propensity linear in $\mathbf C_i$, the treated distribution of $\mathbf C_i$ is the control distribution reweighted by a constant times $\exp(\alpha'\mathbf C_i)$, so the tilt $\alpha$ matches the treated means and, by uniqueness, $\bar{\boldsymbol\omega}=\alpha$.

(iii) Let $\Omega:=\Var{\check{\boldsymbol\varepsilon}_i^{\mathrm{fit}}}$. Geometric decay bounds its row sums, and hence its spectral norm $\|\Omega\|$, uniformly in $T_1$. Let the columns of $\mathbf V_0$ be an orthonormal basis of the column space of $\check{\mathbf B}$, and those of $\mathbf V_\perp$ an orthonormal basis of its orthogonal complement. By Assumption~\ref{as:finite}(b), $\Sigma_Y=\check{\mathbf B}\Var{\mathbf U_i}\check{\mathbf B}'+\Omega$. Multiplying the eigenvalue equation $\Sigma_Y\mathbf V=\mathbf V\boldsymbol\Lambda$ by $\mathbf V_\perp'$ and using $\mathbf V_\perp'\check{\mathbf B}=\mathbf 0$ gives $\mathbf V_\perp'\Omega\mathbf V=\mathbf S\boldsymbol\Lambda$ with $\mathbf S:=\mathbf V_\perp'\mathbf V$. Since $\Omega$ is positive semidefinite, the smallest entry of $\boldsymbol\Lambda$ is at least the $r$-th eigenvalue of $\check{\mathbf B}\Var{\mathbf U_i}\check{\mathbf B}'$, which is at least $cT_1$ for some $c>0$ because $T_1^{-1}\check{\mathbf B}'\check{\mathbf B}\to\mathbf Q\succ0$. Hence $\|\mathbf S\|\le\|\Omega\|/(cT_1)=O(T_1^{-1})$, and the leading eigenvectors lie within an angle of order $T_1^{-1}$ of the factors. Write $\mathbf V=\mathbf V_0\mathbf A+\mathbf V_\perp\mathbf S$ with $\mathbf A:=\mathbf V_0'\mathbf V$. Since $\mathbf A'\mathbf A=\mathbf I_r-\mathbf S'\mathbf S$, $\mathbf A$ is invertible with a bounded inverse for large $T_1$. Using $\mathbf V'\check{\mathbf B}=\mathbf A'\mathbf V_0'\check{\mathbf B}$ and $(\mathbf V_0'\check{\mathbf B})^{-1}\mathbf V_0'=(\check{\mathbf B}'\check{\mathbf B})^{-1}\check{\mathbf B}'$,
\[
\mathbf e_i^{\mathrm{PC}}=(\mathbf V'\check{\mathbf B})^{-1}\mathbf V'\check{\boldsymbol\varepsilon}_i^{\mathrm{fit}}=\mathbf e_i^{\mathrm{LS}}+\mathbf d_i,\qquad \mathbf d_i:=(\mathbf V_0'\check{\mathbf B})^{-1}(\mathbf A')^{-1}\mathbf S'\mathbf V_\perp'\check{\boldsymbol\varepsilon}_i^{\mathrm{fit}}.
\]
Because $\|(\mathbf V_0'\check{\mathbf B})^{-1}\|^2=O(T_1^{-1})$, we have $\Var{\mathbf d_i}=O(T_1^{-3})$ and $\Covar{\mathbf e_i^{\mathrm{LS}},\mathbf d_i}=O(T_1^{-2})$, so $\Var{\mathbf e_i^{\mathrm{PC}}}=\Var{\mathbf e_i^{\mathrm{LS}}}+O(T_1^{-2})$. The columns of $\Covar{\check{\boldsymbol\varepsilon}_i^{\mathrm{fit}},\check{\boldsymbol\varepsilon}_i^{\mathrm{rec}}}$ have bounded norm, so $\Covar{\mathbf d_i,\check{\boldsymbol\varepsilon}_i^{\mathrm{rec}}}=O(T_1^{-3/2})$ and $\mathbf K=O(T_1^{-1})$ as with known factors. The argument of (ii) then applies with $\mathbf e_i=\mathbf e_i^{\mathrm{PC}}$ and gives $\beta_t^{*\prime}\widetilde\Sigma_e\boldsymbol\omega_U^{*}=\beta_t^{*\prime}\Var{\mathbf e_i^{\mathrm{PC}}}\bar{\boldsymbol\omega}_U+o(T_1^{-1})$. Replacing $\Var{\mathbf e_i^{\mathrm{PC}}}$ by $\Var{\mathbf e_i^{\mathrm{LS}}}$ in the leading term costs $O(T_1^{-2})$, so the remainder stays $o(T_1^{-1})$.
\end{proof}

\paragraph*{What the result explains, and a check.}
The proposition accounts for the pattern in Table~\ref{tab:bias-grid}. With the true loadings $\widetilde\Sigma_e=\mathbf 0$, and the bias vanishes. With estimated loadings the bias is driven by $\widetilde\Sigma_e$, which is of order $T_1^{-1}$ when the factors' average square settles down. In the simulation, the cyclical factor is of this kind and its loading error roughly halves when $T_0$ doubles. The trending factor's square grows with $t$, so its loading error, and its share of the bias, shrink faster. In the limit the bias does not depend on $N$, because it is a property of the population weights. The proposition also predicts something Table~\ref{tab:bias-grid} does not show. When the probability of treatment is logistic in the recent outcome alone, the estimated loadings cause no bias, however short the fitting window.

Table~\ref{tab:bias-formula} checks these predictions in the design of Section~\ref{sim}, in all three selection regimes, with \bfReps{} replications per setting. The predictions use only the parameters of the data-generating process (DGP), with nothing fitted to the simulation results. The loading-error variance $\widetilde\Sigma_e$ comes from the factors and the AR(1) error, and the tilt $\boldsymbol\omega$ from entropy balancing on sixteen simulated populations of one million units each, whose results are averaged; the Monte Carlo standard error of each predicted imbalance is at most \bfPredSe{}. With known factors, every simulated imbalance in the loadings is within \bfMaxZ{} Monte Carlo standard errors of its prediction. Under selection on the recent outcome only, the imbalance and the bias are zero within Monte Carlo error at every $T_0$, including $T_0=10$, where the loadings are estimated from seven periods.

With the factors estimated by PCA, as in Algorithm~\ref{alg:balance}, the prediction uses $\mathbf P_{\mathrm{PC}}$. Its imbalance in $U_{i2}$ is within \bfLsPcMax\% of the known-factor prediction at every $T_0$, as Corollary~\ref{cor:finite}(iii) leads one to expect. The simulated imbalance with $N=500$ differs from this prediction by \bfGapMin\%--\bfGapMax\% at $T_0=60$ and $120$, where it lies above the prediction in \bfGapAbove{} of the four settings, and exceeds it by up to \bfGapThirty\% at $T_0=30$. The proposition is a limit in $N$, so we ran the two regimes with selection on the factor again, with \peReps{} replications per setting and $N$ from 500 to \peNmax. The gap shrinks as $N$ grows, though not in every step. Under selection on the factor it falls from \peUthirtyFive{} at $N=500$ to \peUthirtyTwoK{} at $N=2{,}000$ and \peUthirtyEightK{} at $N=\peNmax$ when $T_0=30$, and from \peUsixtyFive{} to \peUsixtyEightK{} when $T_0=60$. The imbalance with known factors stays within \peKfZmax{} standard errors of its prediction at every $N$. This pattern is consistent with sampling error in the estimated eigenvectors as the source of the excess, but the run does not isolate it from other finite-sample effects. We wrote down the checks for this run before running it, and two did not hold as stated. With $N=500$ the large-$N$ prediction accounts for little of the excess. At $N=\peNmax$, the largest gap between the simulated imbalance and the large-$N$ prediction is \peZmax{} combined Monte Carlo standard errors, slightly above the bound of three we had set. That comparison also needed a second step. The first predictions, from four populations, carried Monte Carlo error that we had not measured, so we reran them with sixteen. The proposition also assumes normal pre-treatment errors, and we do not study the case without them.

\subsection{DID and LDV adjustment as a bracket}\label{proof-bracket}
\citet[Section 5.3]{AngristPischke2009} recommend reporting difference-in-differences (DID) and adjustment for the lagged dependent variable (LDV) together. When one of the two models holds, the estimate from the other errs in a known direction, so the two estimates bound the effect. \citet{Ding2019-ej} prove this bracketing relationship without functional form in two periods under stationarity. This section derives the bias of both estimators in the reduced form of Lemma~\ref{lem:genred}, proves the bracket when there is one factor whose loading stays within a band, and shows that, under selection on the factor alone, the bracket fails when the loading leaves that band. Section~\ref{si-sim-bracket} checks these results by simulation.

We consider block adoption and a fixed horizon $h\ge1$. Write $D_i:=D_{i,T_0+1}$, $X_i:=Y_{i,T_0}$ and $\tau_h:=\E\left[Y_{i,T_0+h}(1)-Y_{i,T_0+h}(0)\mid D_i=1\right]$, the average treatment effect on the treated (ATT) in period $T_0+h$ (the estimand of Proposition~\ref{prop:finite} at $t=T_0+h$), and let $\mu_d(\cdot)$ be a mean among units with $D_i=d$, as in Section~\ref{proof-finite}. In the population, the two estimators are
\[
\tau_h^{\mathrm{DID}}:=\mu_1(Y_{T_0+h})-\mu_0(Y_{T_0+h})-\{\mu_1(X)-\mu_0(X)\},
\qquad
\tau_h^{\mathrm{LDV}}:=\mu_1(Y_{T_0+h})-\E\left[m_0(X_i)\mid D_i=1\right],
\]
where $m_0(x):=\E\left[Y_{i,T_0+h}\mid X_i=x,D_i=0\right]$. The LDV estimator imputes each treated unit's untreated outcome from the controls with the same $Y_{i,T_0}$, as in \citet{Ding2019-ej}.

\begin{assum}[DID and LDV setting]\label{as:bracket}
\leavevmode
\begin{itemize}
\item[(a)] \emph{Outcome.} For $t\le T_0+h$, $Y_{i,t}(0)=\xi_t+\mathbf U_i'\check\beta_t+\check\varepsilon_{i,t}$, where $\mathbf U_i$ is independent of $(\check\varepsilon_{i1},\ldots,\check\varepsilon_{iT_0})$ and $\E\left[\check\varepsilon_{i,T_0+h}\mid\mathbf U_i,\check\varepsilon_{i1},\ldots,\check\varepsilon_{iT_0}\right]=\phi_h\,\check\varepsilon_{iT_0}$ for a constant $\phi_h\in[0,1)$.
\item[(b)] \emph{Assignment.} $\Pr(D_i=1\mid\mathbf U_i,\check\varepsilon_{i1},\ldots,\check\varepsilon_{i,T_0+h})=p(\mathbf U_i,X_i)$ for a function $p$, and $0<\Pr(D_i=1\mid X_i)<1$.
\item[(c)] \emph{Moments.} $\mathbf U_i$ and $\check\varepsilon_{i,t}$ have finite second moments, $\E\left[|Y_{i,T_0+h}(1)|\mid D_i=1\right]<\infty$, and $\E\left[\E(\|\mathbf U_i\|\mid X_i,D_i=0)\mid D_i=1\right]<\infty$.
\end{itemize}
\end{assum}

\noindent Part (a) is the reduced form of Lemma~\ref{lem:genred} with a period effect $\xi_t$ shared by all units, so here $\check\varepsilon_{i,t}:=Y_{i,t}(0)-\xi_t-\mathbf U_i'\check\beta_t$. Part (c) makes the means below finite; its last condition is needed because the LDV estimator carries the control units' conditional mean over to the treated units. Part (a) holds in the design of Section~\ref{sim} with $\xi_t=0$ and $\phi_h=0.8^h$, because there $\check\varepsilon_{i,t}=0.8\,\check\varepsilon_{i,t-1}+\varepsilon_{i,t}$ by Lemma~\ref{lem:genred}. An additive unit effect is the case $r=1$ with $\check\beta_t$ constant. Part (b) allows selection on the confounders, on the recent outcome or on both, but not on shocks after $T_0$. Write $\Delta_U:=\mu_1(\mathbf U)-\mu_0(\mathbf U)$ and $\Delta_\varepsilon:=\mu_1(\check\varepsilon_{T_0})-\mu_0(\check\varepsilon_{T_0})$ for the differences between treated and control means, and $\delta_U(x):=\E\left[\mathbf U_i\mid X_i=x,D_i=1\right]-\E\left[\mathbf U_i\mid X_i=x,D_i=0\right]$ for the difference among units with the same $Y_{i,T_0}$.

\begin{lem}[Bias of DID and LDV adjustment]\label{lem:bracket}
Under Assumption~\ref{as:bracket},
\[
\tau_h^{\mathrm{DID}}-\tau_h=(\check\beta_{T_0+h}-\check\beta_{T_0})'\Delta_U-(1-\phi_h)\,\Delta_\varepsilon,
\qquad
\tau_h^{\mathrm{LDV}}-\tau_h=(\check\beta_{T_0+h}-\phi_h\check\beta_{T_0})'\,\E\left[\delta_U(X_i)\mid D_i=1\right].
\]
\end{lem}

\begin{proof}
\emph{The conditional mean.} By Assumption~\ref{as:bracket}(b), $D_i$ is independent of $\check\varepsilon_{i,T_0+h}$ given $(\mathbf U_i,\check\varepsilon_{i1},\ldots,\check\varepsilon_{iT_0})$. With part (a) and iterated expectations, $\E\left[\check\varepsilon_{i,T_0+h}\mid\mathbf U_i,X_i,D_i\right]=\phi_h\check\varepsilon_{iT_0}$, and $\check\varepsilon_{iT_0}=X_i-\xi_{T_0}-\mathbf U_i'\check\beta_{T_0}$. Hence
\[
\E\left[Y_{i,T_0+h}(0)\mid\mathbf U_i,X_i,D_i\right]=\xi_{T_0+h}-\phi_h\xi_{T_0}+\phi_hX_i+(\check\beta_{T_0+h}-\phi_h\check\beta_{T_0})'\mathbf U_i .
\]
\emph{DID.} Treated units are untreated at $T_0$, so $\tau_h^{\mathrm{DID}}-\tau_h=\mu_1(Y_{T_0+h}(0)-X)-\mu_0(Y_{T_0+h}(0)-X)$. By the display, this equals $(\check\beta_{T_0+h}-\phi_h\check\beta_{T_0})'\Delta_U-(1-\phi_h)\{\mu_1(X)-\mu_0(X)\}$. Substituting $\mu_1(X)-\mu_0(X)=\check\beta_{T_0}'\Delta_U+\Delta_\varepsilon$ gives the first formula.

\emph{LDV.} Since $m_0(x)=\E\left[Y_{i,T_0+h}(0)\mid X_i=x,D_i=0\right]$, we have
\[
\tau_h^{\mathrm{LDV}}-\tau_h=\E\left[\E\left[Y_{i,T_0+h}(0)\mid X_i,D_i=1\right]-m_0(X_i)\,\middle|\,D_i=1\right].
\]
By the conditional-mean display, the inner difference is $(\check\beta_{T_0+h}-\phi_h\check\beta_{T_0})'\delta_U(X_i)$, which gives the second formula.
\end{proof}

DID assumes that the gap between treated and controls at $T_0$ persists. It errs when the loadings change after $T_0$ (the first term) and when the treated units' shock at $T_0$ fades (the second term). LDV adjustment compares units with the same $Y_{i,T_0}$. It errs only through the part of $\mathbf U_i$ that $Y_{i,T_0}$ does not pin down, weighted by how far the loading at $T_0+h$ departs from the share $\phi_h$ of the loading at $T_0$ that $Y_{i,T_0}$ carries forward. With one factor the signs of the two biases follow.

\begin{prop}[The bracket with one factor]\label{prop:bracket}
Suppose Assumption~\ref{as:bracket} holds with $r=1$ and $\check\beta_{T_0}>0$, and that $p(u,x)$ is nondecreasing in $u$ for each $x$ and in $x$ for each $u$. If $\phi_h\check\beta_{T_0}\le\check\beta_{T_0+h}\le\check\beta_{T_0}$, then $\tau_h^{\mathrm{DID}}\le\tau_h\le\tau_h^{\mathrm{LDV}}$. With an additive unit effect the condition holds at every $h$, and then $\tau_h^{\mathrm{DID}}=\tau_h$ when $p$ does not depend on $x$. With or without an additive unit effect, $\tau_h^{\mathrm{LDV}}=\tau_h$ when $p$ does not depend on $u$.
\end{prop}

\begin{proof}
We use Chebyshev's association inequality: for a random variable $V$ and a nondecreasing function $f$, $\Covar{V,f(V)}\ge0$, with strict inequality when $f$ is strictly increasing and $V$ is not constant. Because $D_i$ is binary, each difference in means below has the sign of the corresponding covariance with $D_i$.

\emph{$\Delta_\varepsilon\ge0$.} Since $\E\left[\check\varepsilon_{iT_0}\mid U_i\right]$ is constant, $\Covar{\check\varepsilon_{iT_0},D_i}=\E\left[\Covar{\check\varepsilon_{iT_0},p(U_i,X_i)\mid U_i}\right]$. Given $U_i$, $X_i$ increases with $\check\varepsilon_{iT_0}$, so $p(U_i,X_i)$ is a nondecreasing function of $\check\varepsilon_{iT_0}$, which is independent of $U_i$. Each conditional covariance is therefore nonnegative.

\emph{$\Delta_U\ge0$.} In the same way, given $\check\varepsilon_{iT_0}$, $X_i$ increases with $U_i$ because $\check\beta_{T_0}>0$, so $p(U_i,X_i)$ is a nondecreasing function of $U_i$.

\emph{$\E\left[\delta_U(X_i)\mid D_i=1\right]\ge0$.} Given $X_i=x$, $\delta_U(x)$ has the sign of $\Covar{U_i,p(U_i,x)\mid X_i=x}$, which is nonnegative because $p(\cdot,x)$ is nondecreasing.

By Lemma~\ref{lem:bracket}, $\tau_h^{\mathrm{DID}}-\tau_h=(\check\beta_{T_0+h}-\check\beta_{T_0})\Delta_U-(1-\phi_h)\Delta_\varepsilon\le0$ when $\check\beta_{T_0+h}\le\check\beta_{T_0}$, and $\tau_h^{\mathrm{LDV}}-\tau_h=(\check\beta_{T_0+h}-\phi_h\check\beta_{T_0})\,\E\left[\delta_U(X_i)\mid D_i=1\right]\ge0$ when $\check\beta_{T_0+h}\ge\phi_h\check\beta_{T_0}$. With an additive unit effect $\check\beta_{T_0+h}=\check\beta_{T_0}$, so both conditions hold. If $p$ does not depend on $x$, then $D_i$ is independent of $\check\varepsilon_{iT_0}$, so $\Delta_\varepsilon=0$, and with an additive unit effect the DID bias is zero. If $p$ does not depend on $u$, then $D_i$ is independent of $U_i$ given $X_i$, so $\delta_U\equiv0$ and the LDV bias is zero.
\end{proof}

With an additive unit effect, the truth thus sits at the DID end of the bracket when selection runs through the unit effect alone, at the LDV end when it runs through the recent outcome alone, and between the two ends, possibly at one of them, when it runs through both. Under selection on the factor alone, and under the conditions of the next corollary, the bracket fails when the loading leaves the band.

\begin{cor}[When the bracket fails]\label{cor:bracket}
Suppose Assumption~\ref{as:bracket} holds with $r=1$ and $\check\beta_{T_0}>0$, that $p(u,x)=p(u)$ is strictly increasing in $u$, and that $\Var{U_i\mid X_i}>0$ almost surely. If $\check\beta_{T_0+h}>\check\beta_{T_0}$, both estimators overstate $\tau_h$. If $\check\beta_{T_0+h}<\phi_h\check\beta_{T_0}$, both understate it. In either case $\tau_h$ lies outside the bracket.
\end{cor}

\begin{proof}
Since $p$ depends on $U_i$ alone and $U_i$ is independent of $\check\varepsilon_{iT_0}$, $\Delta_\varepsilon=0$. The strict form of the association inequality gives $\Delta_U>0$ and $\E\left[\delta_U(X_i)\mid D_i=1\right]>0$. Lemma~\ref{lem:bracket} then gives two biases with the sign of $\check\beta_{T_0+h}-\check\beta_{T_0}$ and of $\check\beta_{T_0+h}-\phi_h\check\beta_{T_0}$. Both are positive in the first case and both negative in the second.
\end{proof}

\begin{figure}[!tp]
\caption{Bias of DID and LDV adjustment with one factor} \label{fig:bracket-band}
\begin{center}
    \includegraphics[width=.95\linewidth]{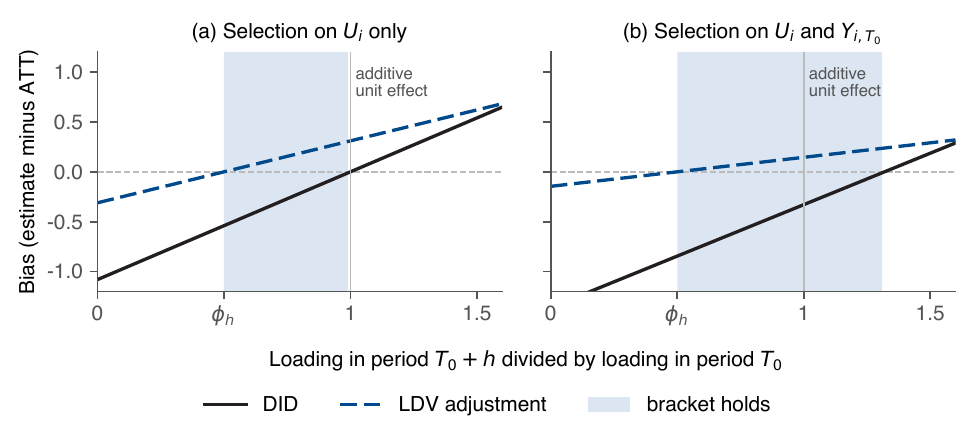}
\end{center}
\textit{Notes:} Population values from Lemma~\ref{lem:bracket} with $r=1$, $U_i$ and $\check\varepsilon_{iT_0}$ independent standard normal, $\check\beta_{T_0}=1$ and $\phi_h=0.5$. Selection is logistic as in Section~\ref{sim}, on $U_i$ alone in panel (a) and on $U_i$ and the standardized $Y_{i,T_0}$ in panel (b), with the coefficients of the corresponding regimes there. The shaded region is where the two biases have opposite signs, so the ATT lies between the two estimates. The vertical line marks an additive unit effect.
\end{figure}

Figure~\ref{fig:bracket-band} shows the two biases as the loading after onset moves. Under selection on the factor alone, the bracket holds exactly on the band $[\phi_h\check\beta_{T_0},\check\beta_{T_0}]$. Selection on $Y_{i,T_0}$ adds a negative term to the DID bias. When $\Delta_U>0$ and $\E\left[\delta_U(X_i)\mid D_i=1\right]>0$, as in both panels, Lemma~\ref{lem:bracket} then gives the region $\phi_h\check\beta_{T_0}\le\check\beta_{T_0+h}\le\check\beta_{T_0}+(1-\phi_h)\Delta_\varepsilon/\Delta_U$.

With several factors and selection on the factors alone ($\Delta_\varepsilon=0$), the two biases are inner products of the treated--control differences with two different vectors, $\check\beta_{T_0+h}-\check\beta_{T_0}$ and $\check\beta_{T_0+h}-\phi_h\check\beta_{T_0}$, so a band for each loading no longer settles their signs. The design of Section~\ref{sim} illustrates this; it has two factors, so Corollary~\ref{cor:bracket} does not apply to it directly. Under selection on the factors, $\Delta_U=(\brkDUOne,\brkDUTwo)'$. The recent outcome $Y_{i,T_0}$ nearly pins down the trending loading $U_{i1}$, whose coefficient is $\check\beta_{T_0,1}=\brkBcOneTz$, so among units with the same $Y_{i,T_0}$ the imbalance lies mostly in $U_{i2}$, with $\E\left[\delta_U(X_i)\mid D_i=1\right]=(\brkEdOne,\brkEdTwo)'$. The small imbalance in $U_{i1}$ still matters for the LDV bias, because its coefficient $\check\beta_{T_0+h,1}-\phi_h\check\beta_{T_0,1}$ is large (\brkLdvCoefTrendOne{} at $h=1$); it contributes \brkLdvTrendOne{} at $h=1$ and \brkLdvTrendFive{} at $h=5$. The cyclical loading $\check\beta_{t,2}$ rises from \brkBcTwoTz{} at $T_0$ to \brkBcTwoOne{} at $T_0+1$, above its band, and Lemma~\ref{lem:bracket} gives a DID bias of \brkThDidOne{} and an LDV bias of \brkThLdvOne{}. It falls to \brkBcTwoFive{} at $T_0+5$, below $0.8^5\check\beta_{T_0,2}=\brkBcTwoBandFive$, and the two biases are \brkThDidFive{} and \brkThLdvFive{}. Both estimators thus miss on the same side, as in Corollary~\ref{cor:bracket}, and Table~\ref{tab:bracket} shows the same pattern in the simulation.

\section{Simulation details}\label{si-sim}

This section documents the simulation in Section~\ref{sim} and reports two further studies. Section~\ref{si-sim-setup} gives the setup and the full results. Section~\ref{si-sim-bias} traces the bias of the two-window IFE estimator under selection on the factor to the length of the pre-treatment window. Section~\ref{si-sim-bracket} checks by simulation when DID and LDV adjustment bracket the treatment effect (Section~\ref{proof-bracket}).

\subsection{Setup and full results}\label{si-sim-setup}

\paragraph{Block adoption.} Each panel is generated with a burn-in of 40 periods, which are discarded. The outcome follows the workhorse model~\eqref{eq:workhorse} with two-dimensional IFE $\mathbf{U}_i'\beta_t$, where $\mathbf{U}_i \sim \mathcal{N}(\mathbf{0}, \mathbf{I}_2)$ and $\beta_t = \big(1 + 0.03\,t,\ \cos(2\pi t/10)\big)'$. The coefficient on the lagged outcome is $\gamma_t^{(\kappa)} = 0.8\,\mathbf{1}\{\kappa = t-1\}$, the idiosyncratic shock is $\varepsilon_{i,t} \sim \mathcal{N}(0, 1.5^2)$, and $\mu = 0$. The contemporaneous effect is heterogeneous and proportional to the latent confounder, $\tau_{i,t} = 1 + 0.5\,U_{i1}$, and the carryover effect of a treatment received in period $\kappa < t$ decays geometrically, $\tau_{i,t}^{(\kappa)} = 0.5^{\,(t-\kappa)}$. In the main design, treatment starts for the treated units in period $T_0 + 1 = 61$. Assignment at the end of period $T_0$ follows $\mathbb{P}(D_{i,T_0+1} = 1) = \Lambda\big(\alpha_U (U_{i1} + U_{i2}) + \alpha_Y \widetilde{Y}_{i,T_0} - 1\big)$, where $\widetilde{Y}_{i,T_0}$ is the standardized last pre-treatment outcome, with $(\alpha_U,\alpha_Y)=(1.5,0)$ under selection on the factor, $(0,2.5)$ under selection on the recent outcome and $(0.6,1.5)$ under both. We compute the true effect from the potential-outcome paths. The \texttt{fect} package calls fixed effects (FE) imputation and IFE imputation FEct and IFEct. For the two balancing estimators we also compute unit-bootstrap intervals (200 draws) on the first \simCoverReps{} replications of each regime. The two-window IFE estimator's bootstrap intervals cover the true effect in \simTwoCoverMinU\%--\simTwoCoverMaxU\% of replications under selection on the factor, \simTwoCoverMinY\%--\simTwoCoverMaxY\% under selection on the recent outcome and \simTwoCoverMinUY\%--\simTwoCoverMaxUY\% under both. On the \simJkReps{} replications per regime of the jackknife rerun, the bootstrap covers in \simTwoCoverBootMinU\%--\simTwoCoverBootMaxU\%, \simTwoCoverBootMinY\%--\simTwoCoverBootMaxY\% and \simTwoCoverBootMinUY\%--\simTwoCoverBootMaxUY\% of replications, against the jackknife ranges in Section~\ref{sim}. The two-window IFE estimator fits the factors by PCA of the column-demeaned outcomes in periods $1,\ldots,T_0-q$ and solves the entropy-balancing problem with the \texttt{ebal} package; FE imputation, IFE imputation and IFE imputation + LDV use \texttt{fect}, and SDID uses \texttt{synthdid}, one post-treatment period at a time. Replications with fewer than 30 treated or 30 control units are discarded. Two further arms shorten the pre-treatment history to $T_0=30$ and $T_0=10$, so the factors are estimated from 27 and seven periods. As a robustness check, IFE imputation with the number of factors chosen by cross-validation ($r\in\{0,\ldots,5\}$) was run on the first \simCvReps{} replications of each regime. It selected $r=2$ in \simCvShareRtwo\% of them, and its largest average bias was \simCvMaxAbsBias{}.

\paragraph{Staggered adoption.} The staggered-adoption simulation has $N=600$ units and 40 periods, with $Y_{i,t}(0)=0.8\,Y_{i,t-1}(0)+\alpha_i+\mathbf U_i'\beta_t+\varepsilon_{i,t}$, where $\mathbf U_i$ has two components and the two factors in $\beta_t$ follow AR(1) processes, and from period 31 on every untreated unit may adopt, with a hazard that rises when its last outcome dips and with $\alpha_i$ and $U_{i1}$. The estimand is the effect on the first cohort (onset in period 31), whose true value at the fifth horizon is \simFTruthFive{}. The two-window IFE estimator (Algorithm~\ref{alg:stag}, $r=3$, $q=1$) fit in \simFTwoFits{} of 300 replications; its largest bias is \simFTwoMaxAbsBias{}, against \simFFectMaxAbsBias{} for FE imputation, \simFIfectMaxAbsBias{} for IFE imputation and \simFLdvMaxAbsBias{} for IFE imputation + LDV.

{\linespread{1}\footnotesize\renewcommand{\arraystretch}{0.9}\setlength{\tabcolsep}{6pt}
\input{tables/sim_table.tex}}
\begin{center}\begin{minipage}{.95\linewidth}\linespread{1}\footnotesize\textit{Notes:} Bias and root mean squared error (RMSE) over all replications in which the estimator returned an estimate; $h$ is the number of periods since onset. Coverage of 95\% unit-bootstrap intervals (200 draws), over the first \simCoverReps{} replications of each regime, for the two balancing estimators. The staggered-adoption rows turn off the software's rule that stops a cohort's updates once its weights rest on a few units.\end{minipage}\end{center}

\paragraph{Common and per-cohort windows.} Table~\ref{tab:stag-sim} compares Step~1 of Algorithm~\ref{alg:stag}, which fits the loadings once on the periods before the first adoption, with the rule of an earlier version of the algorithm, in which each cohort fits its own loadings on periods $1,\ldots,T_k-q$ and on the units untreated at its onset. Both rules are applied to the same simulated panels. Each panel has $N=600$ units and 40 periods, with $Y_{i,t}(0)=0.8\,Y_{i,t-1}(0)+\alpha_i+\mathbf U_i'\beta_t+\varepsilon_{i,t}$; a unit's outcome rises by one in each treated period, and the effect accumulates through the lagged outcome. The estimand is the average effect over the cohorts observed for five periods after onset, weighted by cohort size as in Equation~\eqref{eq:sa-average}. Every fit uses $q=1$, comparison units not yet treated, and the updates of Step~3.

World F is the design of the previous paragraph ($r=3$). World A drops the two factors and keeps $\alpha_i$ ($r=1$). In both, adoption starts in period 31, so the common window has \simAComWin{} periods.

World S was built to favor the common window. It has one loading and a factor that drifts upward, and adoption starts in period 11, with a hazard that rises with the loading and when the last outcome dips. The units still untreated late in a cohort's own window are then selected on outcomes inside that window. About half the units adopt, in \simSComCohorts{} cohorts on average, and the common window has \simSComWin{} periods ($r=2$, counting $\alpha_i$). Two further arms start adoption in world F in period 11 or 21.

In worlds A and F the two rules give nearly the same results. The largest bias over the five relative periods is \simAComBias{} with the common window and \simACohBias{} with per-cohort windows in world A, and \simFComBias{} and \simFCohBias{} in world F. In world F the jackknife intervals cover the true effect in \simFComCovJkMin\%--\simFComCovJkMax\% and \simFCohCovJkMin\%--\simFCohCovJkMax\% of replications, and the bootstrap intervals in \simFComCovBootMin\%--\simFComCovBootMax\% and \simFCohCovBootMin\%--\simFCohCovBootMax\%. In world F, \simFComFits{} of \simFComR{} replications returned an estimate under the common window; in the others no cohort kept enough effective comparison units through five periods.

In world S the common window does worse. Its largest bias is \simSComBias{}, against \simSCohBias{} with per-cohort windows, and its jackknife intervals cover in \simSComCovJkMin\%--\simSComCovJkMax\% of replications, against \simSCohCovJkMin\%--\simSCohCovJkMax\%. The first cohort has the same window under both rules and gets identical estimates, so the gap comes from the later cohorts, whose own windows are up to 25 periods longer.

When every per-cohort window is cut to the common window's \simSComWin{} periods, the largest bias is \simSNineCohBias{}, close to the common window's. The loadings show the same pattern. When the true loadings are regressed on those each cohort used, the unexplained share of their variance is \simSLoadErrCom{} for the common window, \simSLoadErrCoh{} for the full per-cohort windows and \simSLoadErrCut{} for the cut ones. The cut windows leave a larger onset imbalance in the true loadings after weighting than the common window (\simSNineCohImb{} against \simSComImb{}), but about the same bias. In this design, what the common window gives up is length.

When adoption starts in period 11 in world F, both rules have short windows. Both are biased (up to \simFTenComBias{} and \simFTenCohBias{}), and both sets of jackknife intervals under-cover, with coverage as low as \simFTenComCovJkMin\% and \simFTenCohCovJkMin\%, as in the short-history arm of the block design. When it starts in period 21, the largest bias is \simFTwentyComBias{} and \simFTwentyCohBias{}, and jackknife coverage, still below 95\%, is \simFTwentyComCovJkMin\%--\simFTwentyComCovJkMax\% and \simFTwentyCohCovJkMin\%--\simFTwentyCohCovJkMax\%.

\begin{table}[!tp]
\centering
\caption{Staggered Adoption: Common and Per-Cohort Windows}
\label{tab:stag-sim}
{\linespread{1}\footnotesize\setlength{\tabcolsep}{4pt}
\resizebox{\linewidth}{!}{\input{tables/stag_sim.tex}}}
\par\smallskip
\begin{minipage}{.95\linewidth}\linespread{1}\footnotesize\textit{Notes:} The two-window IFE estimator (Algorithm~\ref{alg:stag}) with $q=1$ and comparison units not yet treated. With the common window, the loadings are fitted once on the periods before the first adoption among the cohorts kept, minus $q$. With per-cohort windows, each cohort's loadings are fitted on its own periods $1,\ldots,T_k-q$ and its own units, and the row cut to 9 uses only the last nine of those periods, the common window's length in world S (point estimates only). Bias and RMSE refer to the aggregate estimate and are the largest over relative periods 1--5. Coverage is the share of 95\% normal intervals that cover the true effect, shown as its range over the five relative periods, for the jackknife that leaves out one unit and for the unit bootstrap with 199 draws (worlds A and F). Fits counts the replications that returned an estimate. Cohorts kept and treated units are means over replications. Loading imbalance is the difference between a cohort's mean true loadings and the weighted mean of its comparison units at onset, averaged over cohorts by size and taken at the largest loading component.
\end{minipage}
\end{table}

\subsection{Bias and the length of the pre-treatment window}\label{si-sim-bias}

Table~\ref{tab:bias-grid} traces the bias under selection on the factor to its source. It repeats the main design under selection on the factor with \biasReps{} replications per setting, recording point estimates only. At $T_0=60$ the largest bias is \biasEstMaxB{}; the \simReps{} replications behind Table~\ref{tab:sim} give \simTwoMaxAbsBiasU{}, about one Monte Carlo standard error higher. Replacing the estimated loadings with the true $\mathbf U_i$ in the balancing step removes the bias, which is then at most \biasOracleMax{} in every setting. With estimated loadings, the bias roughly halves each time $T_0$ doubles, from \biasEstMaxA{} at $T_0=30$ to \biasEstMaxC{} at $T_0=120$, and does not change when $N$ grows from 500 to 2,000, so it comes from the error in the estimated loadings, which shrinks with the length of the pre-treatment window. Almost all of the imbalance that remains in the true loadings is in the cyclical factor, which PCA recovers less precisely than the trending one. Proposition~\ref{prop:finite} in Section~\ref{proof-finite} gives this bias for a fixed $T_0$, and Table~\ref{tab:bias-formula} compares its predictions with the simulation in all three selection regimes.

\begin{table}[!tp]
\centering
\caption{Bias of the two-window IFE estimator under selection on the factor, by $T_0$ and $N$}
\label{tab:bias-grid}
{\linespread{1}\footnotesize
\input{tables/bias_grid.tex}}
\par\smallskip
\begin{minipage}{.9\linewidth}\linespread{1}\footnotesize\textit{Notes:} The DGP of Section~\ref{sim} with selection on the factor; \biasReps{} replications per setting, point estimates only, with Monte Carlo standard errors of about \biasMCse{} (half that with $N=2{,}000$). ``True loadings'' replaces $\widehat{\mathbf U}_i$ with $\mathbf U_i$ in Step~2 of Algorithm~\ref{alg:balance}; its column reports the largest absolute bias over $h=1,\ldots,5$.\end{minipage}
\end{table}

\begin{table}[!tp]
\centering
\caption{Predicted and simulated bias of the two-window IFE estimator, by selection regime and $T_0$}
\label{tab:bias-formula}
{\linespread{1}\footnotesize
\input{tables/bias_formula.tex}}
\par\smallskip
\begin{minipage}{.95\linewidth}\linespread{1}\footnotesize\textit{Notes:} The DGP of Section~\ref{sim} with $N=500$, \bfReps{} replications per setting; replications in which entropy balancing fails or leaves a standardized imbalance above $10^{-4}$ are dropped (at most \bfFailMax\% per setting). ``Imbalance in $U_{i2}$'' is the treated mean of the true cyclical loading minus its weighted control mean after Step~2. ``Predicted'' is $\widetilde\Sigma_e\boldsymbol\omega_U^{*}$ and $\beta_t^{*\prime}\widetilde\Sigma_e\boldsymbol\omega_U^{*}$ from Proposition~\ref{prop:finite}, computed from the DGP parameters with $\mathbf P_{\mathrm{LS}}$ (known factors, KF) or $\mathbf P_{\mathrm{PC}}$ (PCA, the limit as $N$ grows). Under selection on the recent outcome only it is zero by Corollary~\ref{cor:finite}(i). In the simulated columns, KF estimates the loadings by least squares on the true $\check\beta_t$, and PCA is Algorithm~\ref{alg:balance}. The bias columns report, for each column separately, the value with the largest absolute size over $h=1,\ldots,5$. Monte Carlo standard errors are at most \bfMCseImb{} for the imbalance and \bfMCseBias{} for the bias.\end{minipage}
\end{table}

\subsection{The DID--LDV bracket in simulation}\label{si-sim-bracket}

We check the results of Section~\ref{proof-bracket} in two designs, with \brkReps{} replications per setting. DID uses period $T_0$ as the baseline. The LDV estimate imputes each treated unit's untreated outcome at $T_0+h$ from a linear regression of $Y_{i,T_0+h}$ on $Y_{i,T_0}$ among controls. We impute rather than report the coefficient on treatment, because with heterogeneous effects that coefficient does not in general estimate the ATT. Proposition~\ref{prop:bracket} concerns the LDV estimate built on the conditional mean $m_0$, while the simulation fits a line. The two coincide when $m_0$ is linear, as it is under selection on the recent outcome alone, because the outcomes are jointly normal. In the other settings we report how far apart they are.

\begin{figure}[!tp]
\caption{Bias of DID and LDV adjustment: Lemma and simulation} \label{fig:bracket-check}
\centering
\includegraphics[width=.95\linewidth]{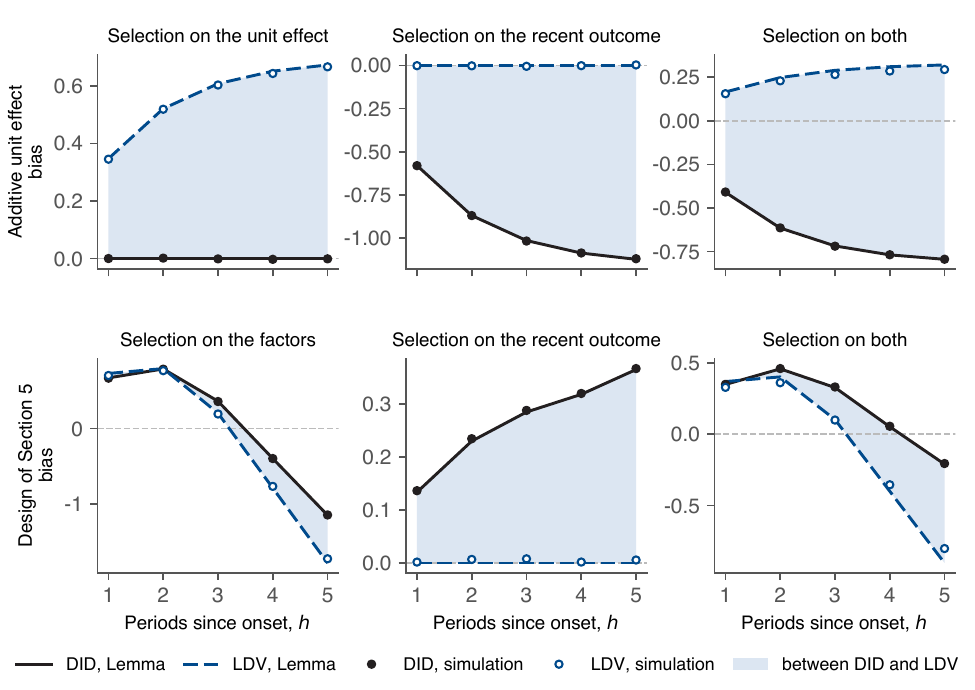}
\par\smallskip
\begin{minipage}{.97\linewidth}\footnotesize\textit{Notes:} Lines are the population values of Lemma~\ref{lem:bracket}, computed from the DGP parameters by Gauss--Hermite quadrature. Points are the mean biases over \brkReps{} replications (Table~\ref{tab:bracket}). The shaded region lies between the two lines; the ATT is inside the bracket where it covers the dashed zero line.\end{minipage}
\end{figure}

In the first design, $Y_{i,t}(0)=\alpha_i+\xi_t+e_{i,t}$, so the only confounder is an additive unit effect. Here $\alpha_i\sim\mathcal N(0,1)$, $\xi_t=0.05\,t$, and $e_{i,t}$ follows an AR(1) process with coefficient $0.5$ and unit innovation variance. The effect is one in every post-treatment period, with no outcome dynamics ($\gamma=0$; only the errors are serially correlated) and no carryover. Selection follows the logistic rule of Section~\ref{sim}, with the standardized $\alpha_i$ in place of $U_{i1}+U_{i2}$, and the two-window IFE estimator uses $r=1$. In this design the linear LDV estimate differs from the conditional-mean version by at most \brkLdvNpGapAd{} (Figure~\ref{fig:bracket-check}), so the signs of Proposition~\ref{prop:bracket} carry over. Under selection on the unit effect, parallel trends holds, DID is unbiased, and the LDV overstates the effect by \brkAdUldvMin{} to \brkAdUldvMax{}. Under selection on the recent outcome, assignment depends on $Y_{i,T_0}$ alone, the LDV is unbiased, and DID understates the effect by \brkAdYdidMin{} to \brkAdYdidMax{}.

With both channels active, Proposition~\ref{prop:bracket} gives the bracket for the conditional-mean version. For the linear estimates it is a simulation finding. The true effect lies inside the bracket at every horizon, both in the setting of Table~\ref{tab:bracket} and in three further mixtures between the two pure cases. The two-window IFE estimator's largest bias is \brkCipAdMax{}, under selection on the unit effect, where Section~\ref{proof-finite} predicts a small bias from the estimated loadings.

In the design of Section~\ref{sim}, the bracket holds only under selection on the recent outcome, where the LDV is again unbiased (largest bias \brkPaYldvMax{}) and DID overstates the effect. Under selection on the factor, the true effect is outside the bracket at every horizon. Both estimates miss on the same side, by \brkPaUdidOne{} and \brkPaUldvOne{} in the first period after onset and by \brkPaUdidFive{} and \brkPaUldvFive{} in the fifth. Under selection on both, the true effect is inside the bracket at \brkPaBothIn{} of the five horizons. Section~\ref{proof-bracket} traces this to how the loadings move after onset. The two-window IFE estimator's largest bias across these settings is \brkCipPaMax{}.

Figure~\ref{fig:bracket-check} compares the simulated biases with the population values of Lemma~\ref{lem:bracket}, computed from the DGP parameters. For DID they agree within \brkDidGap{}, against Monte Carlo standard errors of at most \brkSimSe{}. The simulation's LDV estimate fits a linear regression where the lemma uses the conditional mean $m_0$. The population value of the linear fit agrees with the simulation within \brkLdvLinGap{} and differs from the lemma's value by at most \brkLdvNpGap{}.

\begin{table}[!tp]
\centering
\caption{DID and LDV adjustment as a bracket, by design and selection regime}
\label{tab:bracket}
{\linespread{1}\footnotesize
\input{tables/bracket.tex}}
\par\smallskip
\begin{minipage}{.95\linewidth}\linespread{1}\footnotesize\textit{Notes:} Bias (estimate minus true effect) at horizons $h=1$ and $h=5$; \brkReps{} replications per setting, $N=500$, $T_0=60$, selection coefficients as in Section~\ref{sim}. DID uses period $T_0$ as the baseline. LDV imputes untreated outcomes from a regression of $Y_{i,T_0+h}$ on $Y_{i,T_0}$ among controls. The two-window IFE estimator uses $r=1$ in the additive design and $r=2$ in the design of Section~\ref{sim}. ``Truth inside the bracket'' counts the horizons $h=1,\ldots,5$ at which the true effect lies between the mean DID and LDV estimates over replications, allowing two Monte Carlo standard errors. Monte Carlo standard errors, computed from each replication's estimate minus its own true effect, are at most \brkMCse{}.\end{minipage}
\end{table}

\section{Application details}\label{si-app}
This section reports additional details and results for the two applications in Section~\ref{app}.

\paragraph{The common window and the inference method.} Table~\ref{tab:app-se} reports the two-window IFE estimates with the loadings fitted once on the common window (Algorithm~\ref{alg:stag}) and with each cohort's loadings fitted on its own earlier periods, as in an earlier version of the algorithm, each with jackknife and cohort-bootstrap standard errors (500 draws, districts resampled within cohorts). In both studies the two windows keep the same cohorts, and the estimates differ by at most \edrCohMaxDiff{} in the EDR study and \gsMaxDiff{} in Grumbach and Sahn. The jackknife standard errors are as large as the bootstrap's or larger. Only one conclusion changes. The Grumbach and Sahn estimate for the third treated cycle is significant at the 5\% level with the bootstrap ($z=\gsTwoBootZThree{}$) but not with the jackknife ($z=\gsTwoZThree{}$).

\begin{table}[!tp]
\centering
\caption{Two-window IFE estimates by window and inference method}
\label{tab:app-se}
{\linespread{1}\footnotesize
\input{tables/app_se.tex}}
\par\smallskip
\begin{minipage}{.9\linewidth}\linespread{1}\footnotesize\textit{Notes:} Turnout: $q=1$, $r=1$, the effect in the first two elections with EDR. Grumbach and Sahn: first-onset coding, $q=2$, $r=1$. ``Common window'': the loadings are fitted once on \edrWinFirst--\edrWinLast{} (turnout) or \gsWinFirst--\gsWinLast{} (Grumbach and Sahn), as in Section~\ref{app}. ``Per-cohort window'': each cohort's loadings are fitted on all its earlier elections before its last pre-treatment one (turnout) or all its earlier cycles (Grumbach and Sahn) and on the units untreated at its onset. Standard errors: delete-one-unit jackknife, and unit bootstrap with 500 draws resampled within cohorts.\end{minipage}
\end{table}

\paragraph{The number of factors.} Table~\ref{tab:r-sens} reports the prediction score of Section~\ref{si-est-rank} for every rank that can be scored and the two-window IFE estimates at each rank. In the EDR study the score is lowest at $r=\fwdToRW{}$, the value of Section~\ref{app}. Both effects stay significant at the 5\% level for every $r$ up to \fwdToRA{}, and the standard errors are larger than at $r=1$. In Grumbach and Sahn, with \fwdGsWinLen{} cycles in the common window, only $r=1$ can be scored, the value of Section~\ref{app}. The estimates at $r=1$ and $r=2$ differ by at most \gsROneMaxDiff{}, and at both ranks the first two are significant at the 5\% level and the third is not.

\begin{table}[!tp]
\centering
\caption{Two-window IFE estimates by the number of factors}
\label{tab:r-sens}
{\linespread{1}\footnotesize
\input{tables/r_sens.tex}}
\par\smallskip
\begin{minipage}{.9\linewidth}\linespread{1}\footnotesize\textit{Notes:} Common window; EDR study $q=1$, Grumbach and Sahn first-onset coding and $q=2$. ``Score'' is the mean squared one-period-ahead prediction error (Section~\ref{si-est-rank}), and $^{*}$ marks the rank chosen. Each estimate cell gives the estimate for the period relative to onset, with the jackknife standard error in parentheses. -- marks a rank the rule cannot score.\end{minipage}
\end{table}

\subsection{Election Day registration and turnout}\label{si-app-edr}

\begin{figure}[!t]
\caption{EDR status by state and election} \label{fig:edr-treat}
\centering
\includegraphics[width=.72\linewidth]{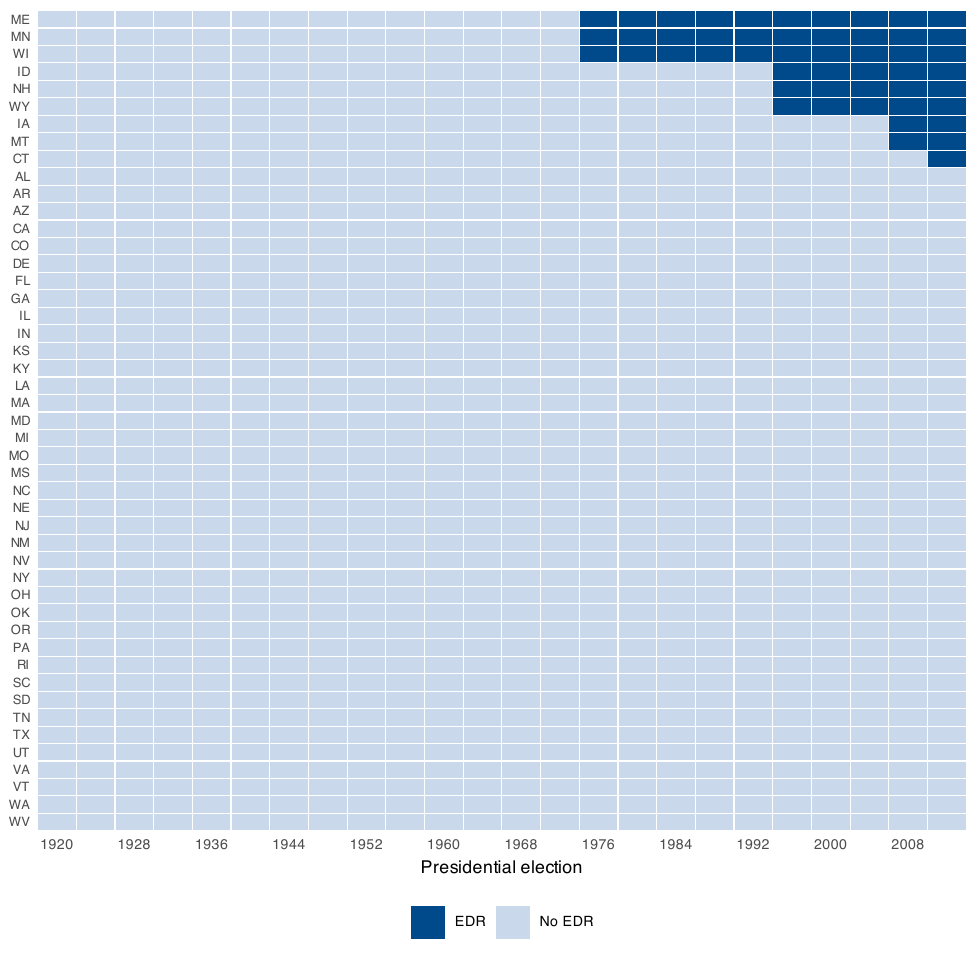}
\par\smallskip
\begin{minipage}{.97\linewidth}\footnotesize\textit{Notes:} The \edrStates{} states of \citet{Xu2017-kk}, presidential elections 1920--2012. Dark cells are elections with EDR. Connecticut, which first used EDR in 2012, is left out of the analysis in Section~\ref{app-edr}.\end{minipage}
\end{figure}

Figure~\ref{fig:edr-treat} shows EDR status by state and election.

\paragraph{Cohorts and estimation.} The two-window IFE estimator balances each cohort's last pre-treatment election ($q=1$) and fits the loadings once, on the \edrWinLen{} elections \edrWinFirst--\edrWinLast{}. Every state is observed in every election, and no cohort adopts early enough to be dropped from the common window. The 1976, 1996 and 2008 cohorts have three, three and two states. Each cohort contributes its first two elections with EDR, so the estimates for both elections average over the same \edrTreated{} states. The comparison group of each cohort at onset contains every state without EDR in that election, the \edrControls{} states that never adopt and the states of later cohorts; Step~3 re-weights it when a later cohort adopts. Every jackknife replicate returns an estimate.

\paragraph{Two-window SC estimator.} We apply Algorithm~\ref{alg:sdid} to each cohort in turn. The weights match the cohort's mean turnout in its last pre-treatment election exactly ($q=1$) and its mean turnout in the earlier elections, from 1920 on, approximately, with the penalty of Step~1. At each of the two elections after adoption, the comparison states are those without EDR in that election, and the weights are computed again for them. Connecticut, which adopts in 2012, therefore leaves the comparison group of the 2008 cohort in its second election. The cohort estimates are averaged as in Equation~\eqref{eq:sa-average}, with \edrScOne{} (jackknife standard error \edrScSeOne{}) in the first election and \edrScTwo{} (\edrScSeTwo{}) in the second. For this estimator, one jackknife replicate fails and is left out: without Montana, Iowa is the only treated state of the 2008 cohort, and its 2004 turnout cannot be matched. Fitting the earlier elections over the common window \edrWinFirst--\edrWinLast{} instead changes the average effect by \edrScCommonDiff{}.

\paragraph{Choosing $r$.} To choose $r$ for the two-window IFE estimator, we use the fit of Step~1, the PCA of the outcomes in the common window after removing each election's mean. For a treated state, its cohort is left out of that fit, the factors are those of the remaining states, its loadings are fitted by least squares on its first $c$ elections in the common window, and election $c+1$ is predicted. With $\bar r$ the largest $r$ scored, $c$ runs from $\bar r+1$ to 12, so every fit uses at least one more election than it has loadings. The score of $r$ is the mean squared prediction error, averaged with equal weight over the \edrTreated{} treated states. With $r\le3$ each state gets \edrFwdPreds{} predictions, and the rule selects $r=1$; with $r\le5$ it again selects $r=\edrFwdFiveR{}$. Scoring every state in the common window, each left out of the fit in turn, selects $r=\edrFwdAllR{}$ instead, and Table~\ref{tab:edr-grid} reports that estimate. For IFE imputation the rule uses its own fits. For each of the last seven pre-treatment elections, every treated state is coded as treated from that election on, IFE imputation is refitted, and its estimated effect in that election is the prediction error, because the true effect there is zero. It selects $r=\edrIfeFwdR{}$. With $r=3$, a few of these fits drift far from the rest, which inflates its errors. fect's default cross-validation on the same sample selects $r=\edrIfeCvR{}$.

\paragraph{Sensitivity to $q$ and $r$.} Table~\ref{tab:edr-grid} varies the number of balanced elections $q$ and the number of factors $r$; $r=0$ is sequential-ignorability-only (SI-only) balancing. A longer $q$ shortens the common window and asks entropy balancing to match the small 1996 and 2008 cohorts on more elections, which it often cannot do; the last column lists the cohorts it does not balance.

\begin{table}[!tp]
\centering
\caption{Two-window IFE estimates for the EDR study by $q$ and $r$}
\label{tab:edr-grid}
{\linespread{1}\small
\input{tables/edr_grid.tex}}
\par\smallskip
\begin{minipage}{.9\linewidth}\footnotesize\textit{Notes:} Effect on turnout, in percentage points, in the first two elections with EDR and their average, for the same \edrTreated{} treated states; jackknife standard errors in parentheses. The loadings are fitted once, for all cohorts, on the elections from 1920 up to the one before the first cohort's $q$ balanced elections: 1968, 1964 and 1960 for $q=1$, 2 and 3. ``Cohorts not balanced'': cohorts that entropy balancing cannot match exactly; their estimates use the weights that come closest to balance.\end{minipage}
\end{table}

\subsection{Grumbach and Sahn (2020)}\label{si-app-gs}

\begin{figure}[!t]
\caption{Treatment status in \citet{grumbach2020race}} \label{fig:gs-treat}
\centering
\includegraphics[width=.95\linewidth]{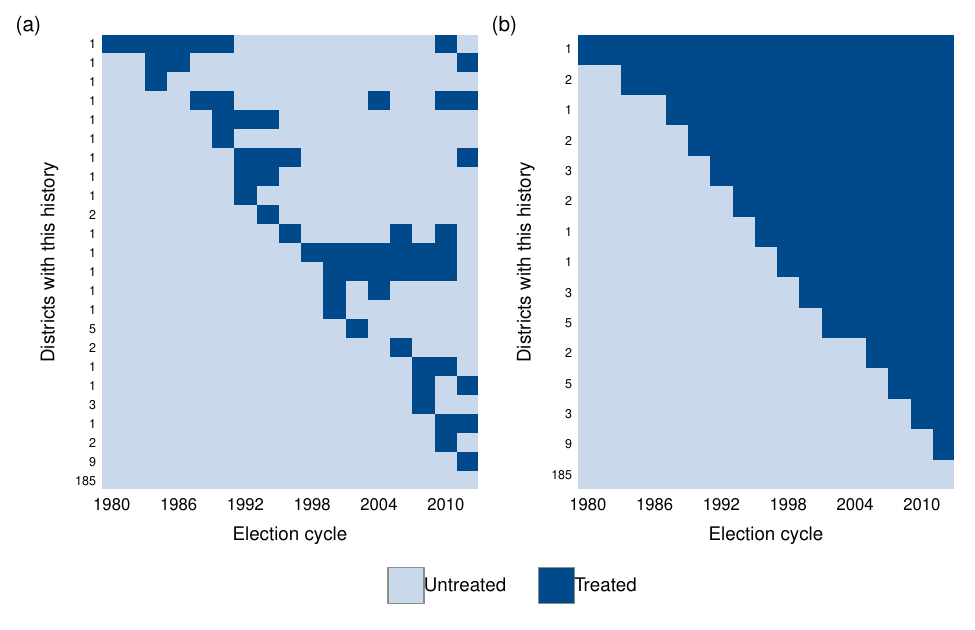}
\par\smallskip
\begin{minipage}{.97\linewidth}\footnotesize\textit{Notes:} Each row is a treatment history; the number at its left is how many districts share it. (a) Treatment as observed: a district is treated in the election cycles in which an Asian candidate runs; route (c) in Section~\ref{app} uses this coding. (b) First-onset coding, used for route (a): a district is treated from the first such cycle on. The sample has 225 districts observed in all 17 cycles from 1980 to 2012; 40 are ever treated, and 30 of these have a cycle without such a candidate after their first.\end{minipage}
\end{figure}

Figure~\ref{fig:gs-treat} shows the treatment histories, as observed and under first-onset coding.

\begin{figure}[!t]
\caption{Fixed effects for \citet{grumbach2020race} with and without post-exit observations} \label{fig:gs-fe-ests}
\centering
\includegraphics[width=.74\linewidth]{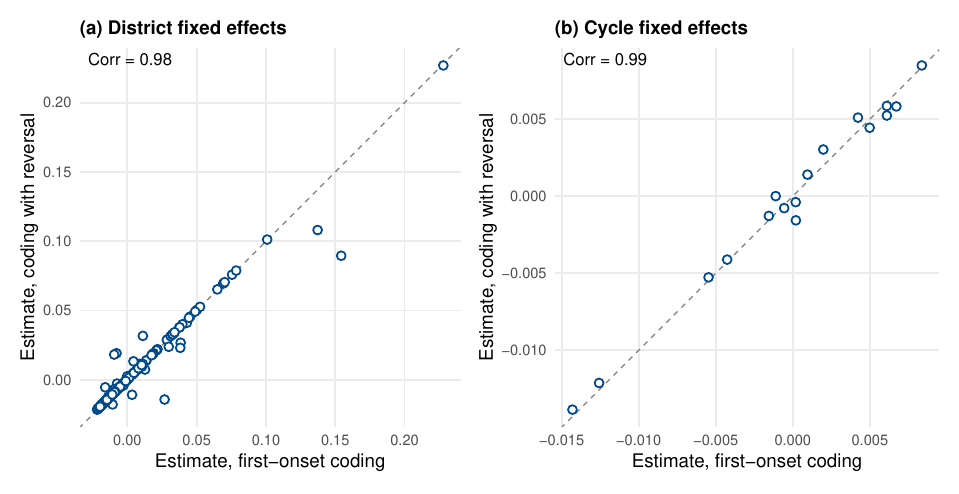}
\par\smallskip
\begin{minipage}{.97\linewidth}\footnotesize\textit{Notes:} Each point is one district (a) or one election cycle (b). The horizontal axis is the FE imputation estimate under first-onset coding; the vertical axis is the estimate under the coding with reversal, which also uses untreated cycles after a candidate's exit. The dashed line is the 45-degree line.\end{minipage}
\end{figure}

\paragraph{Placebo outcomes.} Section~\ref{app} reports the placebo outcome of Section~\ref{est-check}, with the weights fitted to the Asian donors' share. Its placebo outcomes are shares of non-Asian contributions. As shares of all contributions, they would fall whenever Asian donors give more, even if Latino and Black donors gave the same amounts. With those shares, the first-cycle gaps are \gsPoAllLatOne{} for Latino donors and \gsPoAllBlkOne{} for Black donors, against \gsPoLatOne{} and \gsPoBlkOne{} in Section~\ref{app}. Two further checks vary the placebo. First, we keep the Asian candidate as the treatment but fit the two-window IFE estimator to the Latino donors' share of non-Asian contributions, so that the loadings come from that share and the weights balance its last two pre-treatment cycles. The gaps are \gsPoRerunOne{}, \gsPoRerunTwo{} and \gsPoRerunThree{} (standard errors \gsPoRerunSeOne{}, \gsPoRerunSeTwo{} and \gsPoRerunSeThree{}). None of the three gaps is significant at the 5\% level, and the largest is \gsPoRerunMax{}. Second, \gsPoLatCandN{} districts have a Latino candidate in some cycle, which raises the Latino donors' share there. Without them, \gsPoNoLatN{} districts remain, \gsPoNoLatTreated{} of them treated in the first cycle, and the effect on the Asian donors' share in that cycle is \gsPoNoLatAsianOne{}. The placebo gaps under the weights fitted to the Asian donors' share are \gsPoNoLatReuseOne{}, \gsPoNoLatReuseTwo{} and \gsPoNoLatReuseThree{} (\gsPoNoLatReuseSeOne{}, \gsPoNoLatReuseSeTwo{} and \gsPoNoLatReuseSeThree{}), and those of the rerun estimator are \gsPoNoLatRerunOne{}, \gsPoNoLatRerunTwo{} and \gsPoNoLatRerunThree{} (\gsPoNoLatRerunSeOne{}, \gsPoNoLatRerunSeTwo{} and \gsPoNoLatRerunSeThree{}). None of these six gaps is significant at the 5\% level.

\paragraph{A fixed set of cohorts.} The estimates in Section~\ref{app} keep each cohort for as long as it is observed, so they average \gsNtreatedOne{}, \gsNtreatedTwo{} and \gsNtreatedThree{} treated districts in the three cycles. Equation~\eqref{eq:sa-average} instead averages one set of cohorts at every relative period. Holding the cohorts fixed keeps the \gsBalCohorts{} cohorts, with \gsBalTreated{} treated districts, that are observed in all three cycles. The two-window IFE estimates are then \gsBalOne{}, \gsBalTwo{} and \gsBalThree{} (jackknife standard errors \gsBalSeOne{}, \gsBalSeTwo{} and \gsBalSeThree{}), against \gsTwoOne{}, \gsTwoTwo{} and \gsTwoThree{}. The third cycle is the same, because it already averages only these cohorts. The second-cycle estimate is no longer significant at the 5\% level ($z=\gsBalZTwo{}$).

\paragraph{Fixed effects with and without post-exit observations.} The comparison in Section~\ref{app} of the fixed effects estimated with and without the observations after an Asian candidate's exit is in Figure~\ref{fig:gs-fe-ests}. Under first-onset coding, FE imputation estimates the fixed effects from untreated observations before the first onset only; under the coding with reversal, it also uses the untreated observations after an exit. The two sets of estimates are almost identical, which is what negligible carryover implies.

\end{document}

%% file: preamble.tex
\usepackage[margin=1in]{geometry}

\usepackage{fullpage}
\usepackage[utf8]{inputenc}
\usepackage[english]{babel}
\usepackage[shortlabels]{enumitem}
\usepackage{mathtools,
  booktabs,
  braket,
  mathrsfs,
  latexsym,
  epsfig,
  xcolor,
  url,
  setspace,
  graphics,
  lipsum,
  float,
  lineno,
  placeins
}
\usepackage{subfigure}
\usepackage{float}
\usepackage{pdflscape}
\newcommand{\bland}{\begin{landscape}}
\newcommand{\eland}{\end{landscape}}
\usepackage[linesnumbered,ruled,vlined]{algorithm2e}
\usepackage{longtable,booktabs}
\usepackage{threeparttable}

\usepackage[flushmargin]{footmisc}
\definecolor{CardinalRed}{cmyk}{0,1,0.65,0.34} %
\definecolor{LinkNavy}{HTML}{1F3A5F}   %
\usepackage[colorlinks, linkcolor=LinkNavy, citecolor=LinkNavy, urlcolor=LinkNavy, hyperfootnotes=false]{hyperref}
\setdisplayskipstretch{1}          %
\makeatletter
\g@addto@macro\normalsize{%
  \setlength\abovedisplayskip{6.875pt plus 1.25pt minus 1.25pt}%
  \setlength\belowdisplayskip{6.875pt plus 1.25pt minus 1.25pt}%
  \setlength\abovedisplayshortskip{3pt plus 1.25pt}%
  \setlength\belowdisplayshortskip{5pt plus 1.25pt minus 0.6pt}}
\makeatother

\makeatletter
\def\maxwidth{\ifdim\Gin@nat@width>\linewidth\linewidth\else\Gin@nat@width\fi}
\def\maxheight{\ifdim\Gin@nat@height>\textheight\textheight\else\Gin@nat@height\fi}
\makeatother

\setkeys{Gin}{width=\maxwidth,height=\maxheight,keepaspectratio}

\newcommand{\burl}[1]{\textcolor{blue}{\url{#1}}}

\usepackage[round]{natbib}

\usepackage[T1]{fontenc}   %
\usepackage{lmodern}
\usepackage{microtype}

\usepackage{todonotes}

\makeatletter
\providecommand\@dotsep{5}
\def\listtodoname{List of Todos}
\def\listoftodos{\@starttoc{tdo}\listtodoname}
\makeatother

\graphicspath{{./graphs/}}%

\usepackage{caption}   %
\usepackage[figuresright]{rotating}
\usepackage{titlesec}
\titlelabel{\thetitle.\ }
\usepackage{etoc}                 %
\usepackage{etoolbox}
\makeatletter\patchcmd{\l@section}{1.5em}{2.6em}{}{}\patchcmd{\l@subsection}{2.3em}{3.4em}{}{}\makeatother   %

\usepackage{titling}
\usepackage{titlesec}
\titleformat{\section}
{\normalfont\fontsize{15}{15}\bfseries}{\thesection.}{0.5em}{}

\newenvironment{itemize*}%
  {\begin{itemize}%
    \setlength{\itemsep}{0pt}%
    \setlength{\parskip}{0pt}}%
  {\end{itemize}}
\newenvironment{enumerate*}%
  {\begin{enumerate}%
    \setlength{\itemsep}{0pt}%
    \setlength{\parskip}{0pt}}%
  {\end{enumerate}}

\usepackage{
  amscd,
  amsfonts,
  amsmath,
  amssymb,
  amsbsy,
  amsthm,
  bm, %
  dsfont,
  cancel, %
  latexsym,
  mathtools,
  graphicx,
  xcolor,
  xargs
}

\usepackage{longtable}

\newcommand{\beq}{\begin{equation}}
\newcommand{\eeq}{\end{equation}}

\newcommand*\Bigpar[1]{\left( #1 \right )}

\newcommand{\ba}{\begin{array}}
\newcommand{\ea}{\end{array}}
\newcommand{\be}{\begin{enumerate}}
\newcommand{\ee}{\end{enumerate}}
\newcommand{\bi}{\begin{itemize}}
\newcommand{\ei}{\end{itemize}}
\newcommand{\bs}{\begin{align}\begin{split}\nonumber}
\newcommand{\bsnumber}{\begin{align}\begin{split}}
\newcommand{\es}{\end{split}\end{align}}

\newcommandx{\deriv}[2][1=x,2=f]{\nabla \, #2 \Bigpar{ #1 } }

\renewcommand{\to}{{\rightarrow}}

\newcommand\frakfamily{\usefont{U}{yfrak}{m}{n}}
\DeclareTextFontCommand{\textfrak}{\frakfamily}

\renewcommand{\to}{{\rightarrow}}

\newcommand{\E}{\mathbb{E}} %
\renewcommand{\P}{\mathbb{P}} %

\newcommand\indep{\protect\mathpalette{\protect\independenT}{\perp}}
\def\independenT#1#2{\mathrel{\rlap{$#1#2$}\mkern5mu{#1#2}}}

\newcommand{\Var}[1]{\mathbb{V}\left[#1\right]}
\newcommand{\Covar}[1]{\text{Cov}(#1)}

\def\prob{\mathbb{P}}
\renewcommand{\Pr}[2][]{\ensuremath{\prob_{#1}\left[#2\right]}\xspace}

\newcommand{\hyp}[2]{
\ensuremath{H_0:#1 \ifhmode\quad\text{versus}\quad\fi\text{ vs. } H_1:#2}}

\newcommandx{\uniff}[1][1={a,b}]{\textrm{Unif}\left({#1}\right)}
\newcommandx{\unifd}[1][1={a,\ldots,b}]{\textrm{Unif}\left\{{#1}\right\}}
\newcommandx{\dunif}[3][1=x,2=a,3=b]{\frac{I(#2<#1<#3)}{#3-#2}}
\newcommandx{\dunifd}[3][1=x,2=a,3=b]{\frac{I(#2\le#1\le#3)}{#3-#2+1}}
\newcommandx{\punif}[3][1=x,2=a,3=b]{
\begin{cases} 0 & #1 < #2 \\ \frac{#1-#2}{#3-#2} & #2 < #1 < #3 \\ 1 & #1 > #3\\\end{cases}}
\newcommandx{\punifd}[3][1=x,2=a,3=b]{
\begin{cases} 0 & #1 < #2\\ \frac{\lfloor#1\rfloor-#2+1}{#3-#2} & #2 \le #1 \le #3 \\ 1 & #1 > #3\\ \end{cases}}

\newcommandx\bern[1][1=p]{\textrm{Bern}\left({#1}\right)}
\newcommandx\dbern[2][1=x,2=p]{#2^{#1} \left(1-#2\right)^{1-#1}}
\newcommandx\pbern[2][1=x,2=p]{\left(1-#2\right)^{1-#1}}

\newcommandx\bin[1][1={n,p}]{\textrm{Bin}\left(#1\right)}
\newcommandx\dbin[3][1=x,2=n,3=p]{\binom{#2}{#1}#3^#1\left(1-#3\right)^{#2-#1}}

\newcommandx\mult[1][1={n,p}]{\textrm{Mult}\left(#1\right)}
\newcommandx\dmult[3][1=x,2=n,3=p]{\frac{#2!}{#1_1!\ldots#1_k!}#3_1^{#1_1}\cdots#3_k^{#1_k}}

\newcommandx\hyper[1][1={N,m,n}]{\textrm{Hyp}\left({#1}\right)}
\newcommandx\dhyper[4][1=x,2=N,3=m,4=n]{\frac{\binom{#3}{#1}\binom{#2-#3}{#4-#1}}{\binom{#2}{#4}}}

\newcommandx\nbin[1][1={r,p}]{\textrm{NBin}\left({#1}\right)}
\newcommandx\dnbin[3][1=x,2=r,3=p]{\binom{#1+#2-1}{#2-1}#3^#2(1-#3)^#1}
\newcommandx\pnbin[3][1=x,2=r,3=p]{I_#3(#2,#1+1)}

\newcommandx\geo[1][1=p]{\textrm{Geo}\left(#1\right)}
\newcommandx\dgeo[2][1=x,2=p]{#2(1-#2)^{#1-1}}
\newcommandx\pgeo[2][1=x,2=p]{1-(1-#2)^#1}

\newcommandx\pois[1][1=\lambda]{\textrm{Po}\left({#1}\right)}
\newcommandx\dpois[2][1=x,2=\lambda]{\frac{#2^#1 e^{-#2}}{#1!}}
\newcommandx\ppois[2][1=x,2=\lambda]{e^{-#2}\sum_{i=0}^#1\frac{#2^i}{i!}}

\newcommandx\normall[1][1={\mu,\sigma^2}]{\mathcal{N}\left({#1}\right)}
\newcommandx\dnormall[3][1=x,2=\mu,3=\sigma]%
  {\frac{1}{#3\sqrt{2\pi}}\exp \Bigpar{-\frac{\left(#1-#2\right)^2}{2 #3^2}}}
\newcommandx\pnormall[1][1=x]{\Phi\left({#1}\right)}
\newcommandx\qnormall[1]{\Phi^{-1}\left({#1}\right)}

\newcommandx\mvn[1][1={\mu,\Sigma}]{\mathrm{MVN}\left({#1}\right)}

\newcommandx\ex[1][1=\lambda]{\textrm{Exp}\left(#1\right)}
\newcommandx\dex[2][1=x,2=\lambda]{#2e^{-#1 #2}}
\newcommandx\pex[2][1=x,2=\lambda]{1-e^{-#1 #2}}

\newcommandx\gam[1][1={\alpha,\lambda}]{\textrm{Gamma}\left({#1}\right)}
\newcommandx\dgamma[3][1=x,2=\alpha,3=\lambda]%
  {\frac{#3^{#2}}{\Gamma\left( #2 \right)} #1^{#2-1}e^{-#3#1}}

\newcommandx\invgamma[1][1={\alpha,\beta}]{\textrm{InvGamma}\left({#1}\right)}
\newcommandx\dinvgamma[3][1=x,2=\alpha,3=\beta]%
{\frac{#3^{#2}}{\Gamma\left(#2\right)}#1^{-#2-1}e^{-#3/#1}}
\newcommandx\pinvgamma[3][1=x,2=\alpha,3=\beta]%
{\frac{\Gamma\left(#2,\frac{#3}{#1}\right)}{\Gamma\left(#2\right)}}

\newcommandx\bet[1][1={\alpha,\beta}]{\textrm{Beta}\left(#1\right)}
\newcommandx\dbeta[3][1=x,2=\alpha,3=\beta]
{\frac{\Gamma\left(#2+#3\right)}{\Gamma\left(#2\right)\Gamma\left(#3\right)}#1^{#2-1}\left(1-#1\right)^{#3-1}}

\newcommandx\dir[1][1={\alpha}]{\textrm{Dir}\left(#1\right)}
\newcommandx\ddir[3][1=x,2=\alpha]{\frac{\Gamma\left(\sum_{i=1}^k #2_i\right)}{\prod_{i=1}^k\Gamma\left(#2_i\right)}\prod_{i=1}^k #1_i^{#2_i-1}}

\newcommandx\weibull[1][1={\alpha}]{\textrm{Dir}\left(#1\right)}
\newcommandx\dweibull[3][1=x,2=\lambda,3=k]{\frac{#3}{#2}
\left(\frac{#1}{#2}\right)^{#3-1} e^{-(#1/#2)^k}}

\newcommandx\chisq[1][1=k]{\chi_{#1}^2}

\newcommandx\zet[1][1=s]{\textrm{Zeta}\left(#1\right)}
\newcommandx\dzeta[2][1=x,2=s]{\frac{#1^{-#2}}{\zeta\left(#2\right)}}

\newtheoremstyle{mystyle}%
  {}%
  {}%
  {}%
  {}%
  {\sffamily \bfseries }%
  {.}%
  {0pt}%
  {\thmname{#1}\thmnumber{ #2}\thmnote{ (#3)}}%

\theoremstyle{mystyle}

\newtheorem{thm}{Theorem}[section]
\newtheorem{assum}{Assumption}

\newtheorem{cor}[thm]{Corollary}

\newtheorem{lem}[thm]{Lemma}

\newtheorem{prop}[thm]{Proposition}

\renewenvironment{proof}{\noindent{\bf Proof}\hspace*{1em}}{\qed\bigskip\\}
\newenvironment{proof-sketch}{\noindent{\bf Sketch of Proof}
  \hspace*{1em}}{\qed\bigskip\\}
\newenvironment{proof-idea}{\noindent{\bf Proof Idea}
  \hspace*{1em}}{\qed\bigskip\\}
\newenvironment{proof-of-lemma}[1][{}]{\noindent{\bf Proof of Lemma {#1}}
  \hspace*{1em}}{\qed\bigskip\\}
\newenvironment{proof-of-proposition}[1][{}]{\noindent{\bf
    Proof of Proposition {#1}}
  \hspace*{1em}}{\qed\bigskip\\}
\newenvironment{proof-of-theorem}[1][{}]{\noindent{\bf Proof of Theorem {#1}}
  \hspace*{1em}}{\qed\bigskip\\}
\newenvironment{inner-proof}{\noindent{\bf Proof}\hspace{1em}}{
  $\bigtriangledown$\medskip\\}
\newenvironment{proof-attempt}{\noindent{\bf Proof Attempt}
  \hspace*{1em}}{\qed\bigskip\\}

\usepackage{array}
\newcolumntype{L}[1]{>{\raggedright\let\newline\\\arraybackslash\hspace{0pt}}m{#1}}
\newcolumntype{C}[1]{>{\centering\let\newline\\\arraybackslash\hspace{0pt}}m{#1}}
\newcolumntype{R}[1]{>{\raggedleft\let\newline\\\arraybackslash\hspace{0pt}}m{#1}}

\usepackage{multirow}

\def\E{\mathbb{E}} %
\def\P{\mathbb{P}} %

%% file: numbers.tex
\newcommand{\simTwoMaxAbsBiasUShort}{0.61}

\newcommand{\simSiMaxAbsBiasUShort}{0.97}
\newcommand{\simIfectMaxAbsBiasUShort}{0.37}

\newcommand{\simTwoCoverMinUShort}{49}

\newcommand{\simTwoMaxAbsBiasYShort}{0.02}

\newcommand{\simIfectMaxAbsBiasYShort}{1.11}

\newcommand{\simTwoMaxAbsBiasU}{0.18}

\newcommand{\simSiMaxAbsBiasU}{0.83}
\newcommand{\simIfectMaxAbsBiasU}{0.11}

\newcommand{\simSdtMaxAbsBiasU}{0.38}

\newcommand{\simTruthOneU}{1.3}
\newcommand{\simTruthFiveU}{6.7}
\newcommand{\simTwoCoverMinU}{87}
\newcommand{\simTwoCoverMaxU}{97}

\newcommand{\simTwoMaxAbsBiasY}{0.10}

\newcommand{\simSiMaxAbsBiasY}{0.11}
\newcommand{\simIfectMaxAbsBiasY}{0.60}

\newcommand{\simSdtMaxAbsBiasY}{0.09}

\newcommand{\simTruthOneY}{1.4}
\newcommand{\simTruthFiveY}{7.1}
\newcommand{\simTwoCoverMinY}{90}
\newcommand{\simTwoCoverMaxY}{96}

\newcommand{\simTwoMaxAbsBiasUY}{0.09}

\newcommand{\simTwoCoverMinUY}{89}
\newcommand{\simTwoCoverMaxUY}{94}

\newcommand{\simReps}{300}
\newcommand{\simSdidMinBias}{$+$0.16}
\newcommand{\simSdidMaxBias}{$+$0.54}

\newcommand{\simTwoMaxRelBias}{9}
\newcommand{\simLdvLostMin}{60}
\newcommand{\simLdvLostMax}{62}

\newcommand{\simCoverReps}{100}
\newcommand{\simFTwoMaxAbsBias}{0.07}

\newcommand{\simFFectMaxAbsBias}{2.03}

\newcommand{\simFIfectMaxAbsBias}{0.24}

\newcommand{\simFLdvMaxAbsBias}{1.95}

\newcommand{\simFTwoFits}{293}
\newcommand{\simFTruthFive}{3.36}
\newcommand{\simCvMaxAbsBias}{0.58}
\newcommand{\simCvReps}{100}
\newcommand{\simCvShareRtwo}{100}

\newcommand{\gsTwoOne}{$+$0.134}

\newcommand{\gsNtreatedOne}{34}
\newcommand{\gsTwoTwo}{$+$0.052}

\newcommand{\gsNtreatedTwo}{25}
\newcommand{\gsTwoThree}{$+$0.086}

\newcommand{\gsNtreatedThree}{22}

\newcommand{\gsCohorts}{9}

\newcommand{\gsFullFectOne}{$+$0.117}
\newcommand{\gsFullFectSeOne}{0.027}
\newcommand{\gsCarryP}{0.84}

\newcommand{\gsUnits}{225}
\newcommand{\gsCycles}{17}
\newcommand{\gsEver}{40}
\newcommand{\gsRev}{30}

\newcommand{\gsTwoZThree}{1.82}

\newcommand{\gsTwoBootZThree}{2.08}
\newcommand{\gsWinFirst}{1980}
\newcommand{\gsWinLast}{1984}
\newcommand{\gsWinLen}{3}

\newcommand{\gsDropCohorts}{2}
\newcommand{\gsDropUnits}{3}
\newcommand{\gsDropLast}{1984}

\newcommand{\gsFirstKept}{1990}

\newcommand{\gsMaxDiff}{0.003}

\newcommand{\simJkCells}{45}

\newcommand{\simJkReps}{298}
\newcommand{\simTwoCoverJkMinU}{93}
\newcommand{\simTwoCoverJkMaxU}{96}
\newcommand{\simTwoCoverBootMinU}{91}
\newcommand{\simTwoCoverBootMaxU}{93}
\newcommand{\simTwoCoverJkMinY}{93}
\newcommand{\simTwoCoverJkMaxY}{96}
\newcommand{\simTwoCoverBootMinY}{89}
\newcommand{\simTwoCoverBootMaxY}{93}
\newcommand{\simTwoCoverJkMinUY}{94}
\newcommand{\simTwoCoverJkMaxUY}{97}
\newcommand{\simTwoCoverBootMinUY}{91}
\newcommand{\simTwoCoverBootMaxUY}{95}
\newcommand{\simAComBias}{0.056}

\newcommand{\simAComWin}{29}

\newcommand{\simACohBias}{0.055}

\newcommand{\simFComBias}{0.036}

\newcommand{\simFComCovJkMin}{92}
\newcommand{\simFComCovJkMax}{96}
\newcommand{\simFComCovBootMin}{91}
\newcommand{\simFComCovBootMax}{95}

\newcommand{\simFComFits}{262}

\newcommand{\simFComR}{300}

\newcommand{\simFCohBias}{0.038}

\newcommand{\simFCohCovJkMin}{92}
\newcommand{\simFCohCovJkMax}{96}
\newcommand{\simFCohCovBootMin}{91}
\newcommand{\simFCohCovBootMax}{96}

\newcommand{\simSComBias}{0.139}

\newcommand{\simSComCovJkMin}{85}
\newcommand{\simSComCovJkMax}{93}
\newcommand{\simSComCohorts}{23.7}

\newcommand{\simSComImb}{0.049}

\newcommand{\simSComWin}{9}

\newcommand{\simSCohBias}{0.107}

\newcommand{\simSCohCovJkMin}{86}
\newcommand{\simSCohCovJkMax}{95}

\newcommand{\simSNineCohBias}{0.133}

\newcommand{\simSNineCohImb}{0.057}

\newcommand{\simFTenComBias}{0.147}

\newcommand{\simFTenComCovJkMin}{82}

\newcommand{\simFTenCohBias}{0.162}

\newcommand{\simFTenCohCovJkMin}{80}

\newcommand{\simFTwentyComBias}{0.072}

\newcommand{\simFTwentyComCovJkMin}{87}
\newcommand{\simFTwentyComCovJkMax}{90}

\newcommand{\simFTwentyCohBias}{0.064}

\newcommand{\simFTwentyCohCovJkMin}{87}
\newcommand{\simFTwentyCohCovJkMax}{91}

\newcommand{\simSLoadErrCom}{0.276}
\newcommand{\simSLoadErrCoh}{0.169}
\newcommand{\simSLoadErrCut}{0.294}

\newcommand{\gsROneMaxDiff}{0.002}

\newcommand{\fwdToRA}{4}
\newcommand{\fwdToRW}{1}

\newcommand{\fwdGsWinLen}{3}

\newcommand{\simROneCovMin}{22}
\newcommand{\simROneBiasMax}{0.874}
\newcommand{\simFwdTruthBlockTen}{50}
\newcommand{\simFwdTruthBlockThirty}{13}
\newcommand{\simFwdTruthBlockSixty}{4}

\newcommand{\simWinTruthA}{2}
\newcommand{\simWinTruthF}{50}
\newcommand{\simWinTruthS}{31}

\newcommand{\simWinCovDropMax}{3.0}

\newcommand{\simWinExcessBias}{0.031}

\newcommand{\gsBalOne}{$+$0.128}
\newcommand{\gsBalSeOne}{0.045}

\newcommand{\gsBalTwo}{$+$0.057}
\newcommand{\gsBalSeTwo}{0.029}
\newcommand{\gsBalZTwo}{1.94}
\newcommand{\gsBalThree}{$+$0.086}
\newcommand{\gsBalSeThree}{0.048}

\newcommand{\gsBalCohorts}{7}
\newcommand{\gsBalTreated}{22}
\newcommand{\gsBalMaxDiff}{0.007}

%% file: numbers_edr.tex
\newcommand{\edrStates}{47}
\newcommand{\edrControls}{38}
\newcommand{\edrTreated}{8}
\newcommand{\edrCohorts}{3}
\newcommand{\edrWinFirst}{1920}
\newcommand{\edrWinLast}{1968}
\newcommand{\edrWinLen}{13}
\newcommand{\edrFeAtt}{0.05}
\newcommand{\edrFeSe}{2.49}
\newcommand{\edrIfeAtt}{3.40}
\newcommand{\edrIfeSe}{1.69}
\newcommand{\edrSiAtt}{4.25}
\newcommand{\edrSiSe}{1.29}
\newcommand{\edrTwoAtt}{4.56}
\newcommand{\edrTwoSe}{1.20}
\newcommand{\edrTwoOne}{4.41}
\newcommand{\edrTwoTwo}{4.71}

\newcommand{\edrFePreMin}{$-$2.95}
\newcommand{\edrFePreMax}{$-$0.48}
\newcommand{\edrFePreSig}{$-$2.95}
\newcommand{\edrFePreSigSe}{1.23}
\newcommand{\edrFePreSigT}{-4}
\newcommand{\edrIfePreMaxAbs}{1.32}
\newcommand{\edrIfePreSig}{$-$1.32}
\newcommand{\edrIfePreSigSe}{0.47}
\newcommand{\edrIfePreSigT}{-4}

\newcommand{\edrFwdOne}{10.16}
\newcommand{\edrFwdTwo}{11.54}
\newcommand{\edrFwdThree}{18.72}
\newcommand{\edrFwdPreds}{9}
\newcommand{\edrFwdAllR}{2}
\newcommand{\edrFwdFiveR}{1}
\newcommand{\edrIfeFwdR}{2}
\newcommand{\edrIfeFwdOne}{12.22}
\newcommand{\edrIfeFwdTwo}{10.27}
\newcommand{\edrIfeFwdThree}{15.61}
\newcommand{\edrIfeCvR}{4}
\newcommand{\edrGridMin}{3.64}
\newcommand{\edrGridMax}{4.64}
\newcommand{\edrGridN}{9}
\newcommand{\edrGridSig}{7}

\newcommand{\edrGridUnbal}{6}
\newcommand{\edrRtwoAtt}{4.64}

\newcommand{\edrCohMaxDiff}{0.02}
\newcommand{\edrScAtt}{4.50}
\newcommand{\edrScSe}{0.98}
\newcommand{\edrScOne}{4.38}
\newcommand{\edrScTwo}{4.61}
\newcommand{\edrScSeOne}{1.00}
\newcommand{\edrScSeTwo}{1.34}
\newcommand{\edrScBootFail}{174}

\newcommand{\edrScCommonDiff}{0.02}

\newcommand{\edrIaTurnout}{67.4}
\newcommand{\edrDonorMax}{66.9}

%% file: bias_numbers.tex
\newcommand{\biasReps}{2,000}
\newcommand{\biasMCse}{0.01}
\newcommand{\biasEstMaxA}{0.31}
\newcommand{\biasEstMaxB}{0.16}
\newcommand{\biasEstMaxC}{0.08}

\newcommand{\biasOracleMax}{0.02}

%% file: bias_formula_numbers.tex
\newcommand{\bfReps}{2,000}
\newcommand{\bfMCseImb}{0.003}
\newcommand{\bfMCseBias}{0.02}
\newcommand{\bfMaxZ}{2.4}
\newcommand{\bfFailMax}{0.4}
\newcommand{\bfGapMin}{3}
\newcommand{\bfGapMax}{7}
\newcommand{\bfGapAbove}{three}

\newcommand{\bfGapThirty}{9}
\newcommand{\bfLsPcMax}{5}

\newcommand{\bfPredSe}{0.002}

%% file: pca_error_numbers.tex
\newcommand{\peReps}{2,000}
\newcommand{\peNmax}{8{,}000}
\newcommand{\peUthirtyFive}{0.015}
\newcommand{\peUthirtyTwoK}{0.003}
\newcommand{\peUthirtyEightK}{0.001}
\newcommand{\peUsixtyFive}{0.007}

\newcommand{\peUsixtyEightK}{0.001}

\newcommand{\peKfZmax}{2.2}
\newcommand{\peZmax}{3.1}

%% file: bracket_numbers.tex
\newcommand{\brkReps}{2,000}
\newcommand{\brkAdUldvMin}{0.35}
\newcommand{\brkAdUldvMax}{0.67}

\newcommand{\brkAdYdidMin}{0.58}
\newcommand{\brkAdYdidMax}{1.12}

\newcommand{\brkCipAdMax}{0.08}
\newcommand{\brkPaYldvMax}{0.01}
\newcommand{\brkPaUdidOne}{$+$0.67}
\newcommand{\brkPaUldvOne}{$+$0.70}
\newcommand{\brkPaUdidFive}{$-$1.15}
\newcommand{\brkPaUldvFive}{$-$1.73}

\newcommand{\brkPaBothIn}{one}

\newcommand{\brkMCse}{0.014}
\newcommand{\brkCipPaMax}{0.16}
\newcommand{\brkDidGap}{0.007}
\newcommand{\brkLdvLinGap}{0.010}
\newcommand{\brkLdvNpGap}{0.098}
\newcommand{\brkLdvNpGapAd}{0.027}
\newcommand{\brkSimSe}{0.011}
\newcommand{\brkEdOne}{-0.04}
\newcommand{\brkEdTwo}{1.04}
\newcommand{\brkDUOne}{0.89}
\newcommand{\brkDUTwo}{0.89}
\newcommand{\brkThDidOne}{$+$0.67}
\newcommand{\brkThLdvOne}{$+$0.73}
\newcommand{\brkLdvTrendOne}{$-$0.11}
\newcommand{\brkLdvCoefTrendOne}{2.83}
\newcommand{\brkThDidFive}{$-$1.15}
\newcommand{\brkThLdvFive}{$-$1.78}
\newcommand{\brkLdvTrendFive}{$-$0.38}

\newcommand{\brkBcOneTz}{13.4}
\newcommand{\brkBcTwoTz}{1.02}
\newcommand{\brkBcTwoOne}{1.63}
\newcommand{\brkBcTwoFive}{$-$1.02}
\newcommand{\brkBcTwoBandFive}{0.33}

%% file: numbers_po.tex
\newcommand{\gsPoLatOne}{$-$0.012}
\newcommand{\gsPoLatSeOne}{0.012}
\newcommand{\gsPoLatTwo}{$+$0.002}
\newcommand{\gsPoLatSeTwo}{0.019}
\newcommand{\gsPoLatThree}{0.000}
\newcommand{\gsPoLatSeThree}{0.016}
\newcommand{\gsPoBlkOne}{$-$0.010}
\newcommand{\gsPoBlkSeOne}{0.009}
\newcommand{\gsPoBlkTwo}{$+$0.009}
\newcommand{\gsPoBlkSeTwo}{0.013}
\newcommand{\gsPoBlkThree}{$+$0.002}
\newcommand{\gsPoBlkSeThree}{0.013}

\newcommand{\gsPoPreMax}{0.018}

\newcommand{\gsPoJointP}{0.21}
\newcommand{\gsPoAllLatOne}{$-$0.015}
\newcommand{\gsPoAllBlkOne}{$-$0.013}
\newcommand{\gsPoRerunOne}{0.000}
\newcommand{\gsPoRerunSeOne}{0.004}
\newcommand{\gsPoRerunTwo}{$+$0.014}
\newcommand{\gsPoRerunSeTwo}{0.015}
\newcommand{\gsPoRerunThree}{$+$0.011}
\newcommand{\gsPoRerunSeThree}{0.010}

\newcommand{\gsPoRerunMax}{0.014}
\newcommand{\gsPoLatCandN}{59}
\newcommand{\gsPoNoLatN}{166}
\newcommand{\gsPoNoLatTreated}{18}
\newcommand{\gsPoNoLatReuseOne}{$+$0.004}
\newcommand{\gsPoNoLatReuseSeOne}{0.004}
\newcommand{\gsPoNoLatReuseTwo}{$-$0.001}
\newcommand{\gsPoNoLatReuseSeTwo}{0.007}
\newcommand{\gsPoNoLatReuseThree}{$+$0.001}
\newcommand{\gsPoNoLatReuseSeThree}{0.013}
\newcommand{\gsPoNoLatRerunOne}{$+$0.006}
\newcommand{\gsPoNoLatRerunSeOne}{0.003}
\newcommand{\gsPoNoLatRerunTwo}{$+$0.004}
\newcommand{\gsPoNoLatRerunSeTwo}{0.005}
\newcommand{\gsPoNoLatRerunThree}{$+$0.006}
\newcommand{\gsPoNoLatRerunSeThree}{0.005}
\newcommand{\gsPoNoLatAsianOne}{$+$0.138}

%% file: tables/sim_table.tex
\begin{longtable}{lccccccc}
\caption{Simulation results: bias, RMSE and coverage}\label{tab:sim}\\
\toprule
 & \multicolumn{3}{c}{Bias} & \multicolumn{2}{c}{RMSE} & \multicolumn{2}{c}{Coverage} \\
\cmidrule(lr){2-4}\cmidrule(lr){5-6}\cmidrule(lr){7-8}
Estimator & $h=1$ & $h=3$ & $h=5$ & $h=1$ & $h=5$ & $h=1$ & $h=5$ \\
\midrule
\endfirsthead
\multicolumn{8}{l}{\textit{Table \thetable{} continued}}\\
\toprule
 & \multicolumn{3}{c}{Bias} & \multicolumn{2}{c}{RMSE} & \multicolumn{2}{c}{Coverage} \\
\cmidrule(lr){2-4}\cmidrule(lr){5-6}\cmidrule(lr){7-8}
Estimator & $h=1$ & $h=3$ & $h=5$ & $h=1$ & $h=5$ & $h=1$ & $h=5$ \\
\midrule
\endhead
\midrule\multicolumn{8}{r}{\textit{continued on the next page}}\\
\endfoot
\bottomrule
\endlastfoot
\multicolumn{8}{l}{\textbf{Block adoption, $T_0=10$}}\\
\addlinespace\multicolumn{8}{l}{\textit{Selection on U only}}\\
\quad Two-window IFE & 0.44 & 0.50 & $-$0.02 & 0.51 & 0.50 & 0.52 & 0.92 \\
\quad Two-window SC & 0.48 & 0.52 & $-$0.09 & 0.52 & 0.44 & -- & -- \\
\quad IFE imputation & 0.03 & $-$0.17 & $-$0.37 & 0.24 & 0.61 & -- & -- \\
\quad SI-only balancing & 0.71 & 0.78 & $-$0.15 & 0.75 & 0.47 & 0.16 & 0.94 \\
\quad FE imputation & 2.19 & 1.89 & 0.37 & 2.21 & 0.49 & -- & -- \\
\quad IFE imputation + LDV & 0.00 & $-$0.91 & $-$1.74 & 0.26 & 1.82 & -- & -- \\
\quad SDID & 0.53 & 0.77 & 0.49 & 0.55 & 0.59 & -- & -- \\
\addlinespace\multicolumn{8}{l}{\textit{Selection on recent Y only}}\\
\quad Two-window IFE & 0.00 & $-$0.01 & $-$0.02 & 0.37 & 0.70 & 0.95 & 0.96 \\
\quad Two-window SC & $-$0.02 & $-$0.02 & 0.02 & 0.32 & 0.63 & -- & -- \\
\quad IFE imputation & $-$0.32 & $-$0.97 & $-$1.08 & 0.40 & 1.20 & -- & -- \\
\quad SI-only balancing & 0.00 & 0.00 & 0.00 & 0.41 & 0.71 & 0.95 & 0.95 \\
\quad FE imputation & 1.79 & 1.64 & 1.35 & 1.81 & 1.38 & -- & -- \\
\quad IFE imputation + LDV & $-$0.32 & $-$1.55 & $-$2.36 & 1.04 & 3.88 & -- & -- \\
\quad SDID & 0.24 & 0.49 & 0.68 & 0.29 & 0.76 & -- & -- \\
\addlinespace\multicolumn{8}{l}{\textit{Selection on U and recent Y}}\\
\quad Two-window IFE & 0.19 & 0.19 & $-$0.05 & 0.37 & 0.56 & 0.85 & 0.93 \\
\quad Two-window SC & 0.22 & 0.23 & $-$0.08 & 0.35 & 0.48 & -- & -- \\
\quad IFE imputation & $-$0.18 & $-$0.67 & $-$0.82 & 0.30 & 0.95 & -- & -- \\
\quad SI-only balancing & 0.34 & 0.36 & $-$0.09 & 0.47 & 0.59 & 0.78 & 0.96 \\
\quad FE imputation & 2.01 & 1.80 & 1.02 & 2.03 & 1.06 & -- & -- \\
\quad IFE imputation + LDV & $-$0.20 & $-$1.32 & $-$2.18 & 0.75 & 3.05 & -- & -- \\
\quad SDID & 0.36 & 0.61 & 0.61 & 0.40 & 0.69 & -- & -- \\
\midrule
\multicolumn{8}{l}{\textbf{Block adoption, $T_0=30$}}\\
\addlinespace\multicolumn{8}{l}{\textit{Selection on U only}}\\
\quad Two-window IFE & 0.22 & 0.21 & $-$0.05 & 0.34 & 0.48 & 0.90 & 0.96 \\
\quad Two-window SC & 0.32 & 0.29 & $-$0.19 & 0.39 & 0.43 & -- & -- \\
\quad IFE imputation & 0.00 & 0.03 & 0.13 & 0.37 & 0.48 & -- & -- \\
\quad SI-only balancing & 0.65 & 0.61 & $-$0.39 & 0.69 & 0.58 & 0.21 & 0.87 \\
\quad FE imputation & 3.51 & 3.18 & 1.68 & 3.52 & 1.72 & -- & -- \\
\quad IFE imputation + LDV & 0.02 & $-$1.79 & $-$3.52 & 0.21 & 3.53 & -- & -- \\
\quad SDID & 0.46 & 0.75 & 0.77 & 0.50 & 0.85 & -- & -- \\
\addlinespace\multicolumn{8}{l}{\textit{Selection on recent Y only}}\\
\quad Two-window IFE & 0.01 & $-$0.02 & $-$0.07 & 0.37 & 0.60 & 0.95 & 0.95 \\
\quad Two-window SC & 0.01 & 0.00 & $-$0.05 & 0.30 & 0.53 & -- & -- \\
\quad IFE imputation & 0.53 & 0.36 & 0.39 & 0.63 & 0.57 & -- & -- \\
\quad SI-only balancing & $-$0.01 & $-$0.05 & $-$0.10 & 0.39 & 0.70 & 0.97 & 0.96 \\
\quad FE imputation & 3.73 & 3.77 & 3.72 & 3.75 & 3.73 & -- & -- \\
\quad IFE imputation + LDV & $-$0.14 & $-$2.11 & $-$3.97 & 0.27 & 3.97 & -- & -- \\
\quad SDID & 0.34 & 0.69 & 1.09 & 0.39 & 1.15 & -- & -- \\
\addlinespace\multicolumn{8}{l}{\textit{Selection on U and recent Y}}\\
\quad Two-window IFE & 0.11 & 0.13 & 0.02 & 0.31 & 0.53 & 0.90 & 0.95 \\
\quad Two-window SC & 0.18 & 0.17 & $-$0.10 & 0.31 & 0.46 & -- & -- \\
\quad IFE imputation & 0.37 & 0.25 & 0.29 & 0.50 & 0.49 & -- & -- \\
\quad SI-only balancing & 0.33 & 0.32 & $-$0.16 & 0.44 & 0.58 & 0.77 & 0.97 \\
\quad FE imputation & 3.82 & 3.71 & 3.06 & 3.83 & 3.08 & -- & -- \\
\quad IFE imputation + LDV & $-$0.06 & $-$2.02 & $-$3.83 & 0.23 & 3.83 & -- & -- \\
\quad SDID & 0.41 & 0.73 & 0.97 & 0.45 & 1.02 & -- & -- \\
\midrule
\multicolumn{8}{l}{\textbf{Block adoption, $T_0=60$}}\\
\addlinespace\multicolumn{8}{l}{\textit{Selection on U only}}\\
\quad Two-window IFE & 0.12 & 0.17 & 0.02 & 0.32 & 0.46 & 0.88 & 0.97 \\
\quad Two-window SC & 0.29 & 0.27 & $-$0.21 & 0.36 & 0.41 & -- & -- \\
\quad IFE imputation & 0.02 & 0.07 & 0.11 & 0.36 & 0.39 & -- & -- \\
\quad SI-only balancing & 0.64 & 0.57 & $-$0.51 & 0.68 & 0.66 & 0.19 & 0.76 \\
\quad FE imputation & 5.53 & 5.24 & 3.72 & 5.55 & 3.75 & -- & -- \\
\quad IFE imputation + LDV & 0.02 & $-$2.02 & $-$4.04 & 0.21 & 4.04 & -- & -- \\
\quad SDID & 0.34 & 0.46 & 0.38 & 0.39 & 0.51 & -- & -- \\
\addlinespace\multicolumn{8}{l}{\textit{Selection on recent Y only}}\\
\quad Two-window IFE & $-$0.04 & $-$0.06 & $-$0.10 & 0.36 & 0.62 & 0.93 & 0.90 \\
\quad Two-window SC & $-$0.05 & $-$0.05 & $-$0.09 & 0.33 & 0.52 & -- & -- \\
\quad IFE imputation & 0.60 & 0.40 & 0.33 & 0.68 & 0.51 & -- & -- \\
\quad SI-only balancing & $-$0.05 & $-$0.06 & $-$0.11 & 0.41 & 0.71 & 0.87 & 0.87 \\
\quad FE imputation & 6.53 & 6.68 & 6.75 & 6.55 & 6.76 & -- & -- \\
\quad IFE imputation + LDV & $-$0.07 & $-$2.29 & $-$4.43 & 0.23 & 4.44 & -- & -- \\
\quad SDID & 0.16 & 0.30 & 0.54 & 0.29 & 0.68 & -- & -- \\
\addlinespace\multicolumn{8}{l}{\textit{Selection on U and recent Y}}\\
\quad Two-window IFE & 0.07 & 0.09 & $-$0.02 & 0.33 & 0.55 & 0.89 & 0.92 \\
\quad Two-window SC & 0.17 & 0.14 & $-$0.15 & 0.32 & 0.48 & -- & -- \\
\quad IFE imputation & 0.38 & 0.26 & 0.23 & 0.51 & 0.46 & -- & -- \\
\quad SI-only balancing & 0.32 & 0.28 & $-$0.29 & 0.46 & 0.68 & 0.79 & 0.86 \\
\quad FE imputation & 6.44 & 6.40 & 5.87 & 6.45 & 5.88 & -- & -- \\
\quad IFE imputation + LDV & $-$0.02 & $-$2.23 & $-$4.33 & 0.22 & 4.34 & -- & -- \\
\quad SDID & 0.26 & 0.38 & 0.48 & 0.35 & 0.63 & -- & -- \\
\midrule
\multicolumn{8}{l}{\textbf{Staggered adoption, first cohort}}\\
\quad Two-window IFE & 0.01 & 0.03 & 0.07 & 0.13 & 0.40 & -- & -- \\
\quad FE imputation & $-$2.00 & $-$1.91 & $-$1.71 & 2.60 & 3.24 & -- & -- \\
\quad IFE imputation & $-$0.24 & $-$0.13 & $-$0.05 & 0.33 & 0.41 & -- & -- \\
\quad IFE imputation + LDV & 0.02 & $-$1.18 & $-$1.95 & 0.13 & 1.96 & -- & -- \\
\end{longtable}

%% file: tables/stag_sim.tex
\begin{tabular}{llrrrccrrr}
\toprule
Design & Window & Fits & Max $|$bias$|$ & Max RMSE & Coverage, & Coverage, & Cohorts & Treated & Loading \\
 & & & & & jackknife (\%) & bootstrap (\%) & kept & units & imbalance \\
\midrule
A & common & 297/300 & 0.056 & 0.216 & 94--96 & 93--95 & 3.8 & 271 & 0.013 \\
 & per cohort & 298/300 & 0.055 & 0.216 & 94--96 & 93--95 & 3.8 & 270 & 0.013 \\
\addlinespace
F & common & 262/300 & 0.036 & 0.312 & 92--96 & 91--95 & 3.7 & 242 & 0.037 \\
 & per cohort & 263/300 & 0.038 & 0.334 & 92--96 & 91--96 & 3.6 & 241 & 0.037 \\
\addlinespace
S & common & 300/300 & 0.139 & 0.250 & 85--93 & -- & 23.7 & 259 & 0.049 \\
 & per cohort & 300/300 & 0.107 & 0.228 & 86--95 & -- & 23.6 & 259 & 0.040 \\
\addlinespace
S & per cohort, cut to 9 & 300/300 & 0.133 & 0.246 & -- & -- & 23.7 & 260 & 0.057 \\
\addlinespace
F, from period 11 & common & 190/200 & 0.147 & 0.492 & 82--87 & -- & 3.8 & 253 & 0.080 \\
 & per cohort & 188/200 & 0.162 & 0.500 & 80--86 & -- & 3.8 & 254 & 0.078 \\
\addlinespace
F, from period 21 & common & 176/200 & 0.072 & 0.403 & 87--90 & -- & 3.9 & 257 & 0.052 \\
 & per cohort & 177/200 & 0.064 & 0.390 & 87--91 & -- & 3.9 & 254 & 0.054 \\
\bottomrule
\end{tabular}

%% file: tables/bias_grid.tex
\begin{tabular}{rrcccccc}
\toprule
 & & \multicolumn{5}{c}{Estimated loadings: bias at $h$} & True loadings \\
\cmidrule(lr){3-7}
$T_0$ & $N$ & 1 & 2 & 3 & 4 & 5 & largest $|$bias$|$ \\
\midrule
30 & 500 & 0.23 & 0.31 & 0.27 & 0.13 & $-$0.02 & 0.01 \\
60 & 500 & 0.12 & 0.16 & 0.13 & 0.05 & $-$0.03 & 0.00 \\
120 & 500 & 0.06 & 0.08 & 0.06 & 0.01 & $-$0.03 & 0.01 \\
240 & 500 & 0.03 & 0.05 & 0.03 & 0.01 & $-$0.02 & 0.02 \\
60 & 2,000 & 0.12 & 0.16 & 0.13 & 0.05 & $-$0.03 & 0.01 \\
\bottomrule
\end{tabular}

%% file: tables/bias_formula.tex
\begin{tabular}{llcccccccc}
\toprule
 & & \multicolumn{4}{c}{Imbalance in $U_{i2}$} & \multicolumn{4}{c}{Largest bias over $h$} \\
\cmidrule(lr){3-6}\cmidrule(lr){7-10}
 & & \multicolumn{2}{c}{Predicted} & \multicolumn{2}{c}{Simulated} & \multicolumn{2}{c}{Predicted} & \multicolumn{2}{c}{Simulated} \\
\cmidrule(lr){3-4}\cmidrule(lr){5-6}\cmidrule(lr){7-8}\cmidrule(lr){9-10}
Selection on & $T_0$ & KF & PCA & KF & PCA & KF & PCA & KF & PCA \\
\midrule
Factor only & 10 & 0.367 & 0.370 & 0.371 & 0.371 & 0.59 & 0.60 & 0.60 & 0.60 \\
 & 30 & 0.178 & 0.185 & 0.180 & 0.200 & 0.30 & 0.30 & 0.31 & 0.33 \\
 & 60 & 0.100 & 0.100 & 0.101 & 0.107 & 0.16 & 0.16 & 0.17 & 0.18 \\
 & 120 & 0.053 & 0.053 & 0.053 & 0.055 & 0.08 & 0.07 & 0.08 & 0.08 \\
\addlinespace Recent outcome only & 10 & 0.000 & 0.000 & 0.005 & 0.005 & 0.00 & 0.00 & $-$0.01 & $-$0.01 \\
 & 30 & 0.000 & 0.000 & 0.003 & 0.002 & 0.00 & 0.00 & $-$0.01 & $-$0.01 \\
 & 60 & 0.000 & 0.000 & 0.001 & 0.001 & 0.00 & 0.00 & $-$0.01 & $-$0.01 \\
 & 120 & 0.000 & 0.000 & 0.000 & 0.000 & 0.00 & 0.00 & 0.02 & 0.02 \\
\addlinespace Both & 10 & 0.165 & 0.165 & 0.167 & 0.167 & 0.26 & 0.26 & 0.27 & 0.27 \\
 & 30 & 0.074 & 0.077 & 0.074 & 0.084 & 0.13 & 0.13 & 0.13 & 0.14 \\
 & 60 & 0.041 & 0.041 & 0.041 & 0.044 & 0.07 & 0.06 & 0.08 & 0.08 \\
 & 120 & 0.021 & 0.022 & 0.019 & 0.020 & 0.03 & 0.03 & 0.04 & 0.04 \\
\bottomrule
\end{tabular}

%% file: tables/bracket.tex
\begin{tabular}{llccccccc}
\toprule
 & & \multicolumn{2}{c}{DID} & \multicolumn{2}{c}{LDV} & \multicolumn{2}{c}{Two-window IFE} & Truth inside \\
\cmidrule(lr){3-4}\cmidrule(lr){5-6}\cmidrule(lr){7-8}
Design & Selection on & $h=1$ & $h=5$ & $h=1$ & $h=5$ & $h=1$ & $h=5$ & the bracket \\
\midrule
Additive unit effect & Unit effect only & 0.00 & 0.00 & $+$0.35 & $+$0.67 & $+$0.05 & $+$0.08 & 5 of 5 \\
 & Recent outcome only & $-$0.58 & $-$1.12 & 0.00 & 0.00 & 0.00 & $+$0.02 & 5 of 5 \\
 & Both & $-$0.41 & $-$0.79 & $+$0.16 & $+$0.29 & $+$0.02 & $+$0.04 & 5 of 5 \\
\addlinespace
Section~\ref{sim} & Factor only & $+$0.67 & $-$1.15 & $+$0.70 & $-$1.73 & $+$0.12 & $-$0.02 & 0 of 5 \\
 & Recent outcome only & $+$0.14 & $+$0.37 & 0.00 & $+$0.01 & $+$0.01 & $-$0.01 & 5 of 5 \\
 & Both & $+$0.35 & $-$0.21 & $+$0.33 & $-$0.80 & $+$0.05 & $-$0.01 & 1 of 5 \\
\bottomrule
\end{tabular}

%% file: tables/app_se.tex
\begin{tabular}{llcccccc}
\toprule
 & & \multicolumn{3}{c}{Common window (default)} & \multicolumn{3}{c}{Per-cohort window} \\
\cmidrule(lr){3-5}\cmidrule(lr){6-8}
Study & $[t]$ & Estimate & Jackknife & Bootstrap & Estimate & Jackknife & Bootstrap \\
\midrule
EDR study & 1 & 4.41 & 1.16 & 0.84 & 4.41 & 1.13 & 0.84 \\
 & 2 & 4.71 & 1.65 & 1.13 & 4.73 & 1.40 & 1.11 \\
\addlinespace
Grumbach--Sahn & 1 & 0.134 & 0.034 & 0.027 & 0.133 & 0.034 & 0.028 \\
 & 2 & 0.052 & 0.026 & 0.020 & 0.052 & 0.026 & 0.020 \\
 & 3 & 0.086 & 0.048 & 0.041 & 0.083 & 0.048 & 0.042 \\
\bottomrule
\end{tabular}

%% file: tables/r_sens.tex
\begin{tabular}{lccccc}
\toprule
Study & $r$ & Score & $[1]$ & $[2]$ & $[3]$ \\
\midrule
EDR study & 1$^{*}$ & 11.1257 & 4.410 (1.165) & 4.715 (1.646) & \\
 & 2 & 11.7765 & 4.346 (1.354) & 4.938 (1.821) & \\
 & 3 & 12.5948 & 4.413 (1.254) & 4.745 (1.984) & \\
 & 4 & 18.3503 & 4.545 (2.148) & 5.112 (2.026) & \\
 & 5 & 29.2065 & 6.770 (8.165) & 6.276 (8.587) & \\
\addlinespace
Grumbach--Sahn & 1$^{*}$ & 0.4438 & 0.134 (0.034) & 0.052 (0.026) & 0.086 (0.048) \\
 & 2 & -- & 0.136 (0.035) & 0.053 (0.026) & 0.087 (0.047) \\
\bottomrule
\end{tabular}

%% file: tables/edr_grid.tex
\begin{tabular}{llcccl}
\toprule
$q$ & $r$ & $[1]$ & $[2]$ & Average & Cohorts not balanced \\
\midrule
1 & 0 (SI-only) & 3.97 (1.21) & 4.52 (1.72) & 4.25 (1.29) & none \\
1 & 1 & 4.41 (1.16) & 4.71 (1.65) & 4.56 (1.20) & none \\
1 & 2 & 4.35 (1.35) & 4.94 (1.82) & 4.64 (1.32) & 2008 \\
\addlinespace
2 & 0 (SI-only) & 3.74 (1.42) & 4.45 (1.74) & 4.09 (1.38) & none \\
2 & 1 & 3.61 (1.57) & 3.86 (2.09) & 3.74 (1.57) & 2008 \\
2 & 2 & 4.02 (1.72) & 4.64 (2.35) & 4.33 (1.40) & 1996, 2008 \\
\addlinespace
3 & 0 (SI-only) & 4.28 (1.42) & 4.35 (1.87) & 4.31 (1.33) & 2008 \\
3 & 1 & 3.97 (2.72) & 4.98 (2.62) & 4.48 (2.40) & 1996, 2008 \\
3 & 2 & 3.21 (2.81) & 4.07 (2.41) & 3.64 (2.36) & 1996, 2008 \\
\bottomrule
\end{tabular}